\documentclass[aps,prx,reprint,longbibliography,nofootinbib,floatfix]{revtex4-2}
\pdfoutput=1
\usepackage[utf8]{inputenc}
\usepackage[english]{babel}
\usepackage[T1]{fontenc}
\usepackage{amsmath,amssymb,amsthm,bm,dsfont}
\usepackage{graphicx}
\usepackage{booktabs}
\usepackage{array}
\usepackage{dcolumn}
\usepackage{xcolor}
\usepackage{tikz}
\usetikzlibrary{calc,positioning,fit,backgrounds,shapes.geometric,arrows.meta}
\usepackage{pgfplots}
\usepgfplotslibrary{groupplots}
\pgfplotsset{compat=1.17}
\usepackage{hyperref}
\usepackage{placeins}
\usepackage[protrusion=true, expansion=true]{microtype}
\newcolumntype{R}{c}
\newcolumntype{Q}{l}
\newcolumntype{T}{D{x}{\times}{-1}}
\newcolumntype{K}{D{:}{\,:\,}{-1}}

\DeclareMathOperator*{\argmin}{arg\,min}
\DeclareMathOperator*{\argmax}{arg\,max}
\newtheorem*{proposition}{Proposition}

\definecolor{cCS}{HTML}{0B0B0B}
\definecolor{cMWC}{HTML}{0B8296}
\definecolor{cTESS}{HTML}{E06A1F}
\definecolor{cCM}{HTML}{233F8F}
\definecolor{cMW}{HTML}{A5A29C}
\definecolor{cFLOW}{HTML}{8A3FC0}
\definecolor{cTRAIN}{HTML}{D1352B}
\definecolor{cPa}{HTML}{1F5FBF}
\definecolor{cPb}{HTML}{C8302B}
\definecolor{cPc}{HTML}{2E8B3A}
\newcommand{\dpalette}[7]{\definecolor{cDa}{HTML}{#1}\definecolor{cDb}{HTML}{#2}\definecolor{cDc}{HTML}{#3}\definecolor{cDd}{HTML}{#4}\definecolor{cDe}{HTML}{#5}\definecolor{cDf}{HTML}{#6}\definecolor{cDg}{HTML}{#7}}
\dpalette{5AA0EC}{3D88E0}{2971CB}{1E5CAE}{15488C}{0D3366}{061E3E} 
\definecolor{cA}{HTML}{233F8F}
\definecolor{cB}{HTML}{E06A1F}
\definecolor{cC}{HTML}{0B8296}
\definecolor{firedred}{HTML}{C8302B}
\definecolor{gridgray}{HTML}{E4E3DE}

\pgfplotsset{
  every axis/.append style={axis line style={line width=0.4pt, black!80}, tick style={line width=0.4pt, black!80}, tick label style={font=\footnotesize}, label style={font=\small}, major grid style={line width=0.35pt, black!15}, minor grid style={line width=0.25pt, black!10, dash pattern=on 1.3pt off 1.1pt}, legend style={font=\footnotesize, draw=none, fill=none, /tikz/every even column/.append style={column sep=7pt}}, legend cell align=left, legend image post style={scale=1}},
  ser/.style={line width=0.75pt, mark size=2.3pt, every mark/.append style={solid, line width=0.3pt, draw=.!70!black, fill opacity=0.82}},
  openmark/.style={every mark/.append style={fill=white, fill opacity=1, line width=0.6pt}},
  sCS/.style={ser, color=cCS, mark=*, every mark/.append style={fill=cCS}},
  sMWC/.style={ser, color=cMWC, mark=square*, mark size=2.05pt, every mark/.append style={fill=cMWC}},
  sTESS/.style={ser, color=cTESS, mark=diamond*, mark size=2.8pt, every mark/.append style={fill=cTESS}},
  sCMWPM/.style={ser, color=cCM, mark=triangle*, mark size=2.8pt, every mark/.append style={fill=cCM}},
  sMWPM/.style={ser, color=cMW, mark=triangle*, mark size=2.8pt, every mark/.append style={fill=cMW, rotate=180}},
  sFLOW/.style={ser, color=cFLOW, mark=pentagon*, mark size=2.5pt, every mark/.append style={fill=cFLOW}},
  sTRAIN/.style={ser, color=cTRAIN, mark=diamond*, mark size=2.8pt, every mark/.append style={fill=cTRAIN}},
  sGAS/.style={ser, color=cCS, only marks, mark=o, mark size=2.4pt, every mark/.append style={solid, draw=cCS, line width=0.7pt, fill=white}},
  sPa/.style={ser, color=cPa, mark=*, every mark/.append style={fill=cPa}},
  sPb/.style={ser, color=cPb, mark=square*, mark size=2.05pt, every mark/.append style={fill=cPb}},
  sPc/.style={ser, color=cPc, mark=triangle*, mark size=2.8pt, every mark/.append style={fill=cPc}},
  ebar/.style={/pgfplots/error bars/y dir=both, /pgfplots/error bars/y explicit, /pgfplots/error bars/error bar style={line width=0.5pt, solid}, /pgfplots/error bars/error mark options={rotate=90, mark size=1.3pt, line width=0.5pt, solid}},
  ebarxy/.style={ebar, /pgfplots/error bars/x dir=both, /pgfplots/error bars/x explicit},
  band/.style={draw=none, fill opacity=0.18, forget plot},
}
\newcommand{\latregionsx}{%
  \fill[black, opacity=0.11] (rel axis cs:0,0) rectangle ({axis cs:1e-3,1}|-{rel axis cs:0,1});
  \fill[black, opacity=0.05] ({axis cs:1e-3,1}|-{rel axis cs:0,0}) rectangle ({axis cs:1,1}|-{rel axis cs:0,1});
  \node[anchor=south west, rotate=90, font=\scriptsize, text=black!75, inner sep=2.5pt] at ({axis cs:1e-3,1}|-{rel axis cs:0,0.035}) {superconducting};
  \node[anchor=south west, rotate=90, font=\scriptsize, text=black!75, inner sep=2.5pt] at ({axis cs:1,1}|-{rel axis cs:0,0.035}) {ions\,/\,atoms};}
\newcommand{\latregionsy}{%
  \fill[black, opacity=0.11] (rel axis cs:0,0) rectangle ({rel axis cs:1,0}|-{axis cs:5,1e-3});
  \fill[black, opacity=0.05] ({rel axis cs:0,0}|-{axis cs:5,1e-3}) rectangle ({rel axis cs:1,0}|-{axis cs:5,1});
  \node[anchor=north east, font=\scriptsize, text=black!75, inner sep=2pt] at ({rel axis cs:1,0}|-{axis cs:5,1e-3}) {superconducting};
  \node[anchor=north east, font=\scriptsize, text=black!75, inner sep=2pt] at ({rel axis cs:1,0}|-{axis cs:5,1}) {ions\,/\,atoms};}

\begin{document}

\title{Cluster Decoders Part I: Near-Optimality on the Surface Code}

\author{Nicholas Agia}
\email{nagia@fas.harvard.edu}
\affiliation{Department of Physics, Harvard University, Cambridge, MA 02138, USA}
\date{\today}

\begin{abstract}
  We introduce a family of decoders for quantum error correction built directly from the statistical mechanics of the decoding problem. Starting from an exact identity, valid for any stabilizer code and any circuit-level noise model described by a detector error model, the partition function of each logical sector is rewritten as a cluster expansion of a hard-core polymer gas whose polymers are connected sets of faults. The resulting structure is a sum over the set partitions of the fired detectors in which each block of a partition is weighted by a syndrome-independent coupling, namely a connected correlation function of the noise. Truncating the couplings at a weight cutoff, and truncating the sum over partitions around its saddle point, produces a hierarchy of decoders: minimum-weight clustering, which generalizes matching from pairs of defects to correlated faults of any size, and the ``cluster-swap'' decoder, which adds to it the gas of fluctuations around the lightest partition. On the rotated surface code under uniform circuit-level noise we find for the cluster-swap decoder a threshold of $p_{\text{th}} = 0.962(3)\%$, against $0.795(1)\%$ for minimum-weight perfect matching and $0.899(1)\%$ for correlated matching, and an error suppression factor of $\Lambda = 9.5(2)$ at a physical error rate of $p = 0.2\%$. Most importantly, the cluster-swap decoder closes between $82\%$ and $99.6\%$ of the gap between the most-likely-error decoder, which is itself commonly described as near-optimal, and the exact maximum-likelihood decoder, at every point examined from $d = 5$ through $d = 15$: it is nearly optimal.

\end{abstract}
\maketitle

\section{Introduction and Summary}
\label{sec:intro}

Quantum error correction is a necessary ingredient of fault-tolerant quantum computation \cite{Shor1995,Gottesman1997,Terhal2015}: a logical qubit is encoded into many physical qubits, a set of commuting check operators is measured repeatedly and the outcomes --- the so-called syndrome --- reveal that errors have occurred without revealing the encoded state. The classical problem which remains is decoding, namely inferring from the syndrome which logical operation, if any, the accumulated errors have applied to the encoded state; it must be solved both accurately, since every decoding failure is a logical error, and quickly, since new syndrome data arrive with every round of error correction. For the surface code \cite{Kitaev2003,BravyiKitaev1998,Dennis2002,Fowler2012}, which remains a leading candidate for near-term fault tolerance and on which error suppression below threshold has now been demonstrated experimentally \cite{Google2023,Google2025,Bluvstein2024}, the standard algorithm when speed is essential is minimum-weight perfect matching (MWPM) \cite{Edmonds1965,Dennis2002,Higgott2022,HiggottGidney2025,WuZhong2023}, which pairs up the syndrome defects along shortest paths, together with its even cheaper approximations \cite{DelfosseNickerson2021}. Matching, however, discards most of the structure of realistic noise in two distinct ways. First, under circuit-level noise, a single fault can flip more than two detectors, so that the object on which one should be decoding is a hypergraph, whereas matching is confined to a true graph. Second, even on a graph, matching identifies but a single configuration of errors, whereas the probability of a logical outcome is properly a \emph{sum} over all configurations consistent with the syndrome. The former problem is addressed, at least for the surface code, by decomposing the 3- and 4-detector error mechanisms into separate mechanisms involving at most two detectors on each of the X- and Z-ancilla sublattices, which can then be matched separately; taking into account the correlations between the sublattice pairings (due to Y-errors affecting both sublattices) results in correlated matching, a refinement which improves decoding accuracy at a modest cost to speed. The latter problem, however, is far more insidious and is at the heart of this paper.

There are two decoders which arise at the extremes of this second distinction, which exist for any stabilizer code. The \emph{most-likely-error} (MLE) decoder finds the single most probable set of faults consistent with the syndrome, on the hypergraph itself, and reports its logical class; it is the natural completion of matching, and it is what search-based and integer-programming decoders compute \cite{Beni2025,Wu2025MWPF,Landahl2011,Cain2024}. The \emph{maximum-likelihood decoder} (MLD) instead reports the most probable logical class by summing over every set of faults in each class, and it is by definition exactly optimal. In the language of statistical mechanics, in which the decoding problem is a disordered spin or gauge model and its threshold a phase transition \cite{Dennis2002,WangHarringtonPreskill2003,Nishimori1981,Honecker2001,MerzChalker2002,Bombin2012,ChubbFlammia2021,Vodola2022,Rispler2026}, the former minimizes an energy while the latter minimizes a free energy, and the gap between them is the entropy of the error configurations. Computing the MLD exactly is hard in general \cite{IyerPoulin2015}; tensor-network contractions achieve it to good accuracy for noise without measurement errors \cite{BravyiSucharaVargo2014,Chubb2021} but with rapidly growing cost otherwise \cite{Piveteau2024}. A great deal of recent effort has gone into approaching it for circuit-level noise, for instance by reweighting matching to account for correlations and for the multiplicity of paths \cite{Fowler2013,StaceBarrett2010,CrigerAshraf2018,Higgott2023}, by belief propagation \cite{PoulinChung2008,PanteleevKalachev2021,Roffe2020}, by Monte Carlo sampling \cite{WoottonLoss2012,Hutter2014}, by ensembling many matchings \cite{Shutty2026,Jones2024}, or by training neural networks \cite{TorlaiMelko2017,KrastanovJiang2017,Varsamopoulos2018,Baireuther2018,Gicev2023,Bausch2024,Senior2025,Gu2026}; see \cite{iOlius2024} for a review. 

In this paper we approach the same gap from a different direction, by incorporating the statistical mechanics directly and expanding the resulting partition functions. The underlying idea is as follows. An error configuration decomposes uniquely into connected pieces, where two faults are connected when they flip a common detector, and distinct pieces by definition do not touch. The partition function in each logical sector is therefore that of a gas of hard-core polymers, and such a gas has a classical cluster expansion \cite{Mayer1937,GruberKunz1971,KoteckyPreiss1986}. Carried out in the presence of the syndrome, this expansion yields an exact identity of a remarkably convenient form: the sector partition function for any syndrome is given by a sum over the ways of partitioning the fired detectors into blocks,
\begin{equation}\label{eq:intro-expansion}
  \frac{Z(S)}{Z(\varnothing)} = \sum_{P \in \Pi(S)}\prod_{B \in P} c(B),
\end{equation}
where $S$ is the set of fired detectors, $\Pi(S)$ is the set of its partitions and the couplings $c(B)$ are the connected correlation functions of the polymer gas. The precise meanings of these terms will be given below, but the essential point is that the couplings do not depend on the syndrome; they are properties of the noise model alone, so that they can be computed once, stored in a \emph{library} and reused for every shot. This foundational identity holds for any stabilizer code, any circuit and any number of logical qubits. The cluster expansion of a polymer gas is a well-known classical result, and expansions in clusters have long been used to organize corrections to mean-field treatments of graphical models \cite{Kikuchi1951,Yedidia2005,ChertkovChernyak2006}; what is particular to the present setting, and to the best of our knowledge new, is that the syndrome can be treated as a source, so that the entire dependence on it is carried by the combinatorics of set partitions while the couplings are fixed once and for all. Connected clusters of faults appear also in proofs of the existence of thresholds for low-density parity-check codes \cite{KovalevPryadko2013,Gottesman2014}, where they are counted in order to bound the probability of failure; here, they are fully summed.

A practical decoder is then obtained via two truncations. First, the couplings in the library fall off exponentially with the weight of the lightest fault set which realizes them, and we keep only those below a weight cutoff $L$ of our choice. Second, we truncate the sum over partitions in two steps. The saddle point for the partition function consists of the single lightest partition, and the decoder which reports the sector of that single lightest partition we shall call \emph{minimum-weight clustering} (MWC); it is reminiscent of MWPM when the library is restricted to blocks of one and two detectors (and the couplings replaced by their leading terms), so that it is the natural generalization of matching from pairs of defects to correlated faults of any size and to codes whose detector error models are not graph-like. Then, beyond the saddle point lie the fluctuations, and they organize themselves into a second polymer gas: every other partition differs from the lightest one by a set of disjoint local rearrangements, which we call \emph{swaps}, and the sum over partitions is the partition function of the gas of swaps. Evaluating this \emph{swap gas} on those shots where the minimum-weight clusterings in different sectors are close in weight, and deferring to the MWC saddle point otherwise, defines what we call the \emph{cluster-swap decoder}, which is the main subject of this paper. We refer to the family as a whole as \emph{cluster decoders}\footnote{The `clusters' here are those of the cluster expansion. They are not the clusters grown around the defects by the Union-Find decoder \cite{DelfosseNickerson2021}, with which the present construction has nothing in common beyond the word.}.

The couplings are of interest in their own right. As the cutoff is lowered, the best couplings for the blocks which remain must absorb the effects of those discarded, so that they run with the cutoff exactly as couplings do under the renormalization group \cite{Kadanoff1966,WilsonKogut1974,Polchinski1984}. (This is a different use of the renormalization group from that of the decoders of \cite{DuclosCianciPoulin2010,DuclosCianciPoulin2014,BravyiHaah2013,Harrington2004}, which coarse-grain the syndrome in real space; here nothing is coarse-grained, and it is the couplings which flow, under a change of the weight cutoff.) At distance $d = 3$, where everything can be computed exactly, we construct this flow explicitly, and we find that a decoder whose couplings are trained on nothing but decoding outcomes converges in cross-entropy to the flowed couplings. For the purposes of decoding, however, the upshot is that the unrenormalized ``UV'' couplings, which can be computed from the noise model at any distance, decode essentially as well as the renormalized ones, so they are what we use for all larger distances.

\paragraph{Summary of results.} We study the rotated surface code \cite{BombinMartinDelgado2007,Horsman2012} in a memory experiment of $d$ rounds at distance $d$ under uniform circuit-level depolarizing noise of strength $p$, simulated with Stim \cite{Gidney2021Stim}. For reference, on this code, there are $d(d^2 - 1)$ detectors in the memory experiment at distance $d$, and, with this noise model, the physical error rate threshold under MWPM is found to be $p_{\text{th}} = 0.795(1)\%$
and under correlated matching is found to be $p_{\text{th}} = 0.899(1)\%$.
Our two principal results are the following:
\begin{itemize}
  \item \emph{Threshold.} From a finite-size scaling analysis of distances $d = 13$ through $d = 21$, the threshold of the cluster-swap decoder is $p_{\text{th}} = 0.962(3)\%$, with scaling exponent $\nu = 1.0(1)$.

  \item \emph{The gap to the optimal decoder.} At physical error rates $p = 0.2\%$, $0.5\%$ and $0.77\%$ and at distances $d = 5$ through $d = 15$ we determine the logical error rates of both the MLE decoder and the MLD on the same shots as our own, the former exactly and the latter by near-exact sums. The cluster-swap decoder closes between $82\%$ and $99.6\%$ of the gap between them at the thirteen points completed: $96\%$ or more at the two smallest distances, and more than $90\%$ at every point except the three largest distances at $p = 0.2\%$.

\end{itemize}
Alongside these results we also report the error suppression factors $\Lambda$ of all five decoders. For the cluster-swap decoder, $\Lambda = 9.5(2)$ at $p = 0.2\%$ and $2.9(1)$ at $p = 0.5\%$, against $8.08(9)$ and $2.41(6)$ for correlated matching, respectively. Its per-round logical error rate reaches $1.3\times10^{-10}$ at $d = 17$ and $p = 0.2\%$, a factor of $4$ below correlated matching on the same $1.4\times10^{10}$ shots. Finally, we study the tradeoff between accuracy and latency, in which minimum-weight clustering alone makes fewer errors than the search-based decoder Tesseract \cite{Beni2025} at every distance at the two higher error rates, at a small fraction of Tesseract's cost.

There are, of course, still limitations to the current approach. The cluster-swap decoder as implemented here is not a real-time decoder: it takes from tens of microseconds to more than a second per round, depending on the distance and on the error rate, and its libraries occupy up to hundreds of gigabytes and require a substantial precomputation for each distance and noise model. We regard the present paper as establishing what accuracy the cluster expansion affords, and we shall address speed and the size of the libraries in a sequel by distilling the decoder into a neural network.

\paragraph{Organization.} The outline of the rest of this paper is as follows. Section~\ref{sec:expansion} derives the cluster expansion, defines the decoders which follow from its truncations and studies the renormalization-group flow of the couplings at distance $d = 3$. Section~\ref{sec:accuracy} contains our results on accuracy: the threshold, the error suppression factors and the fraction of the gap from the MLE to the MLD which is closed. Section~\ref{sec:latency} examines the tradeoff between latency and accuracy, with emphasis on minimum-weight clustering, and then we conclude in Section~\ref{sec:conclusions}. The construction of the libraries and a complete account of the decoder's settings are collected in Appendix~\ref{app:libraries}, the proofs of the statements of Section~\ref{sec:expansion} in Appendix~\ref{app:proofs}, the settings of the reference decoders, together with the methods by which the MLE and MLD references are computed, in Appendix~\ref{app:references} and lastly the numbers of errors and of shots behind the figures of Section~\ref{sec:accuracy} in Appendix~\ref{app:tables}.

\section{The Cluster Expansion}
\label{sec:expansion}

\subsection{The Partition Function as a Polymer Gas}
\label{sec:polymer}

\paragraph{The decoding problem.} We work with a detector error model in the sense of \cite{Gidney2021Stim}, which is the general setting for stabilizer circuits with Pauli noise. It consists of a set $\mathcal{D}$ of detectors, which are parities of measurement outcomes that are deterministic in the absence of noise, and a set $\mathcal{E}$ of independent error mechanisms, or faults. A mechanism $e$ occurs with probability $p_e < \frac{1}{2}$, flips a nonempty set of detectors $\partial e \subset \mathcal{D}$ and acts on the $k$ logical observables by $\ell(e) \in \mathds{Z}_2^k$, a list of the logical flips. The incidence of mechanisms on detectors forms a hypergraph, with the detectors as vertices and the mechanisms as hyperedges (equivalently, the Tanner graph of the model \cite{Tanner1981}), which is called graph-like when every mechanism flips at most two detectors. A set of mechanisms $E \subset \mathcal{E}$ has boundary $\partial E = \bigoplus_{e \in E}\partial e$, i.e.~the set of detectors flipped an odd number of times, and logical action $\ell(E) = \sum_{e \in E} \ell(e)$, where it is understood that all addition is performed modulo two; the error configuration $E$ occurs with probability
\begin{align}
  \mathcal{P}(E) & =  e^{-w(E)}\prod_{e \in \mathcal{E}}(1-p_e), \\
  w(E) & \equiv \sum_{e \in E} w_e \ \ \text{where} \ \ w_e \equiv \ln\left(\frac{1-p_e}{p_e}\right).
\end{align}
We call $w$ the weight, and we measure it in natural logarithm units (nats). Given the syndrome $S \subset \mathcal{D}$, the set of detectors which fired, the probability of the logical class $\sigma \in \mathds{Z}_2^k$ is proportional to the \emph{sector partition function}
\begin{equation}\label{eq:Zsigma}
  Z_{\sigma}(S) \equiv \sum_{\substack{E \subset \mathcal{E}: \  \partial E = S \\ \ell(E) = \sigma}} e^{-w(E)}.
\end{equation}
The exact maximum-likelihood decoder reports $\argmax_{\sigma} Z_{\sigma}(S)$, while the most-likely-error decoder reports the class $\ell(E^{\ast})$ of the lightest error set $E^{\ast} = \argmin_{\partial E = S} w(E)$. With $F_{\sigma} = -\ln Z_{\sigma}$ a free energy and $w$ an energy, the difference between the MLE and the MLD is the configurational entropy.

It is convenient to assemble the logical sectors into a single object valued in the group algebra of $\mathds{Z}_2^k$. For one logical qubit, to which we restrict in the remainder of the paper since it is the case of the surface-code memory, we write
\begin{equation}
  \mathbf{Z}(S) \equiv Z_0(S) + Z_1(S)\mathbf{g}, \qquad \mathbf{g}^2 = 1,
\end{equation}
so that the product of two such objects composes the sectors by addition modulo two; in our notation, $\sigma = 0$ (resp.~$\sigma = 1$) denotes the absence (resp.~presence) of a logical error. The general case with $k$ logical qubits is treated in Appendix~\ref{app:proofs}, but nothing essential changes.

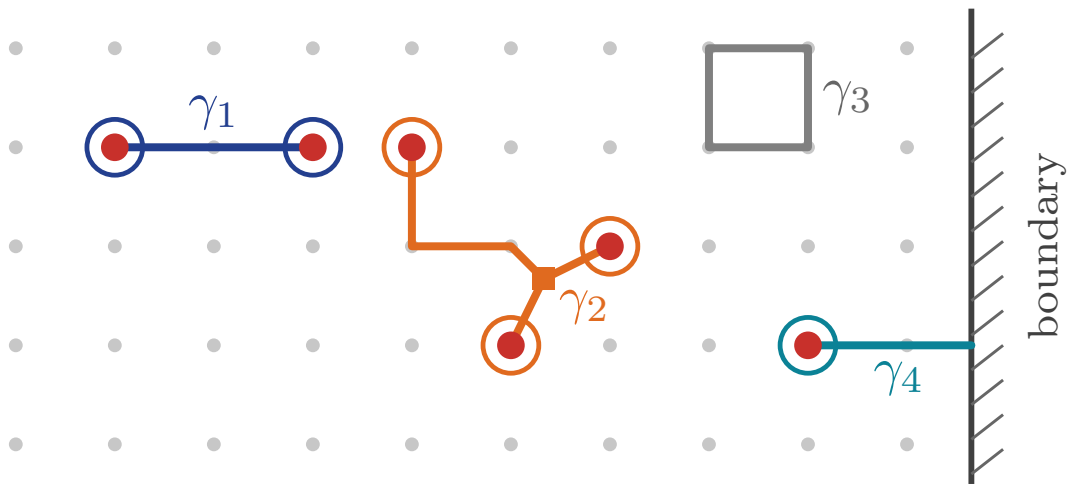
\begin{figure}[tbp]
  \centering
  \begin{tikzpicture}[scale=0.655, every node/.style={font=\footnotesize},
      det/.style={circle, fill=black!22, inner sep=0pt, minimum size=2.6pt},
      fired/.style={circle, fill=firedred, inner sep=0pt, minimum size=5.2pt},
      fault/.style={line width=1.5pt, line cap=round, line join=round},
      hub/.style={rectangle, inner sep=0pt, minimum size=4.2pt},
      halo/.style={circle, draw=#1, line width=0.9pt, inner sep=0pt, minimum size=10.5pt}]
    \foreach \x in {0,...,9} \foreach \y in {0,...,4} \node[det] at (\x,\y) {};
    \draw[black!75, line width=1.1pt] (9.65,-0.4) -- (9.65,4.4);
    \foreach \y in {-0.3,0.05,...,4.25} \draw[black!60, line width=0.55pt] (9.65,\y) -- ++(0.32,0.25);
    \draw[fault, cA] (1,3) -- (2,3) -- (3,3);
    \draw[fault, cB] (5,1) -- (5.33,1.67) -- (6,2) (5.33,1.67) -- (5,2) -- (4,2) -- (4,3);
    \node[hub, fill=cB] at (5.33,1.67) {};
    \draw[fault, black!50] (7,3) -- (8,3) -- (8,4) -- (7,4) -- cycle;
    \draw[fault, cC] (8,1) -- (9,1) -- (9.65,1);
    \foreach \p in {(1,3),(3,3)} {\node[halo=cA] at \p {}; \node[fired] at \p {};}
    \foreach \p in {(5,1),(6,2),(4,3)} {\node[halo=cB] at \p {}; \node[fired] at \p {};}
    \node[halo=cC] at (8,1) {}; \node[fired] at (8,1) {};
    \node[cA, anchor=south, font=\normalsize, inner sep=1pt] at (2,3.12) {$\gamma_1$};
    \node[cB, anchor=north west, font=\normalsize, inner sep=1pt] at (5.42,1.62) {$\gamma_2$};
    \node[black!60, anchor=west, font=\normalsize, inner sep=1pt] at (8.08,3.5) {$\gamma_3$};
    \node[cC, anchor=north, font=\normalsize, inner sep=1pt] at (8.92,0.9) {$\gamma_4$};
    \node[black!75, anchor=south, rotate=90] at (10.78,2) {boundary};
  \end{tikzpicture}
  \caption{An error configuration as a gas of polymers. The dots are detectors, of which the fired ones are drawn large and red, and the colored lines are faults: a fault which flips two detectors is a segment joining them, the fault of $\gamma_2$ which flips three is a star with a square at its center and a fault which flips a single detector ends on the boundary. A polymer is a connected set of faults, and distinct polymers do not touch. The boundary $\partial\gamma$ of a polymer consists of the detectors it flips an odd number of times (circled in its color), so that $\partial\gamma_1$ has two detectors, $\partial\gamma_2$ three and $\partial\gamma_4$ one, while the closed loop $\gamma_3$ has empty boundary and belongs to the vacuum. The fired detectors are thereby partitioned into blocks, one for each open polymer.}
  \label{fig:polymers}
\end{figure}

\paragraph{Polymers.} Call two mechanisms \emph{adjacent} when they flip a common detector, and call a set of mechanisms $\gamma \subset \mathcal{E}$ a \emph{polymer} when it is connected under adjacency. To any polymer $\gamma$ we assign its boundary $\partial\gamma$ (the set of detectors it fires), its support $\mathrm{supp}\,\gamma = \bigcup_{e \in \gamma}\partial e$ (the set of all detectors it touches including unfired ones, i.e.~ones flipped an even number of times) and its activity
\begin{equation}
  \bm{\zeta}(\gamma) \equiv e^{-w(\gamma)}\mathbf{g}^{\ell(\gamma)},
\end{equation}
whose value is, up to normalization, the probability of the polymer occurring and carries its logical sector. Two polymers are \emph{compatible} when their supports are disjoint. Any set of error mechanisms $E$ is the disjoint union of its connected components, which are pairwise-compatible polymers, and conversely any family of pairwise-compatible polymers is the set of components of its union. Since compatible polymers have disjoint boundaries, \eqref{eq:Zsigma} becomes
\begin{equation}\label{eq:polymergas}
  \mathbf{Z}(S) = \sum_{\substack{\Gamma \text{ compatible} \\ \bigsqcup_{\gamma\in\Gamma}\partial\gamma = S}}
  \ \prod_{\gamma \in \Gamma} \bm{\zeta}(\gamma).
\end{equation}
This is the partition function of a gas of polymers with a hard-core interaction, subject to the condition that the boundaries of the polymers present tile the syndrome. The polymers with empty boundary, which are closed loops of faults, form the vacuum (associated to the syndrome $S = \varnothing$), while the polymers with nonempty boundary are the open strings and, at circuit level, the branched objects which terminate on the fired detectors. A visualization is drawn in Figure~\ref{fig:polymers}.

\paragraph{The Mayer expansion.} The logarithm of the partition function of a hard-core polymer gas is given by its cluster expansion \cite{Ursell1927,Mayer1937,MayerMayer1940,GruberKunz1971,KoteckyPreiss1986,Brydges1986,FriedliVelenik2017}, and the only novelty here is the constraint on the boundaries, which we handle with sources. For each detector $i$, introduce a commuting nilpotent variable $h_i$ (where $h_i^2 = 0$), write $h^B \equiv \prod_{i \in B} h_i$ for any subset, or \emph{block}, $B$ of detectors and define the generating function
\begin{equation}\label{eq:Xi}
  \Xi[h] \equiv \sum_{S \subset \mathcal{D}} \mathbf{Z}(S)h^S = \sum_{\Gamma \text{ compatible}}\ \prod_{\gamma \in \Gamma} \bm{\zeta}(\gamma)h^{\partial\gamma},
\end{equation}
which is an unconstrained polymer gas with activities $\bm{\zeta}(\gamma)h^{\partial\gamma}$. In the language of field theory, $\Xi[h]$ is the generating functional of the correlation functions $\mathbf{Z}(S)$, with the syndrome playing the role of the source, and its logarithm generates the connected correlation functions. Accordingly, we define the \emph{connected correlation functions} $\mathbf{c}(B)$ via
\begin{equation}\label{eq:lnXi}
  \ln \Xi[h] = \ln\mathbf{Z}(\varnothing) + \sum_{\varnothing \neq B \subset \mathcal{D}} \mathbf{c}(B) h^B.
\end{equation}
Then, exponentiating \eqref{eq:lnXi}, using $h_i^2 = 0$ to ensure that no detector is used twice, at once gives the previously advertised expansion,
\begin{equation}\label{eq:expansion}
  \mathbf{Z}(S) = \mathbf{Z}(\varnothing)\sum_{P \in \Pi(S)}\prod_{B \in P}\mathbf{c}(B),
\end{equation}
now written with the sectors properly taken into account. For instance, for a syndrome of two fired detectors, it reads $\mathbf{Z}(\{i,j\})/\mathbf{Z}(\varnothing) = \mathbf{c}(\{i\})\mathbf{c}(\{j\}) + \mathbf{c}(\{i,j\})$ --- either each detector is covered by its own polymer, or a single polymer joins the two. Writing $\mathbf{m}(S) \equiv \mathbf{Z}(S)/\mathbf{Z}(\varnothing)$ and labeling a block by its detectors as subscripts, the first few connected correlation functions are
\begin{equation}\label{eq:cumulants}
  \begin{aligned}
    \mathbf{c}_i & = \mathbf{m}_i \\
    \mathbf{c}_{ij} & = \mathbf{m}_{ij} - \mathbf{m}_i\mathbf{m}_j \\
    \mathbf{c}_{ijk} & = \mathbf{m}_{ijk} - \mathbf{m}_{ij}\mathbf{m}_k - \mathbf{m}_{ik}\mathbf{m}_j \\
    & \quad - \mathbf{m}_{jk}\mathbf{m}_i + 2\mathbf{m}_i\mathbf{m}_j\mathbf{m}_k,
  \end{aligned}
\end{equation}
and so on. In mathematics, \eqref{eq:expansion} is nothing but the combinatoric relation between moments and cumulants \cite{Kubo1962,Speed1983}, with the normalized sector partition functions playing the role of the moments and the connected correlation functions that of the cumulants. In physics, \eqref{eq:expansion} is the statement that the generating functional of all correlation functions is the exponential of the generating functional of the connected ones, commonly known as the linked-cluster theorem \cite{Goldstone1957,Hubbard1957}; when the only nonvanishing connected correlation function is that of two points, as for a free field, it reduces to Wick's theorem \cite{Isserlis1918,Wick1950}, the sum over all pairings. It can be inverted block-by-block by M\"{o}bius inversion on the lattice of partitions \cite{Rota1964}, and so the $\mathbf{c}(B)$ exist and are unique as soon as $\mathbf{Z}(\varnothing)$ is known to be invertible, which we show in Appendix~\ref{app:proofs} to be true for any detector error model. We stress three properties of \eqref{eq:expansion}:
\begin{itemize}
  \item It is exact. No assumption has been made about the code, the circuit or the number of logical observables, beyond the independence of the mechanisms which defines a detector error model.

  \item The couplings are \emph{syndrome-independent} --- $\mathbf{c}(B)$ depends on the block $B$ and on the noise model, and on nothing else. The entire dependence of the right-hand side of \eqref{eq:expansion} on the syndrome is in the range of the sum.

  \item The couplings are local and are given explicitly by the Mayer series \cite{Mayer1937,MayerMayer1940},
  \begin{equation}\label{eq:mayer}
    \mathbf{c}(B) = \sum_{n = 1}^{\infty}\!\frac{1}{n!}\hspace{-5pt}\sum_{\substack{(\gamma_1,\dotsc,\gamma_n) \\ \bigsqcup_i \partial\gamma_i = B}}\hspace{-8pt}U(\gamma_1,\dotsc,\gamma_n)\!\prod_{i=1}^n \bm{\zeta}(\gamma_i),
  \end{equation}
  where $U$ is the Ursell function \cite{Ursell1927}, here given by the sum of $(-1)^{\#\text{edges}}$ over the connected spanning subgraphs of the incompatibility graph of $(\gamma_1,\dots,\gamma_n)$, which vanishes unless the polymers form a connected \emph{cluster}. The first term, $n = 1$ with $U = 1$, is the sum over all polymers with boundary exactly $B$. The second, $n = 2$ with $U = -1$, subtracts the pairs of touching polymers which the product of two couplings would otherwise count but which the hard core forbids; it includes pairs in which one polymer is closed, which dress the block by the vacuum fluctuations in its vicinity. Higher-order terms correct for intersecting triples, and so on. In other words, the Mayer series \eqref{eq:mayer} is a combinatoric construction which builds up the connected correlation functions via inclusion/exclusion. Since only connected clusters contribute, the couplings of large or widely separated blocks are exponentially small; it is this property which makes a useful library finite in practice. Moreover, the clusters of closed polymers alone sum to $\ln\mathbf{Z}(\varnothing)$. We measure the size of a coupling by its \emph{weight}
  \begin{equation}\label{eq:weight}
    \hat{w}_{\sigma}(B) \equiv -\ln|c_{\sigma}(B)|,
  \end{equation}
  in nats, where $c_{\sigma}(B)$ is the component of $\mathbf{c}(B)$ in the sector $\sigma$. The absolute value is needed because the sign of a coupling is not definite, as is familiar for connected correlation functions; for instance, at distance $d = 3$ and $p = 0.77\%$, of the $9{,}640$ components of weight at most $16$ nats, $3{,}740$ are negative.
  
  \hspace{5pt} In practice, the series for a given block might be dominated by its first term at the lightest polymers. If $w_\sigma(B)$ represents the minimum weight of a polymer with boundary $B$ and logical action $\sigma$, and $N_{\sigma}(B)$ the number of such polymers attaining it, then
  \begin{equation}\label{eq:saddle}
    c_{\sigma}(B) \approx N_\sigma(B)e^{-w_{\sigma}(B)},
  \end{equation}
  which we call the \emph{saddle-point}, or bare, value of the coupling. Note that the weight of this value is $\hat{w}_{\sigma}(B) = w_{\sigma}(B) - \ln N_{\sigma}(B)$, which lies below the weight $w_{\sigma}(B)$ of the lightest polymer itself whenever that polymer is degenerate; to distinguish the two, we refer to $w_{\sigma}(B)$ as the \emph{saddle-point weight} of the component $(B,\sigma)$. The exact connected correlation functions, by contrast, we call the \emph{UV couplings}, for a reason which will become clear in Section~\ref{sec:rg}; it must be checked directly whether the saddle-point coupling is a reasonable approximation to the UV coupling, which will certainly not be the case when the UV coupling is in fact negative.
\end{itemize}

\paragraph{The decision.} For a single logical qubit, use the linear combinations $Z_{\pm} \equiv Z_0 \pm Z_1$ and $c_{\pm} \equiv c_0 \pm c_1$, which diagonalize the product in the group algebra. Then \eqref{eq:expansion} is a pair of ordinary scalar identities,
\begin{equation}\label{eq:pm}
  Z_{\pm}(S) = Z_{\pm}(\varnothing)\sum_{P \in \Pi(S)}\prod_{B \in P} c_{\pm}(B),
\end{equation}
and, since $Z_{\pm}(\varnothing) > 0$ (which we prove in Appendix~\ref{app:proofs}), the maximum-likelihood decision is simply the sign of the ``$-$'' sum, i.e.
\begin{equation}\label{eq:decision}
  \hat{\sigma}_{\mathrm{MLD}}(S) = 0 \ \ \Longleftrightarrow \ \ \sum_{P \in \Pi(S)}\prod_{B \in P} c_-(B) > 0.
\end{equation}
The vacuum has dropped out, so that no decision can depend on it. Furthermore, we shall measure how confident a syndrome's decision is by the logit
\begin{equation}\label{eq:logit}
  X(S) \equiv \ln Z_1(S) - \ln Z_0(S),
\end{equation}
in terms of which the probabilities of the two classes differ by $\left|\frac{Z_-}{Z_+}\right| = \tanh\left(\frac{|X|}{2}\right)$. Whereas the decision, determined by the sign of $X(S)$, does not depend on the vacuum $Z_{\sigma}(\varnothing)$, the confidence of that decision, determined by the magnitude of $X(S)$, does.

\subsection{Decoders from Truncation}
\label{sec:decoders}

The cluster expansion \eqref{eq:expansion} trades one intractable sum, over error configurations, for another, over partitions. What has been gained is that the second sum is organized by weight in a way which the first is not --- the couplings can be precomputed and truncated, and the sum over partitions can be truncated around its dominant term. Each level of truncation is a decoder.

\paragraph{The library.} A \emph{library} $\mathcal{L}_L$ at cutoff $L$ consists of every block component $(B,\sigma)$ whose weight \eqref{eq:weight} is at most $L$ nats, i.e.~every component with $|c_{\sigma}(B)| \geqslant e^{-L}$, each with its coupling; every other component is set to zero. The components are judged individually, so that a block may be present in one sector and absent in the other. This definition presupposes knowledge of the couplings, however, and the libraries of this paper were selected by a criterion which is simpler algorithmically: we enumerate polymers in order of weight, up to the symmetries of the code, and keep every component whose saddle-point weight obeys $w_{\sigma}(B) \leqslant L$. The multiplicities and the heavier clusters lower the weight of a typical component below its saddle-point weight, so that a library selected in this way lacks some of the components which the definition calls for. At $d = 3$, where the comparison can be made exactly, it holds between $59\%$ and $86\%$ of them for cutoffs from $12$ to $22$ nats, and enumerating to $L + 2$ instead recovers $95\%$ or more; the effect on decoding is shown in Section~\ref{sec:rg}. The number of library components grows exponentially with $L$, by a factor of roughly $2$ per nat, and at a fixed cutoff somewhat faster than the volume $d^3$ of the experiment: for the surface code at $p = 0.2\%$ the libraries at $L = 30$ nats hold from $3.5\times10^{7}$ components at $d = 5$ to $6.7\times10^{9}$ at $d = 17$ (see Table~\ref{tab:libsize}). For the couplings, instead of the saddle-point values \eqref{eq:saddle}, we use the Mayer series \eqref{eq:mayer} summed over all clusters of at most three polymers whose total weight is below a second cutoff $W \geqslant L$. At $d = 3$, where all $2^{25}$ UV couplings are computable exactly, even these \emph{polymer sums} truncated to clusters of at most two polymers, with $W = 24$ nats, reproduce the components of saddle-point weight up to $16$ nats, on blocks of at most six detectors, to within $0.2\%$ at the median, whereas the saddle-point values are off by $28\%$. Blocks of one and two detectors are kept at every weight, since without them some syndromes would admit no partition at all, and the heaviest of them receive their couplings from sums over paths. The details, and the specific libraries used for each result, are given in Appendix~\ref{app:libraries}.

\paragraph{Minimum-weight clustering.} The dominant term of the sum over partitions is the lightest one. By a partition of the syndrome $S$ into components of the library we mean a set $P$ of components $(B,\sigma) \in \mathcal{L}_L$ whose blocks partition $S$; its sector is the sum of the sectors of its components, and its weight is $w(P) \equiv \sum_{(B,\sigma) \in P}\hat{w}_{\sigma}(B)$, with the weights of \eqref{eq:weight}. \emph{Minimum-weight clustering} finds the lightest such partition,
\begin{equation}\label{eq:mwc}
  P^* \equiv \argmin_{\substack{P \subset \mathcal{L}_L \\ \bigsqcup_{(B,\sigma) \in P}B = S}} \ w(P),
\end{equation}
and reports its sector. This step is a set-partitioning problem, which we solve exactly as an integer program: there is one binary variable for each library component all of whose detectors fired, equal to one when the component belongs to $P$, as well as one constraint for each fired detector, namely stating that it belongs to exactly one of the components chosen. If the variables are allowed to take any value between zero and one, then the problem becomes a linear program, the so-called linear relaxation of the integer program, whose minimum $w_{\mathrm{LP}} \leqslant w(P^*)$ is found quickly and which comes with one dual variable $\pi_i$ for each fired detector, obeying $\sum_{i \in S}\pi_i = w_{\mathrm{LP}}$. The $\pi_i$ distribute the weight of the syndrome over its detectors in such a way that the \emph{reduced cost} $r_{\sigma}(B) \equiv \hat{w}_{\sigma}(B) - \sum_{i \in B}\pi_i$ of every component is nonnegative, and they will be of use below, since the weight of any partition is then $w(P) = w_{\mathrm{LP}} + \sum_{(B,\sigma) \in P}r_{\sigma}(B)$. In particular, when the relaxation happens to be solved by $P^*$ itself, as it often is, the reduced costs vanish on $P^*$ and the excess weight of any other partition over $P^*$ is the sum of the reduced costs of its components.

There are two limits in which MWC reduces to known decoders. If the library is restricted to blocks of at most two detectors with their saddle-point weights, then \eqref{eq:mwc} is a minimum-weight perfect matching, on the graph whose edges are the blocks of two detectors and the blocks of one (joined to the boundary); for a graph-like error model this is MWPM itself\footnote{The detector error model of the surface code under circuit-level noise is not graph-like, since for instance a $Y$-error fires detectors of both the $X$- and the $Z$-type checks. Matching decoders first decompose every such mechanism into graph-like ones, and correlated matching then restores the correlation between the two sublattices approximately, by reweighting one matching problem according to the solution of the other \cite{Fowler2013}. Minimum-weight clustering needs no decomposition: if the blocks of three and four detectors fired by single mechanisms are kept in the library alongside those of one and two, then \eqref{eq:mwc} minimizes the weight jointly over both sublattices, which is the problem that correlated matching solves approximately.}. If instead the library is complete and each coupling is replaced by $e^{-w_{\sigma}(B)}$, then the lightest partition is the partition induced by the lightest error, and hence MWC reduces to the MLE decoder. With a finite cutoff and saddle-point couplings MWC is therefore an approximation to the MLE decoder; with the multiplicities of \eqref{eq:saddle}, or with the polymer sums, it already goes beyond it, since each block then carries the entropy of the polymers which realize it.

In addition to $P^*$ we shall also need the lightest partition $P'$ whose sector is the opposite one, which is found by the same program with a parity constraint, from which we then define the \emph{gap}
\begin{equation}
  G \equiv w(P') - w(P^*) \geqslant 0.
\end{equation}
The gap measures how far apart the single most-dominant clusterings in the two sectors are. The only way for the opposite sector to overpower the lightest sector is then via a sufficiently-large entropic enhancement, where ``sufficiently-large'' is characterized by the size of the gap.

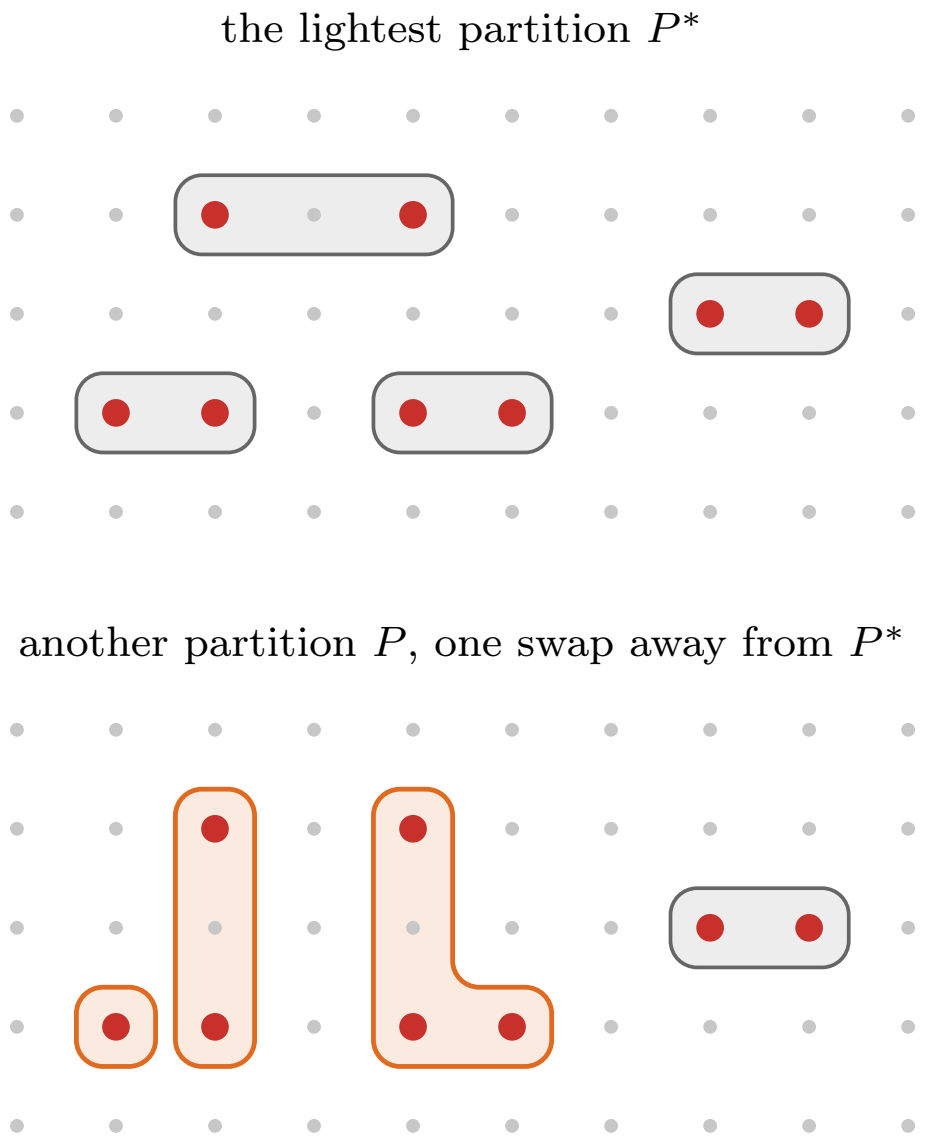
\begin{figure}[tbp]
  \centering
  \begin{tikzpicture}[scale=0.655, every node/.style={font=\footnotesize},
      det/.style={circle, fill=black!22, inner sep=0pt, minimum size=2.6pt},
      fired/.style={circle, fill=firedred, inner sep=0pt, minimum size=5.2pt},
      blk/.style={rounded corners=5pt, fill=black!7, draw=black!60, line width=0.7pt},
      new/.style={rounded corners=5pt, fill=cB!14, draw=cB, line width=0.9pt}]
    \begin{scope}
      \begin{scope}[on background layer]
        \draw[blk] (0.6,0.6) rectangle (2.4,1.4); \draw[blk] (3.6,0.6) rectangle (5.4,1.4); \draw[blk] (1.6,2.6) rectangle (4.4,3.4); \draw[blk] (6.6,1.6) rectangle (8.4,2.4);
      \end{scope}
      \foreach \x in {0,...,9} \foreach \y in {0,...,4} \node[det] at (\x,\y) {};
      \foreach \p in {(1,1),(2,1),(4,1),(5,1),(2,3),(4,3),(7,2),(8,2)} \node[fired] at \p {};
      \node[anchor=mid] at (4.5,4.85) {the lightest partition $P^*$};
    \end{scope}
    \begin{scope}[yshift=-6.2cm]
      \begin{scope}[on background layer]
        \draw[new] (0.6,0.6) rectangle (1.4,1.4); \draw[new] (1.6,0.6) rectangle (2.4,3.4); \draw[new] (3.6,0.6) -- (5.4,0.6) -- (5.4,1.4) -- (4.4,1.4) -- (4.4,3.4) -- (3.6,3.4) -- cycle; \draw[blk] (6.6,1.6) rectangle (8.4,2.4);
      \end{scope}
      \foreach \x in {0,...,9} \foreach \y in {0,...,4} \node[det] at (\x,\y) {};
      \foreach \p in {(1,1),(2,1),(4,1),(5,1),(2,3),(4,3),(7,2),(8,2)} \node[fired] at \p {};
      \node[anchor=mid] at (4.5,4.85) {another partition $P$, one swap away from $P^*$};
    \end{scope}
  \end{tikzpicture}
  \caption{A swap. Top: the lightest partition $P^*$ of a syndrome of eight fired detectors (red) into four blocks (gray). Bottom: another partition $P$ of the same syndrome. Three blocks of $P^*$ have been exchanged for three other blocks (orange) with the same union, while the fourth block is common to both. Every partition differs from $P^*$ by a set of such swaps, no two of which share a block of $P^*$.}
  \label{fig:swap}
\end{figure}

\paragraph{The swap gas.} Let $P$ be any partition of $S$ into library blocks. The blocks of $P$ which are not in $P^*$, together with the blocks of $P^*$ which are not in $P$, decompose uniquely into connected components, each of which is a pair $s = (s^-, s^+)$ of a set $s^-$ of blocks of $P^*$ and a set $s^+$ of other blocks with exactly the same union. We call such a minimal exchange a \emph{swap}, and two swaps are compatible when they involve disjoint sets of blocks of $P^*$, as illustrated in Figure~\ref{fig:swap}. Partitions are thus in one-to-one correspondence with families of pairwise compatible swaps, and
\begin{equation}\label{eq:swapgas}
  \begin{aligned}
    \sum_P\prod_{B \in P}c_{\pm}(B) & = \left[\prod_{B \in P^*}c_{\pm}(B)\right] \\
    & \qquad \times \sum_{\substack{\{s\} \\ \text{compatible}}}\prod_s\rho_{\pm}(s),
  \end{aligned}
\end{equation}
where
\begin{equation}
\rho_{\pm}(s) \equiv \frac{\prod_{B \in s^+}c_{\pm}(B)}{\prod_{B \in s^-}c_{\pm}(B)}.
\end{equation}
The sum over partitions is therefore itself the partition function of a hard-core polymer gas, in which the polymers are the swaps and the sites are the blocks of $P^*$. The activity of a swap is suppressed by its excess weight, which is the sum of the reduced costs of the blocks it introduces, so that this second gas can again be truncated by weight. The number of swaps within a given excess nevertheless grows quickly with that excess and with the size of the syndrome, and on the hardest shots it is their enumeration which dominates the cost of the decoder.

The \emph{swap gas} is the truncation of \eqref{eq:swapgas} to the swaps which introduce at most $K$ blocks and whose excess weight is at most $r$ nats. To these we add the swaps which lead from $P^*$ to $P'$ and to the partitions near $P'$, so that the saddle point of the opposite sector and its own fluctuations are always included, however far $P'$ may be from $P^*$. The truncated sum is then evaluated \emph{exactly}, by eliminating the blocks of $P^*$ one at a time while keeping track of the swaps left open, for both signs in \eqref{eq:swapgas}; the result is a logit $X_{\mathrm{gas}}(S)$, whose sign determines the decision. By construction, the swap gas converges to the full sum over partitions of the library as $K$ and $r$ are increased.

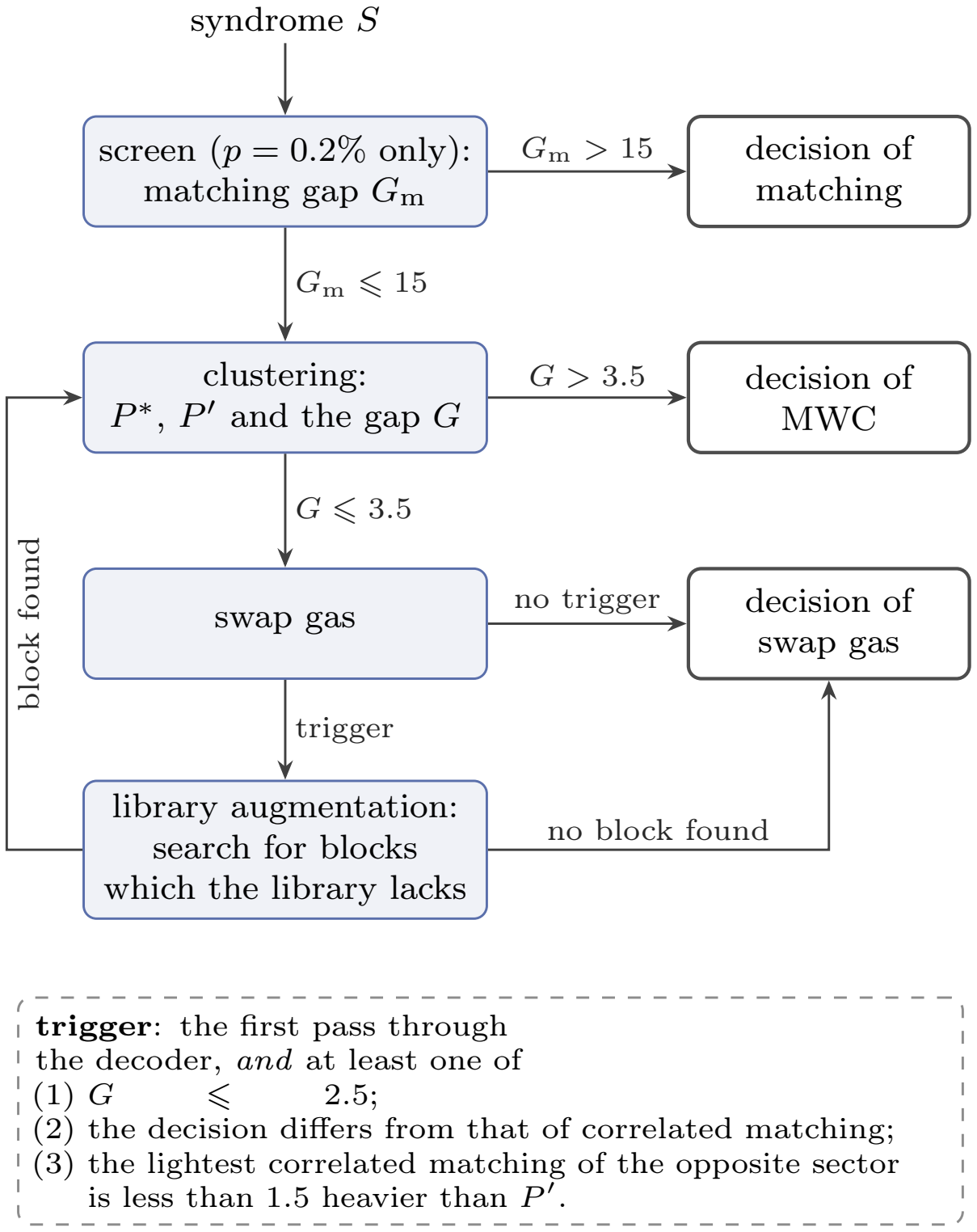
\begin{figure}[tbp]
  \centering
  \begin{tikzpicture}[font=\footnotesize, >={Stealth[length=4.5pt, width=3.6pt]}, line width=0.55pt,
      stage/.style={draw=cA!75, fill=cA!7, rounded corners=3pt, align=center, minimum width=3.3cm, minimum height=0.9cm, inner sep=3pt},
      res/.style={draw=black!70, fill=white, rounded corners=3pt, align=center, minimum width=2.3cm, minimum height=0.9cm, inner sep=3pt, line width=0.8pt},
      flow/.style={->, draw=black!75},
      lab/.style={font=\scriptsize, inner sep=2pt, text=black!85}]
    \node[stage] (scr) at (0,0) {screen ($p = 0.2\%$ only): \\ matching gap $G_{\mathrm{m}}$};
    \node[stage] (clu) at (0,-1.85) {clustering: \\ $P^*$, $P'$ and the gap $G$};
    \node[stage] (gas) at (0,-3.7) {swap gas};
    \node[stage] (aug) at (0,-5.55) {library augmentation: \\ search for blocks \\ which the library lacks};
    \node[res] (omat) at (4.45,0) {decision of \\ matching};
    \node[res] (omwc) at (4.45,-1.85) {decision of \\ MWC};
    \node[res] (ogas) at (4.45,-3.7) {decision of \\ swap gas};
    \draw[flow] (0,1.05) -- (scr); \node[anchor=south, inner sep=1pt] at (0,1.05) {syndrome $S$};
    \draw[flow] (scr) -- node[lab, above] {$G_{\mathrm{m}} > 15$} (omat);
    \draw[flow] (scr) -- node[lab, right] {$G_{\mathrm{m}} \leqslant 15$} (clu);
    \draw[flow] (clu) -- node[lab, above] {$G > 3.5$} (omwc);
    \draw[flow] (clu) -- node[lab, right] {$G \leqslant 3.5$} (gas);
    \draw[flow] (gas) -- node[lab, above] {no trigger} (ogas);
    \draw[flow] (gas) -- node[lab, right] {trigger} (aug);
    \draw[flow] (aug.east) -| node[lab, pos=0.25, above] {no block found} (ogas.south);
    \draw[flow] (aug.west) -- ++(-0.62,0) |- (clu.west);
    \node[lab, rotate=90] at (-2.10,-3.7) {block found};
    \node[draw=black!45, dashed, rounded corners=3pt, align=left, text width=7.45cm, inner sep=4pt, font=\scriptsize, anchor=north] at (1.68,-6.75)
      {\textbf{trigger}: the first pass through the decoder, \emph{and} at least one of \\
       (1) $G \leqslant 2.5$; \\
       (2) the decision differs from that of correlated matching; \\
       (3) \parbox[t]{6.92cm}{\raggedright the lightest correlated matching of the opposite sector is less than $1.5$ heavier than $P'$.}};
  \end{tikzpicture}
  \caption{The stages of the cluster-swap decoder on one shot, with the settings \eqref{eq:settings}; gaps and weights are in nats. The screen is used at $p = 0.2\%$ only, where it keeps the decision of matching when plain and correlated matching agree, and its threshold is larger at $d \geqslant 15$. Clustering finds the lightest partitions $P^*$ and $P'$ of the two sectors and their gap $G$. The swap gas is evaluated with $r = 14$ for $G \leqslant 2.5$ and $r = 10$ above. The library augmentation computes the lightest polymer of each block it finds exactly and adds the blocks with their saddle-point values; the second pass through clustering and the swap gas is never followed by another augmentation. Trigger (2) is not used at $p = 0.77\%$. Triggers (2) and (3) are also checked on the shots with $G > 3.5$, on which the library augmentation then follows the decision of MWC in the same way. The stages are described in more detail in Appendix~\ref{app:libraries}.}
  \label{fig:stages}
\end{figure}

\paragraph{The cluster-swap decoder.} When the gap $G$ is large, the opposite sector is suppressed by $e^{-G}$, and only a correspondingly large entropy could overturn the saddle point; when it is small, however, the fluctuations decide. Accordingly, the \emph{cluster-swap decoder} evaluates the swap gas only where it matters ---
\begin{equation}\label{eq:settings}
  \begin{array}{r@{: \quad}l}
    G \leqslant 2.5 & \text{swap gas with } r = 14 \\
    2.5 < G \leqslant 3.5 & \text{swap gas with } r = 10 \\
    G > 3.5 & \text{the decision of MWC},
  \end{array}
\end{equation}
with $G$ and $r$ in nats. These are the settings used for every result in Sections~\ref{sec:lambda} and \ref{sec:gap}; the remaining parameters are listed in Appendix~\ref{app:libraries}, and the stages of the decoder are drawn in Figure~\ref{fig:stages}. The gas is needed on only a minority of shots: on $14\%$ of them at distance $d = 5$ and $p = 0.77\%$, on $0.4\%$ at $d = 11$ and $p = 0.5\%$ and on fewer still at larger distances and at lower error rates (see Figure~\ref{fig:gasfraction}), and the minimum-weight clustering is computed and recorded on every shot so that the two decoders are always compared on identical shots.

\begin{table}[tbp]
  \centering
  \caption{The truncations of the sum over partitions of a library of cutoff $L$ and the decoders they define. Here, $K$ and $r$ bound the size and the excess weight of a swap. The limit of MWC is the MLE only when every coupling is $e^{-w_{\sigma}(B)}$, the contribution of the single lightest polymer of its component; with the polymer sums used in this paper, MWC already carries part of the entropy of each block, and it usually makes fewer errors than the MLE at finite $L$ (Section~\ref{sec:gap}).}
  \label{tab:truncations}
  \small\setlength{\tabcolsep}{2.6pt}
  \begin{tabular}{@{}lll@{}}
    \toprule
    partitions kept & decoder & limit \\
    \midrule
    the lightest, $P^*$ & MWC & \parbox[t]{99.2pt}{\raggedright MLE, as $L \rightarrow \infty$, \\ if $c_{\sigma}(B) = e^{-w_{\sigma}(B)}$} \\[10pt]
    $P^*$ and swaps & cluster-swap & \parbox[t]{99.2pt}{\raggedright full sum, as $K, r \rightarrow \infty$} \\[2pt]
    all & full sum & \parbox[t]{99.2pt}{\raggedright MLD, as $L \rightarrow \infty$, \\ with the UV couplings} \\[10pt]
    \bottomrule
  \end{tabular}
\end{table}

The three levels of truncation, and the limits in which each becomes a known decoder, are summarized in Table~\ref{tab:truncations}. Two refinements complete our cluster-swap decoder. First, a finite library will occasionally lack a block which a particular shot needs, typically one just above the cutoff. On the shots with a small gap, and on the few others which meet one of the triggers listed in Appendix~\ref{app:libraries}, the decoder therefore searches the regions in which $P^*$ and $P'$ differ, and the regions singled out by the matching solutions, for blocks absent from the library, and computes the lightest polymer of each such block exactly. Only if it finds such a block does it add the blocks, with their saddle-point values, and repeat the clustering and the gas; otherwise the first decision stands. Second, at the lowest error rates, where at the largest distance more than $10^{10}$ shots are required to observe logical errors, the shots on which matching is unambiguous by a wide margin are decided by matching and never reach the cluster decoder; this \emph{screen} is described in Section~\ref{sec:lambda}.

\subsection{Renormalization-Group Flow at \texorpdfstring{$\bm{d = 3}$}{d = 3}}
\label{sec:rg}

At distance $d = 3$ the surface-code memory experiment has $24$ detectors and $219$ error mechanisms, and every quantity introduced above can be computed exactly: the sector partition functions of all $2^{24}$ syndromes, the connected correlation functions $\mathbf{c}(B)$ of all $2^{24}$ blocks by inversion of \eqref{eq:expansion} and the decisions of the truncated expansions on every syndrome weighted by its exact probability. We use this laboratory to answer three questions below. Throughout this subsection we fix $p = 0.77\%$, and logical error rates are per round (see \eqref{eq:perround} below) and quoted relative to that of the exact MLD, which is $1.1077\%$ per round.

\begin{figure}[tbp]
  \centering
  \begin{tikzpicture}
    \begin{groupplot}[group style={group size=1 by 2, vertical sep=2.05cm}, width=0.97\columnwidth, ymode=log, grid=major,
      every axis plot/.append style={every mark/.append style={scale=0.75}},
      xlabel={cutoff $L$ (nats)}, xlabel style={yshift=3pt}, ylabel={excess over the MLD (\%)}, title style={font=\small, yshift=-5.5pt}]
      \nextgroupplot[title={accuracy of the four sets of couplings}, grid=both, height=7.2cm, xmin=5.2, xmax=18.8, xtick={6,8,10,12,14,16,18}, ymin=4e-4, ymax=3000, legend style={at={(0.985,0.992)}, anchor=north east, font=\scriptsize, row sep=-1.6pt, inner sep=2pt}]
        \addplot[sMWC] table[col sep=comma, x=L, y=saddle_mwc] {data/d3_excess_main.csv};
        \addlegendentry{\shortstack[l]{saddle point, \\ MWC only}}
        \addplot[sMWPM] table[col sep=comma, x expr=\thisrow{L}-0.3, y=saddle_sum] {data/d3_excess_main.csv};
        \addlegendentry{saddle point}
        \addplot[sTRAIN] table[col sep=comma, x expr=\thisrow{L}-0.1, y=trained_sum] {data/d3_excess_main.csv};
        \addlegendentry{trained}
        \addplot[sFLOW] table[col sep=comma, x expr=\thisrow{L}+0.1, y=flowed_sum] {data/d3_excess_main.csv};
        \addlegendentry{RG-flowed}
        \addplot[sCS] table[col sep=comma, x expr=\thisrow{L}+0.3, y=uv_sum] {data/d3_excess_main.csv};
        \addlegendentry{UV}
      \nextgroupplot[title={UV couplings up to $L = 30$}, height=5.6cm, xmin=5, xmax=31, xtick={6,10,14,18,22,26,30}, ymin=1e-11, ymax=150, ytick={1e-10,1e-8,1e-6,1e-4,1e-2,1,100}, legend pos=south west]
        \addplot[no marks, cCS, line width=0.5pt, dashed, forget plot] table[col sep=comma, x=L, y=fit_a] {data/d3_excess_fit.csv};
        \addplot[no marks, cCS, line width=0.5pt, dashed, forget plot] table[col sep=comma, x=L, y=fit_b] {data/d3_excess_fit.csv};
        \addplot[sCS, only marks] table[col sep=comma, x=L, y=uv_a] {data/d3_excess_uv.csv};
        \addlegendentry{UV, selected by $w_{\sigma}(B) \leqslant L$}
        \addplot[sCS, only marks, every mark/.append style={fill=white, fill opacity=1, draw=cCS, line width=0.6pt}] table[col sep=comma, x=L, y=uv_b] {data/d3_excess_uv.csv};
        \addlegendentry{UV, selected by $\hat{w}_{\sigma}(B) \leqslant L$}
    \end{groupplot}
  \end{tikzpicture}
  \caption{$d = 3$, $p = 0.77\%$, exact over all $2^{24}$ syndromes: the excess of the per-round logical error rate over that of the MLD as a function of the library cutoff $L$. Upper panel: saddle-point couplings read out by the lightest partition $P^*$ alone (minimum-weight clustering) and by the sum over partitions, and the trained, the flowed and the UV couplings, all three read out by the sum; the four sums are displaced horizontally from one another, since they would otherwise overlap. Lower panel: the UV couplings over the full range of cutoffs, for libraries whose components are selected by their saddle-point weight, as in the rest of this paper, and by their weight \eqref{eq:weight}; the dashed lines are the exponentials $e^{-0.88(1)L}$ and $e^{-1.04(2)L}$ fitted to $L \geqslant 10$, whose uncertainties are the standard errors of the slopes from the scatter of the exact points about the lines.}
  \label{fig:d3excess}
\end{figure}
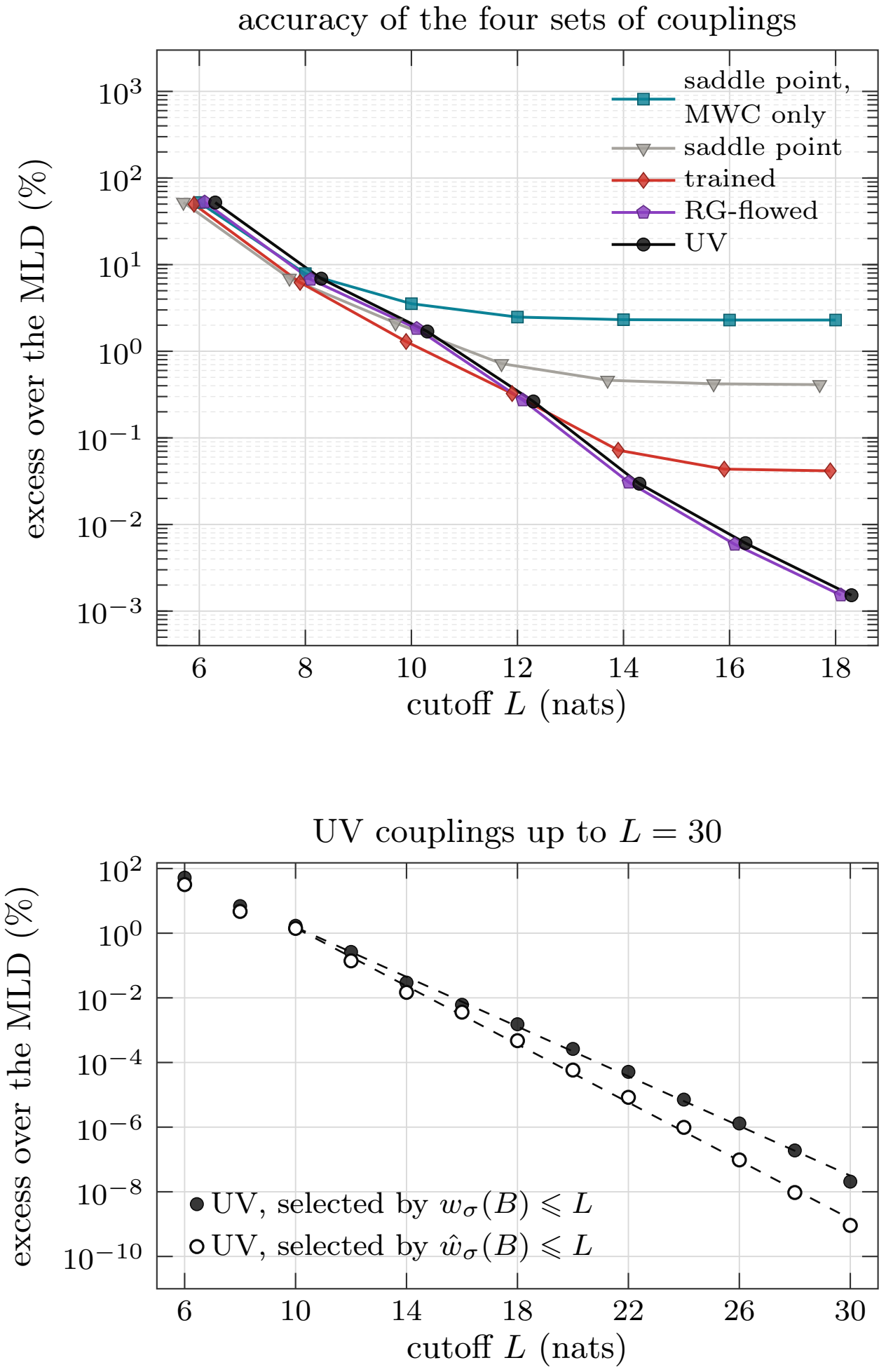

\paragraph{Convergence in the cutoff.} The upper panel of Figure~\ref{fig:d3excess} shows the excess of the per-round logical error rate over that of the MLD as a function of the cutoff $L$, for the full sum over partitions of the library. With saddle-point couplings the excess falls from $52\%$ at $L = 6$ to $0.72\%$ at $L = 12$ and then saturates near $0.4\%$; what remains is the error of the saddle-point values themselves, which no enlargement of the library can remove. With the UV couplings there is no such floor, and the truncated expansion converges to the MLD exponentially in the cutoff (lower panel): from $L = 10$ to $L = 30$ the excess falls by eight orders of magnitude, as $e^{-0.88(1)L}$, with no sign of curvature. For a library selected by the true weights of its components, as the definition of Section~\ref{sec:decoders} demands, the convergence is faster still, as $e^{-1.04(2)L}$, close to the rate $e^{-L}$ expected when the only error of the truncation is the omission of the components with $|c_{\sigma}(B)| < e^{-L}$, so that at $L = 22$ the excess is six times smaller than that of the library selected by saddle-point weight at the same cutoff; the latter performs about as well as the former does at a cutoff lower by $2$ nats. The polymer sums of Section~\ref{sec:decoders}, computed from the noise model without reference to the exact answer, reproduce the excess found with the exact UV couplings at $L = 16$ and $L = 20$ when clusters of at most two polymers and total weight up to $24$ nats are kept. Minimum-weight clustering, which keeps a single partition, saturates instead at $2.3\%$ above the MLD, which is the cost at $d = 3$ of discarding the fluctuations.

\paragraph{The flow of the couplings.} When the library is truncated at a low cutoff, the UV couplings are no longer the best choice for the blocks which remain. The discarded blocks would have contributed to the partition function of many syndromes, and the retained couplings can partly compensate for their absence. This is precisely the logic of the Wilsonian renormalization group of effective field theory \cite{WilsonKogut1974,Wilson1975,Polchinski1984}: lowering the cutoff\footnote{In effective field theory, the cutoff is traditionally called `$\Lambda$'. However, in quantum error correction, the symbol `$\Lambda$' usually refers to the error suppression factor. Thus, we reserve $\Lambda$ for the latter meaning, choosing to write the cutoff in Latin script as `$L$' instead.} generates a flow $\mathbf{c}(B) \to \mathbf{c}_L(B)$ on the space of couplings, obtained via a matching condition, with the UV couplings as the initial condition at $L = \infty$, whence their name. We define the flowed couplings $\mathbf{c}_L$ as those which make the truncated expansion reproduce the exact joint distribution of syndromes and logical classes as closely as possible, in the sense of minimizing its relative entropy from the exact distribution over all $2^{24}$ syndromes; this relative entropy is the sum of two terms, one for the distribution of the syndromes and one for the distribution of the logical class given the syndrome. The flow is not small in its effect on the distribution, but for decisions it changes little beyond what the UV couplings already achieve: at $L = 12$, for instance, the excess over the MLD is $0.72\%$ at the saddle point, $0.26\%$ with the UV couplings and $0.27\%$ with the flowed ones, and the same pattern holds at every cutoff from $L = 8$ to $L = 18$ (see Figure~\ref{fig:d3excess}).

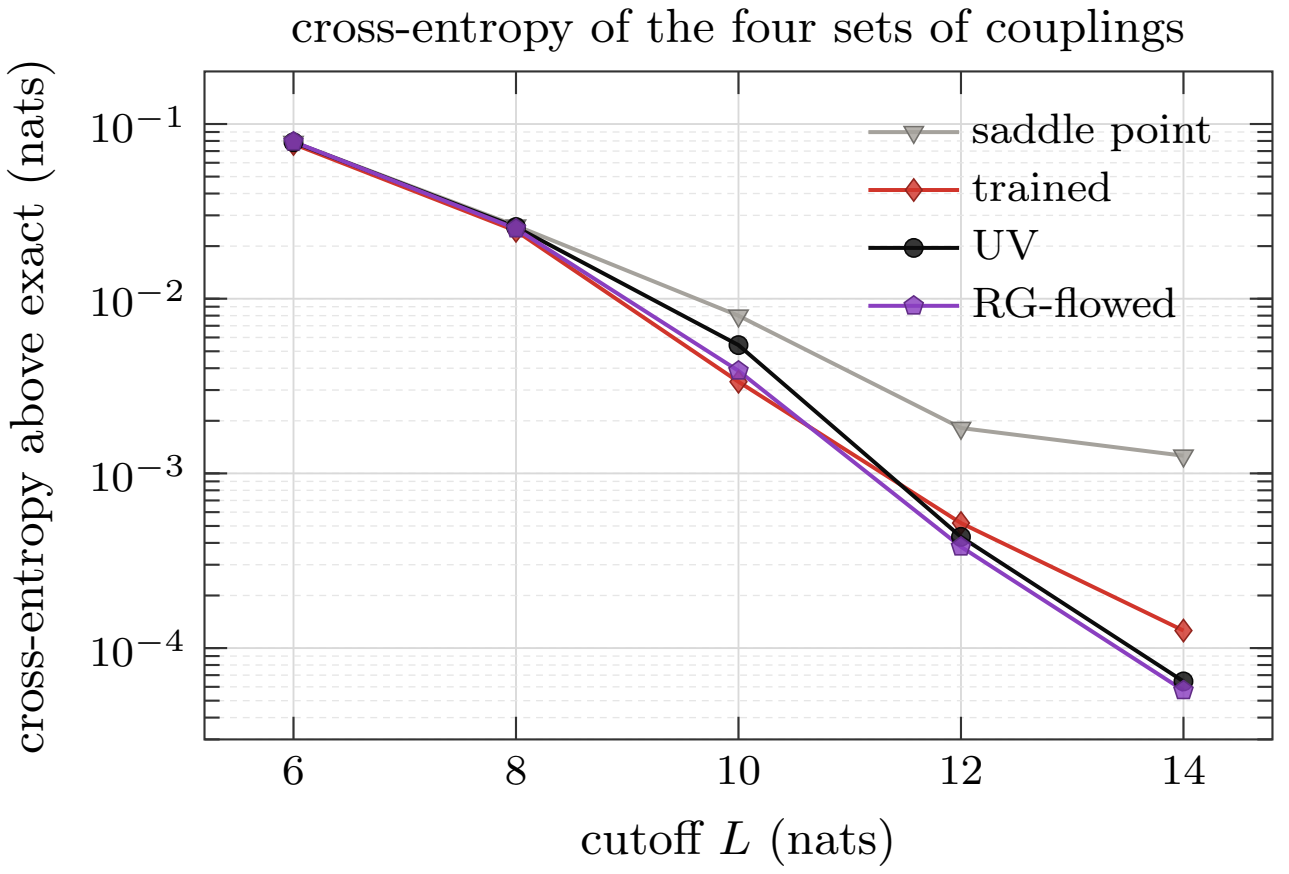
\begin{figure}[tbp]
  \centering
  \begin{tikzpicture}
    \begin{axis}[width=\columnwidth, height=6.0cm, ymode=log, grid=both, xlabel={cutoff $L$ (nats)},
      every axis plot/.append style={every mark/.append style={scale=0.75}},
      title={cross-entropy of the four sets of couplings}, title style={font=\small, yshift=-5.5pt},
      ylabel={cross-entropy above exact (nats)}, xmin=5.2, xmax=14.8, xtick={6,8,10,12,14}, ymin=3e-5, ymax=0.2, legend pos=north east]
      \addplot[sMWPM] table[col sep=comma, x=L, y=saddle] {data/d3_xent.csv};
      \addlegendentry{saddle point}
      \addplot[sTRAIN] table[col sep=comma, x=L, y=trained] {data/d3_xent.csv};
      \addlegendentry{trained}
      \addplot[sCS] table[col sep=comma, x=L, y=uv] {data/d3_xent.csv};
      \addlegendentry{UV}
      \addplot[sFLOW] table[col sep=comma, x=L, y=flowed] {data/d3_xent.csv};
      \addlegendentry{RG-flowed}
    \end{axis}
  \end{tikzpicture}
  \caption{$d = 3$, $p = 0.77\%$, exact over all $2^{24}$ syndromes: the cross-entropy per shot of the truncated expansion above that of the exact maximum-likelihood probabilities, for the saddle-point couplings, the UV couplings, the renormalization-group-flowed couplings and the couplings trained by gradient descent from the saddle point on decoding outcomes alone. The vacuum is chosen separately for each set of couplings so as to minimize the cross-entropy.}
  \label{fig:d3loss}
\end{figure}

\paragraph{Learning the flow.} The flowed couplings are defined by an optimization which requires the exact answer, and one may ask whether they can be found without it. We therefore treat every coupling in the library as a trainable parameter, initialize it at its saddle-point value and train by gradient descent on the cross-entropy of the decoder's predictions, shot by shot, with no information beyond the syndrome and the logical outcome. Unlike the decisions, the cross-entropy depends on the vacuum, through the ratio $Z_1(\varnothing)/Z_0(\varnothing)$, and we minimize over this one number separately for every set of couplings compared; Figure~\ref{fig:d3loss} shows the result, evaluated exactly over all syndromes. At the three lowest cutoffs the trained couplings reach a cross-entropy slightly \emph{below} that of the flowed ones, by $3\%$ to $13\%$, and they decode better as well, with an excess over the MLD of $49.8\%$, $6.2\%$ and $1.3\%$ at $L = 6$, $8$ and $10$ against $52.6\%$, $6.8\%$ and $1.8\%$. There is no contradiction here, since the flow minimizes the relative entropy of the joint distribution and neither the cross-entropy nor the error rate. At $L = 12$ and $14$ the training is slower, because less and less remains to be gained from each shot, and it has not converged: at $L = 12$ it has closed $90\%$ of the distance in cross-entropy from the saddle point to the flow and at $L = 14$ it has closed $94\%$, with excesses over the MLD of $0.32\%$ and $0.072\%$ against $0.27\%$ and $0.03\%$ for the flowed couplings, and at $L = 14$ both were still improving when we stopped. At $L = 16$ and $18$ the trained couplings decode with an excess over the MLD of $0.044\%$ and $0.042\%$, about $7$ and $27$ times that of the flowed couplings, $0.0059\%$ and $0.0015\%$ (Figure~\ref{fig:d3excess}), but this discrepancy is because the training at those points, which proceeds very slowly, is far from converged.

One caveat must be mentioned. The comparisons just made are of cross-entropies and of error rates, not of the couplings themselves, and both are blind to some directions in the space of couplings. The simplest is the rescaling $\mathbf{c}(B) \mapsto \lambda^{|B|}\mathbf{c}(B)$ for any constant $\lambda > 0$, which multiplies every partition of a syndrome $S$ by $\lambda^{|S|}$ and so changes no logit. Even with this rescaling removed, at $L = 10$ the trained couplings lie $3.4$ times farther from the flowed ones than the saddle-point values do, as measured by the root-mean-square difference of the logarithms of the couplings with each block weighted by its mean occupation number, even though their cross-entropy is lower. Where it trains, then, a decoder given decoding outcomes alone arrives at the decoding performance of the renormalized couplings; whether it can arrive at the couplings themselves remains to be established. In fact, the gauge symmetry of the decisions is much larger than a simple global rescaling, as it is also invariant under local rescalings. To wit, one may assign a gauge parameter $\lambda_i$ to each detector $i$ and then perform the rescaling $\mathbf{c}(B) \mapsto \left(\prod_{i \in B}\lambda_i\right)\mathbf{c}(B)$, under which the logit $X(S)$ is invariant. As such, the parameter space with respect to the training has many flat directions, and the training along these directions essentially performs a random walk.

\paragraph{Conclusions from distance \texorpdfstring{$d = 3$}{d = 3}.} The flow connects decoding to the renormalization group in a precise way, and it provides an interpretation for the trained form of the decoder. Nevertheless, for the results of the present paper its role is a supporting one. The flowed couplings can be computed only where the exact partition functions are available, which is to say only at distance $d = 3$, whereas the UV couplings can be computed from the noise model at any distance by the polymer sums, and Figure~\ref{fig:d3excess} shows that once the cutoff is moderately large they decode almost exactly as well. All libraries used at distance $d = 5$ and above therefore carry UV couplings unless stated otherwise, and no parameter of the decoders below is trained.

\section{The Accuracy of Cluster-Swap}
\label{sec:accuracy}

All results in this section are for the rotated surface code of distance $d$ in a memory experiment in the $Z$-basis lasting $d$ rounds of syndrome extraction, under the standard four-channel circuit-level noise of Stim's generated circuits \cite{Gidney2021Stim} with a single physical error rate $p$: uniform depolarization after every gate, two-qubit after the entangling gates and single-qubit otherwise, uniform single-qubit depolarization of the data qubits before every round and a flip with probability $p$ before every measurement and after every reset. We report throughout the logical error rate \emph{per round}, which we write as $\epsilon_L$, defined as usual by
\begin{equation}\label{eq:perround}
  \epsilon_L \equiv \frac{1}{2}\left[1 - \left(1 - 2P_L\right)^{1/d}\right],
\end{equation}
where $P_L$ is the \emph{total} logical error rate, i.e.~the probability that the decoder fails over the whole experiment; the sole exception is in the threshold analysis, where $P_L$ itself is the quantity which obeys finite-size scaling. Different decoders are always compared on the same shots, and wherever a difference between two decoders is at issue we quote the paired counts, namely the number of shots on which only one or only the other is right. Always performing such paired comparisons effectively eliminates the shot-to-shot noise due to sampling, allowing one to establish statistical significance with far fewer shots.

The reference decoders used below are minimum-weight perfect matching (MWPM) and correlated matching, both as implemented in PyMatching \cite{Higgott2022,HiggottGidney2025,Fowler2013}, as well as the search-based MLE decoder Tesseract \cite{Beni2025}; their settings are given in Appendix~\ref{app:references}. We have not included trained decoders, such as AlphaQubit \cite{Bausch2024,Senior2025} or Cascade \cite{Gu2026}, among the references. The libraries of our cluster-swap decoder are described in Appendix~\ref{app:libraries}.

\subsection{The Threshold}
\label{sec:threshold}

Thresholds of the surface code under circuit-level noise have been studied extensively with matching decoders, with values from roughly $0.5\%$ to slightly above $1\%$, depending on the noise model and on the decoder \cite{RaussendorfHarrington2007,WangFowlerHollenberg2011,Fowler2012,Stephens2014}. Near the threshold, the failure probability of the whole experiment is, to leading order, a function of the single scaling variable $x \equiv (p - p_{\text{th}})d^{1/\nu}$ \cite{WangHarringtonPreskill2003}, where $p_{\text{th}}$ is the threshold of the given code+decoder system and $\nu$ is the correlation scaling exponent. The reason is as follows: the threshold of the decoding problem is a phase transition \cite{Dennis2002} such that, for $d \rightarrow \infty$, as $p \rightarrow p_{\text{th}}$ the correlation length $\xi$ exhibits critical behavior, namely $\xi \propto \frac{1}{|p - p_{\text{th}}|^{\nu}}$ where $\nu > 0$ is the corresponding critical exponent. The correlation length is to be compared to the minimum length of a logical operator, namely $d$, and then finite-size scaling \cite{FisherBarber1972,Cardy1996} is the statement that physical quantities at large $d$ near threshold depend only on the ratio $\frac{d}{\xi} \propto \big|(p - p_{\text{th}})d^{1/\nu}\big|^{\nu}$, whence the definition of $x$. The simplest threshold analysis thus fits the total logical error rate $P_L$ in the combined limit of small $p - p_{\text{th}}$ and large $d$ to a linear function of $x$, where to this order $p_{\text{th}}$ is the physical error rate at which the accuracy curves at large $d$ all cross.

However, we run into two practical issues when performing the analysis. First, we are limited in the distance that can be feasibly run on enough shots in a reasonable amount of time, which for the cluster-swap decoder here is around $d = 21$. Second, we are limited in how small a window around $p_{\text{th}}$ we can choose to get a good fit, since a smaller window requires correspondingly more shots to distinguish each fixed-distance decoder at different $p$, again raising the question of feasibility in time. Both of these issues are matters of latency, which is the subject of Section~\ref{sec:latency}. We address these problems by going to second order in the finite-size scaling analysis, which requires more than just fitting to a quadratic function in $x$. For the finite $p$-window, the critical behavior at a fixed large $d$ is more properly the statement that $\xi \propto \frac{1}{f(p)^{\nu}}$ as $p \rightarrow p_{\text{th}}$ for a function $f(p)$ with $f(p_{\text{th}}) = 0$ (which we also assume is analytic at $p = p_{\text{th}}$). Thus, going to second order in $p - p_{\text{th}}$ means both adding a term quadratic in $x$ \emph{and} adding a term linear in $y \equiv (p - p_{\text{th}})^2 d^{1/\nu}$ \cite{AharonyFisher1983}. For the subleading terms in $d$, one uses the fact that the critical point at the threshold is a fixed point of the renormalization group, which we assume, as is expected of such fixed points \cite{Polyakov1970,Cardy1996}, to be described by a 3d conformal field theory (CFT), non-unitary here on account of the quenched disorder \cite{Cardy1999Log}. A CFT is specified by its spectrum of dimensions and spins $(\Delta, s)$ of primary operators together with their three-point coefficients, and the behavior of the statistical model away from its fixed point is governed by this CFT. Deforming the 3d CFT by a scalar operator of dimension $\Delta$ creates a flow whose scaling in the size $d$ is given by\footnote{The exponent is fixed by the transformation of the deformation action $\displaystyle S_{\text{int}} = \lambda\int d^3 x \ \mathcal{O}(x)$ under a dilation.} $d^{3 - \Delta}$. The direction of nonzero $p - p_{\text{th}}$ is created from a deformation of the CFT by a single relevant operator of dimension $\Delta_* < 3$, which is thus related to the correlation scaling exponent via $\frac{1}{\nu} = 3 - \Delta_*$. While this single relevant deformation is what drives the flow away from the CFT fixed point, the exact details of the flow will generically involve deformations by all the operators in the CFT, including the irrelevant ones. In particular, the leading correction to the finite-$d$ scaling is governed by the lightest irrelevant operator of dimension $\Delta' > 3$, which induces terms scaling like $d^{-\omega}$, where $\omega \equiv \Delta' - 3$ \cite{Wegner1972}. The coefficient of such a term is still a function of the other deformation parameters, here $x$ (and $y$), but it need not vanish at $p = p_{\text{th}}$ because it is not the operator which drives the phase transition.

\begin{figure*}[tbp]
  \begin{minipage}[t]{\columnwidth}\vspace{0pt}
  \centering
  \begin{tikzpicture}
    \begin{groupplot}[group style={group size=1 by 2, vertical sep=2.1cm}, width=\columnwidth, height=6.1cm, grid=major, ylabel={$P_L$},
      yticklabel style={/pgf/number format/fixed, /pgf/number format/precision=3}, scaled y ticks=false, title style={font=\small, yshift=-4pt}]
      \nextgroupplot[title={cluster-swap threshold analysis}, xlabel={physical error rate $p$ (\%)}, xmin=0.922, xmax=0.978, xtick={0.93,0.94,0.95,0.96,0.97}, legend pos=north west, legend columns=1]
        \addplot[no marks, color=cDa, line width=0.7pt, forget plot] table[col sep=comma, x=p_percent, y=PL_fit] {data/thr_cs_fit_d13.csv};
        \addplot[no marks, color=cDb, line width=0.7pt, forget plot] table[col sep=comma, x=p_percent, y=PL_fit] {data/thr_cs_fit_d15.csv};
        \addplot[no marks, color=cDc, line width=0.7pt, forget plot] table[col sep=comma, x=p_percent, y=PL_fit] {data/thr_cs_fit_d17.csv};
        \addplot[no marks, color=cDd, line width=0.7pt, forget plot] table[col sep=comma, x=p_percent, y=PL_fit] {data/thr_cs_fit_d19.csv};
        \addplot[no marks, color=cDe, line width=0.7pt, forget plot] table[col sep=comma, x=p_percent, y=PL_fit] {data/thr_cs_fit_d21.csv};
        \addplot[only marks, mark=*, mark size=1.6pt, color=cDa, every mark/.append style={solid, fill=cDa, draw=white, line width=0.2pt}, ebar] table[col sep=comma, x=p_percent, y=PL, y error=PL_err] {data/thr_cs_d13.csv};
        \addlegendentry{$d = 13$}
        \addplot[only marks, mark=*, mark size=1.6pt, color=cDb, every mark/.append style={solid, fill=cDb, draw=white, line width=0.2pt}, ebar] table[col sep=comma, x=p_percent, y=PL, y error=PL_err] {data/thr_cs_d15.csv};
        \addlegendentry{$d = 15$}
        \addplot[only marks, mark=*, mark size=1.6pt, color=cDc, every mark/.append style={solid, fill=cDc, draw=white, line width=0.2pt}, ebar] table[col sep=comma, x=p_percent, y=PL, y error=PL_err] {data/thr_cs_d17.csv};
        \addlegendentry{$d = 17$}
        \addplot[only marks, mark=*, mark size=1.6pt, color=cDd, every mark/.append style={solid, fill=cDd, draw=white, line width=0.2pt}, ebar] table[col sep=comma, x=p_percent, y=PL, y error=PL_err] {data/thr_cs_d19.csv};
        \addlegendentry{$d = 19$}
        \addplot[only marks, mark=*, mark size=1.6pt, color=cDe, every mark/.append style={solid, fill=cDe, draw=white, line width=0.2pt}, ebar] table[col sep=comma, x=p_percent, y=PL, y error=PL_err] {data/thr_cs_d21.csv};
        \addlegendentry{$d = 21$}
      \nextgroupplot[title={scaling collapse}, xlabel={$x = (p - p_{\text{th}})d^{1/\nu}$}, xmin=-0.0071, xmax=0.0025, xtick={-0.006,-0.004,-0.002,0,0.002},
        xticklabel style={/pgf/number format/fixed, /pgf/number format/precision=3}, scaled x ticks=false]
        \addplot[no marks, black, line width=0.7pt] table[col sep=comma, x=x, y=f] {data/thr_cs_scaling.csv};
        \addplot[only marks, mark=*, mark size=1.6pt, color=cDa, every mark/.append style={solid, fill=cDa, draw=white, line width=0.2pt}, ebar] table[col sep=comma, x=x, y=PL_minus_corr, y error=PL_err] {data/thr_cs_d13.csv};
        \addplot[only marks, mark=*, mark size=1.6pt, color=cDb, every mark/.append style={solid, fill=cDb, draw=white, line width=0.2pt}, ebar] table[col sep=comma, x=x, y=PL_minus_corr, y error=PL_err] {data/thr_cs_d15.csv};
        \addplot[only marks, mark=*, mark size=1.6pt, color=cDc, every mark/.append style={solid, fill=cDc, draw=white, line width=0.2pt}, ebar] table[col sep=comma, x=x, y=PL_minus_corr, y error=PL_err] {data/thr_cs_d17.csv};
        \addplot[only marks, mark=*, mark size=1.6pt, color=cDd, every mark/.append style={solid, fill=cDd, draw=white, line width=0.2pt}, ebar] table[col sep=comma, x=x, y=PL_minus_corr, y error=PL_err] {data/thr_cs_d19.csv};
        \addplot[only marks, mark=*, mark size=1.6pt, color=cDe, every mark/.append style={solid, fill=cDe, draw=white, line width=0.2pt}, ebar] table[col sep=comma, x=x, y=PL_minus_corr, y error=PL_err] {data/thr_cs_d21.csv};
    \end{groupplot}
  \end{tikzpicture}
  \caption{The threshold of the cluster-swap decoder. Top: the failure probability $P_L$ of the $d$-round memory experiment against the physical error rate, for $d = 13$ through $21$, with the fit of the leading form of \eqref{eq:fss}. Bottom: the same data against the scaling variable, with the fitted scaling function. Error bars are one binomial standard deviation.}
  \label{fig:threshold}
  \end{minipage}\hfill
  \begin{minipage}[t]{\columnwidth}\vspace{0pt}
  \centering
  \begin{tikzpicture}
    \begin{groupplot}[group style={group size=1 by 2, vertical sep=1.8cm}, width=\columnwidth, height=6.1cm, grid=major, ylabel={$P_L$}, xlabel={physical error rate $p$ (\%)},
      yticklabel style={/pgf/number format/fixed, /pgf/number format/precision=3}, scaled y ticks=false, title style={font=\small, yshift=-4pt}]
      \nextgroupplot[title={minimum-weight perfect matching}, xmin=0.748, xmax=0.802, xtick={0.75,0.76,0.77,0.78,0.79,0.80}, legend pos=north west, legend columns=2]
        \addplot[no marks, color=cDa, line width=0.7pt, forget plot] table[col sep=comma, x=p_percent, y=PL_fit] {data/thr_mwpm_fit_d13.csv};
        \addplot[no marks, color=cDb, line width=0.7pt, forget plot] table[col sep=comma, x=p_percent, y=PL_fit] {data/thr_mwpm_fit_d15.csv};
        \addplot[no marks, color=cDc, line width=0.7pt, forget plot] table[col sep=comma, x=p_percent, y=PL_fit] {data/thr_mwpm_fit_d17.csv};
        \addplot[no marks, color=cDd, line width=0.7pt, forget plot] table[col sep=comma, x=p_percent, y=PL_fit] {data/thr_mwpm_fit_d19.csv};
        \addplot[no marks, color=cDe, line width=0.7pt, forget plot] table[col sep=comma, x=p_percent, y=PL_fit] {data/thr_mwpm_fit_d21.csv};
        \addplot[no marks, color=cDf, line width=0.7pt, forget plot] table[col sep=comma, x=p_percent, y=PL_fit] {data/thr_mwpm_fit_d25.csv};
        \addplot[no marks, color=cDg, line width=0.7pt, forget plot] table[col sep=comma, x=p_percent, y=PL_fit] {data/thr_mwpm_fit_d29.csv};
        \addplot[only marks, mark=*, mark size=1.6pt, color=cDa, every mark/.append style={solid, fill=cDa, draw=white, line width=0.2pt}, ebar] table[col sep=comma, x=p_percent, y=PL, y error=PL_err] {data/thr_mwpm_d13.csv};
        \addlegendentry{$d = 13$}
        \addplot[only marks, mark=*, mark size=1.6pt, color=cDb, every mark/.append style={solid, fill=cDb, draw=white, line width=0.2pt}, ebar] table[col sep=comma, x=p_percent, y=PL, y error=PL_err] {data/thr_mwpm_d15.csv};
        \addlegendentry{$d = 15$}
        \addplot[only marks, mark=*, mark size=1.6pt, color=cDc, every mark/.append style={solid, fill=cDc, draw=white, line width=0.2pt}, ebar] table[col sep=comma, x=p_percent, y=PL, y error=PL_err] {data/thr_mwpm_d17.csv};
        \addlegendentry{$d = 17$}
        \addplot[only marks, mark=*, mark size=1.6pt, color=cDd, every mark/.append style={solid, fill=cDd, draw=white, line width=0.2pt}, ebar] table[col sep=comma, x=p_percent, y=PL, y error=PL_err] {data/thr_mwpm_d19.csv};
        \addlegendentry{$d = 19$}
        \addplot[only marks, mark=*, mark size=1.6pt, color=cDe, every mark/.append style={solid, fill=cDe, draw=white, line width=0.2pt}, ebar] table[col sep=comma, x=p_percent, y=PL, y error=PL_err] {data/thr_mwpm_d21.csv};
        \addlegendentry{$d = 21$}
        \addplot[only marks, mark=*, mark size=1.6pt, color=cDf, every mark/.append style={solid, fill=cDf, draw=white, line width=0.2pt}, ebar] table[col sep=comma, x=p_percent, y=PL, y error=PL_err] {data/thr_mwpm_d25.csv};
        \addlegendentry{$d = 25$}
        \addplot[only marks, mark=*, mark size=1.6pt, color=cDg, every mark/.append style={solid, fill=cDg, draw=white, line width=0.2pt}, ebar] table[col sep=comma, x=p_percent, y=PL, y error=PL_err] {data/thr_mwpm_d29.csv};
        \addlegendentry{$d = 29$}
      \nextgroupplot[title={correlated matching}, xmin=0.873, xmax=0.927, xtick={0.88,0.89,0.90,0.91,0.92}]
        \addplot[no marks, color=cDa, line width=0.7pt, forget plot] table[col sep=comma, x=p_percent, y=PL_fit] {data/thr_cmwpm_fit_d13.csv};
        \addplot[no marks, color=cDb, line width=0.7pt, forget plot] table[col sep=comma, x=p_percent, y=PL_fit] {data/thr_cmwpm_fit_d15.csv};
        \addplot[no marks, color=cDc, line width=0.7pt, forget plot] table[col sep=comma, x=p_percent, y=PL_fit] {data/thr_cmwpm_fit_d17.csv};
        \addplot[no marks, color=cDd, line width=0.7pt, forget plot] table[col sep=comma, x=p_percent, y=PL_fit] {data/thr_cmwpm_fit_d19.csv};
        \addplot[no marks, color=cDe, line width=0.7pt, forget plot] table[col sep=comma, x=p_percent, y=PL_fit] {data/thr_cmwpm_fit_d21.csv};
        \addplot[no marks, color=cDf, line width=0.7pt, forget plot] table[col sep=comma, x=p_percent, y=PL_fit] {data/thr_cmwpm_fit_d25.csv};
        \addplot[no marks, color=cDg, line width=0.7pt, forget plot] table[col sep=comma, x=p_percent, y=PL_fit] {data/thr_cmwpm_fit_d29.csv};
        \addplot[only marks, mark=*, mark size=1.6pt, color=cDa, every mark/.append style={solid, fill=cDa, draw=white, line width=0.2pt}, ebar] table[col sep=comma, x=p_percent, y=PL, y error=PL_err] {data/thr_cmwpm_d13.csv};
        \addplot[only marks, mark=*, mark size=1.6pt, color=cDb, every mark/.append style={solid, fill=cDb, draw=white, line width=0.2pt}, ebar] table[col sep=comma, x=p_percent, y=PL, y error=PL_err] {data/thr_cmwpm_d15.csv};
        \addplot[only marks, mark=*, mark size=1.6pt, color=cDc, every mark/.append style={solid, fill=cDc, draw=white, line width=0.2pt}, ebar] table[col sep=comma, x=p_percent, y=PL, y error=PL_err] {data/thr_cmwpm_d17.csv};
        \addplot[only marks, mark=*, mark size=1.6pt, color=cDd, every mark/.append style={solid, fill=cDd, draw=white, line width=0.2pt}, ebar] table[col sep=comma, x=p_percent, y=PL, y error=PL_err] {data/thr_cmwpm_d19.csv};
        \addplot[only marks, mark=*, mark size=1.6pt, color=cDe, every mark/.append style={solid, fill=cDe, draw=white, line width=0.2pt}, ebar] table[col sep=comma, x=p_percent, y=PL, y error=PL_err] {data/thr_cmwpm_d21.csv};
        \addplot[only marks, mark=*, mark size=1.6pt, color=cDf, every mark/.append style={solid, fill=cDf, draw=white, line width=0.2pt}, ebar] table[col sep=comma, x=p_percent, y=PL, y error=PL_err] {data/thr_cmwpm_d25.csv};
        \addplot[only marks, mark=*, mark size=1.6pt, color=cDg, every mark/.append style={solid, fill=cDg, draw=white, line width=0.2pt}, ebar] table[col sep=comma, x=p_percent, y=PL, y error=PL_err] {data/thr_cmwpm_d29.csv};
    \end{groupplot}
  \end{tikzpicture}
  \caption{The same analysis for minimum-weight perfect matching (top) and for correlated matching (bottom), at distances $d = 13$ through $29$; the curves are the fits of the full form \eqref{eq:fss} (see Table~\ref{tab:threshold}). The error bars are smaller than the symbols.}
  \label{fig:thresholdmatching}
  \end{minipage}
\end{figure*}

The upshot of this discussion is that the total logical error rate near threshold to first subleading order in the finite-size scaling analysis is modeled by
\begin{equation}\label{eq:fss}
  P_L(p,d) \approx A + Bx + Cx^2 + Dy + (E + Fx)d^{-\omega},
\end{equation}
where $x$ and $y$ are as above; the free parameters are $p_{\text{th}}$, $\nu$, $\omega$ and the coefficients $A$ through $F$. Note that the subleading terms (correctly) predict that the curves at different distances $d$ should not all cross at exactly the same point; nevertheless, one can still use individual crossings to estimate roughly where the threshold should be, though in the fits below we should keep in mind that the true threshold actually lies slightly above these crossings. We fit this model to the measured $P_L$ at eleven values of $p$ spaced by $5\times10^{-5}$ across the expected crossing, at every distance available. For the cluster-swap decoder these are $d = 13$ through $21$, with $3.0\times10^{6}$ shots per point at $d = 13$ and $15$, $4\times10^{5}$ at $d = 17$, and on average $2.6\times10^{5}$ at $d = 19$ and $1.8\times10^{5}$ at $d = 21$. For the two matching decoders, which are far cheaper, we have carried out the identical analysis on the same circuits, on windows of eleven error rates centered on their own crossings, at distances up to $d = 29$, with $5\times10^{7}$ shots per point up to $d = 21$ and $1$--$2\times10^{7}$ at $d = 25$ and $29$. The results are collected in Table~\ref{tab:threshold} and shown in Figures~\ref{fig:threshold} and \ref{fig:thresholdmatching}; the quoted uncertainties are the central $68\%$ of fits to redrawn counts.

For the matching decoders the subleading terms are essential. The first three terms of \eqref{eq:fss} alone fail to describe the data, with $\chi_{\text{red}}^2 = 27$ for plain matching and $4.3$ for correlated matching, whereas the full form describes them at all seven distances, and with it the threshold moves up, by about one percent of its value for plain matching and by a third of a percent for correlated matching. We find
\begin{equation}\label{eq:pthmatching}
  \begin{aligned}
    p_{\text{th}}^{\text{MWPM}} & = 0.795(1)\% \\
    p_{\text{th}}^{\text{correlated}} & = 0.899(1)\%,
  \end{aligned}
\end{equation}
where the uncertainties cover the variation of the fits as the smallest distances are dropped, which is larger than the statistical uncertainty of any one of them. The scaling exponent of correlated matching is stable under the same variation, $\nu = 0.98(3)$, while that of plain matching is not, falling from $0.88(6)$ to $0.66^{+0.13}_{-0.10}$ when $d = 13$ and $15$ are dropped. The subleading exponent is $\omega \approx 0.6$ for both decoders.

\begin{table*}[tbp]
  \centering
  \caption{Thresholds, scaling exponents and subleading exponents from fits of \eqref{eq:fss} to the distances listed. ``Leading'' is the fit with the first three terms alone, ``full'' the fit with every term. Uncertainties are the central $68\%$ of fits to redrawn counts, written in parentheses when symmetric. Each point $(d,p)$ has $5\times10^{7}$ shots for the matching decoders up to $d = 21$ and $1$--$2\times10^{7}$ at $d = 25$ and $29$; those of the cluster-swap decoder and of minimum-weight clustering (MWC), which are decided on the same shots, have between $1.2\times10^{5}$ and $3.0\times10^{6}$.}
  \label{tab:threshold}
  \small\renewcommand{\arraystretch}{1.5}
  \begin{tabular}{@{}lllQQQQ@{}}
    \toprule
    decoder & distances & form & \color{black}$p_{\text{th}}$ (\%) & \color{black}$\nu$ & \color{black}$\omega$ & \color{black}$\chi_{\text{red}}^2$ \\
    \midrule
    MWPM & 13--29 & full & $0.7949^{+0.0007}_{-0.0006}$ & $0.88(6)$ & $0.62^{+0.10}_{-0.08}$ & 0.93 \\
    MWPM & 15--29 & full & $0.7956^{+0.0007}_{-0.0013}$ & $0.87^{+0.10}_{-0.08}$ & $0.56^{+0.22}_{-0.08}$ & 0.96 \\
    MWPM & 17--29 & full & $0.7943^{+0.0009}_{-0.0010}$ & $0.66^{+0.13}_{-0.10}$ & $0.87^{+0.28}_{-0.19}$ & 0.92 \\
    \midrule
    correlated MWPM & 13--29 & full & $0.8991^{+0.0005}_{-0.0007}$ & $0.98(3)$ & $0.6^{+0.6}_{-0.2}$ & 0.96 \\
    correlated MWPM & 15--29 & full & $0.8989(8)$ & $0.98^{+0.03}_{-0.04}$ & $0.6^{+1.0}_{-0.4}$ & 0.92 \\
    correlated MWPM & 17--29 & full & $0.8992^{+0.0008}_{-0.0010}$ & $1.00^{+0.04}_{-0.05}$ & $0.4^{+1.0}_{-0.3}$ & 0.76 \\
    \midrule
    cluster-swap & 13--21 & leading & $0.9631^{+0.0008}_{-0.0007}$ & $1.07(4)$ & --- & 0.71 \\
    cluster-swap & 15--21 & leading & $0.9625^{+0.0011}_{-0.0009}$ & $1.04^{+0.06}_{-0.05}$ & --- & 0.72 \\
    cluster-swap & 17--21 & leading & $0.9592^{+0.0020}_{-0.0017}$ & $0.91(9)$ & --- & 0.55 \\
    cluster-swap & 13--21 & full & $0.959(3)$ & $0.8^{+0.2}_{-0.4}$ & $1.6^{+1.7}_{-1.0}$ & 0.72 \\
    \midrule
    MWC & 13--21 & leading & $0.9779(12)$ & $1.08(4)$ & --- & 1.11 \\
    MWC & 15--21 & leading & $0.9736^{+0.0016}_{-0.0013}$ & $1.00^{+0.06}_{-0.05}$ & --- & 0.91 \\
    MWC & 17--21 & leading & $0.967(2)$ & $0.85^{+0.08}_{-0.07}$ & --- & 0.60 \\
    \bottomrule
  \end{tabular}
\end{table*}

For the cluster-swap decoder, whose samples are smaller by one to two orders of magnitude, the first three terms of \eqref{eq:fss} already describe the data, with $\chi_{\text{red}}^2 = 0.71$, and the subleading terms are not determined: including them leaves $\chi_{\text{red}}^2 = 0.72$ at the cost of four more parameters and moves the threshold from $0.9631^{+0.0008}_{-0.0007}\%$ to $0.959(3)\%$. Dropping the smallest distances has a comparable effect, the leading form giving $0.9625^{+0.0011}_{-0.0009}\%$ for $d \geqslant 15$ and $0.9592^{+0.0020}_{-0.0017}\%$ for $d \geqslant 17$. Taking these variations as the uncertainty, we find
\begin{equation}\label{eq:pth}
  \begin{aligned}
    p_{\text{th}}^{\text{cluster-swap}} & = 0.962(3)\% \\
    \nu & = 1.0(1).
  \end{aligned}
\end{equation}
The cluster-swap decoder thus raises the threshold of this circuit by $21\%$ relative to plain matching and by $7\%$ relative to correlated matching. For further reference, belief-matching \cite{Higgott2023}, in which belief propagation supplies the weights of the matching problem, is reported to raise the threshold from $0.82\%$ for plain matching to $0.94\%$, a gain of $15\%$, in a circuit-level noise model whose matching threshold differs from that of ours; the two sets of numbers are therefore not directly comparable.

The decision of minimum-weight clustering is recorded on every shot of the samples of Figure~\ref{fig:threshold}, so that the same analysis can be carried out for it on the same shots (see Table~\ref{tab:threshold}). The leading form gives $0.978(1)\%$ for $d \geqslant 13$, which lies above the value found for the cluster-swap decoder even though MWC makes more errors at every point. The fitted value, however, falls steadily as the smallest distances are dropped, to $0.967(2)\%$ for $d \geqslant 17$, and the subleading terms which would describe such a drift are not determined by these data. The origin of the drift is visible in the counts themselves. At $p = 0.95\%$, MWC makes $6.3\%$ more errors than the cluster-swap decoder at $d = 13$ but only $1.3\%$ more at $d = 21$, and the fraction of shots on which the two decide differently falls from $0.76\%$ to $0.10\%$. With the settings held fixed, the shots whose gap $G$ is small enough for the swap gas to be evaluated become rarer as the distance grows (see Figure~\ref{fig:gasfraction}), so that near threshold the cluster-swap decoder approaches MWC. The two decoders therefore have consistent thresholds to within the resolution of these data, and the value \eqref{eq:pth} is, strictly speaking, that of the cluster-swap decoder at fixed settings.

Finally, note that the fitted parameters for these different decoders can and should differ from each other. It is important to note that the phase transition associated to a threshold is specific to the full code+decoder pair, not just to the code itself. The most obvious consequence of this fact is that the thresholds of different decoders differ, but less obvious is that all the other parameters, including the scaling exponents, generically differ as well. Strictly speaking, when one speaks of \emph{the} threshold and scaling exponents, one means those associated with the MLD, as that is the exactly optimal decoder. Nevertheless, it is still true that when a series of decoders approaches the MLD, its corresponding series of threshold analyses must too converge to \emph{the} threshold analysis. For instance, once we take into account the near-optimality of the cluster-swap decoder demonstrated below, it is reasonable to say that its threshold and scaling exponent(s) are fairly close to the optimal values that the MLD would produce. In order to be more precise, one could repeat the above analysis as a function of increasing cutoff $L$, which would give a precise estimate of the MLD's finite-size scaling due to the exponential convergence of the cluster-swap decoder to the MLD in $L$; we have not performed this analysis because the resources needed to do so also increase exponentially in $L$.

Two estimates of the optimal threshold of the surface code under circuit-level noise have appeared in the literature, and both lie far above \eqref{eq:pth}. In \cite{Heim2016}, the exact probabilities of all classes of errors are updated from one round to the next, which is feasible only for the smallest codes ($d \leqslant 5$), and a threshold between $1.5\%$ and $1.8\%$ is estimated from the crossing of their mean times to failure. In \cite{Rispler2026}, the circuit-level noise is replaced by independent errors on the data qubits and on the measurement outcomes, with rates assigned to leading order in $p$, and the phase transition of the corresponding disordered gauge model is located by Monte Carlo simulation, which gives a threshold of up to $1.4\%$. The circuits and noise models of both differ from ours, so that these values cannot be compared directly with \eqref{eq:pth}. More importantly, neither is an analysis of the statistical model of the circuit-level noise itself at large distances: the first is confined to the smallest codes, and the second studies an effective noise model which, as its authors note, is not a controlled approximation to the circuit-level one. The cluster expansion, by contrast, works directly with the detector error model of the circuit. In the model studied here, the MLD makes fewer logical errors than the cluster-swap decoder by $5\%$ at most at every point at which we have compared the two, namely for $d \leqslant 15$ and $p \leqslant 0.77\%$ (see Table~\ref{tab:gap}), which is far from the separation that an optimal threshold so much higher than \eqref{eq:pth} would require.

\subsection{Error Suppression Factors}
\label{sec:lambda}

Well below threshold, the logical error rate falls exponentially with distance, and it is conventional to summarize the decay by the error suppression factor $\Lambda$ \cite{Google2023,Google2025}, defined by
\begin{equation}\label{eq:lambda}
  \epsilon_L \propto \Lambda^{-\lfloor\frac{d+1}{2}\rfloor}.
\end{equation}
We have measured the per-round error rates of the five decoders at physical error rates $p = 0.2\%$, $0.5\%$ and $0.77\%$, with all five decoders of a given point run on the same shots. At the two higher rates, every shot is decoded by every decoder. At $p = 0.2\%$, logical errors are far rarer and consequently we have had to sample significantly more shots, from $2\times10^{6}$ shots at $d = 5$ to $1.4\times10^{10}$ at $d = 17$. This is made possible by a screen: for each shot we compute with plain matching the gap $G_{\mathrm{m}}$ between the weights of its lightest matchings in the two sectors, and when $G_{\mathrm{m}}$ exceeds $15$ nats (more at $d \geqslant 15$) and correlated matching agrees with plain matching, that common decision is final. Only the remaining shots, which comprise $37\%$ of all shots at $d = 5$ but $0.7\%$ at $d = 11$ and $0.08\%$ at $d = 17$, are passed to Tesseract and to the cluster decoders (to Tesseract, at $d = 17$, only a $2\%$ subsample of them, whence its large error bar there). The screen is not free of error, and the errors made above it, of which there are at most $6$ in any of our samples, are counted against every decoder alike, as they are ones which the MLD itself also gets wrong.

\newif\ifepsBzoom \newif\ifepsCzoom
\epsBzoomtrue
\epsCzoomtrue
\newlength{\epsH}\setlength{\epsH}{0.258\textheight}
\newlength{\epsWm}\setlength{\epsWm}{0.405\textwidth}
\newlength{\epsWz}\setlength{\epsWz}{0.425\textwidth}
\newlength{\epsWf}\setlength{\epsWf}{0.915\textwidth}
\newlength{\epsGap}\setlength{\epsGap}{0.085\textwidth}
\newlength{\epsRow}\setlength{\epsRow}{1.0cm}
\newcommand{\epsfit}[3]{%
  \addplot[band, fill=#3] table[col sep=comma, x=d, y=eps] {data/band_#1_#2.csv};
  \addplot[no marks, #3, line width=0.7pt, forget plot] table[col sep=comma, x=d, y=eps_fit] {data/fit_#1_#2.csv};
  \addplot[no marks, #3, line width=0.5pt, densely dotted, forget plot] table[col sep=comma, x=d, y=eps_fit] {data/fitx_#1_#2.csv};}
\newcommand{\epspts}[3]{%
  \addplot[#3, only marks, ebar] table[col sep=comma, x expr=\thisrow{d}+\csname epsdx#2\endcsname, y=eps, y error plus=err_plus, y error minus=err_minus] {data/eps_#1_#2.csv};}
\newcommand{\epsdxmwc}{0.12}\newcommand{\epsdxtess}{-0.12}\newcommand{\epsdxcs}{0}\newcommand{\epsdxcmwpm}{0}\newcommand{\epsdxmwpm}{0}
\newcommand{\epsfivenotessfit}[1]{%
  \epsfit{#1}{mwpm}{cMW}\epsfit{#1}{cmwpm}{cCM}\epsfit{#1}{mwc}{cMWC}\epsfit{#1}{cs}{cCS}
  \epspts{#1}{mwpm}{sMWPM}\epspts{#1}{cmwpm}{sCMWPM}\epspts{#1}{tess}{sTESS}\epspts{#1}{mwc}{sMWC}\epspts{#1}{cs}{sCS}}
\newcommand{\epsfive}[1]{%
  \epsfit{#1}{mwpm}{cMW}\epsfit{#1}{cmwpm}{cCM}\epsfit{#1}{tess}{cTESS}\epsfit{#1}{mwc}{cMWC}\epsfit{#1}{cs}{cCS}
  \epspts{#1}{mwpm}{sMWPM}\epspts{#1}{cmwpm}{sCMWPM}\epspts{#1}{tess}{sTESS}\epspts{#1}{mwc}{sMWC}\epspts{#1}{cs}{sCS}}
\newcommand{\epszoombox}[5]{%
  \draw[black!60, densely dashed, line width=0.45pt] (axis cs:#1,#3) rectangle (axis cs:#2,#4);
  \coordinate (#5NE) at (axis cs:#2,#4); \coordinate (#5SE) at (axis cs:#2,#3);}
\newcommand{\epstitle}[1]{\node[anchor=north east, font=\small, inner sep=2.5pt, fill=white, fill opacity=0.85, text opacity=1] at (rel axis cs:0.985,0.975) {#1};}
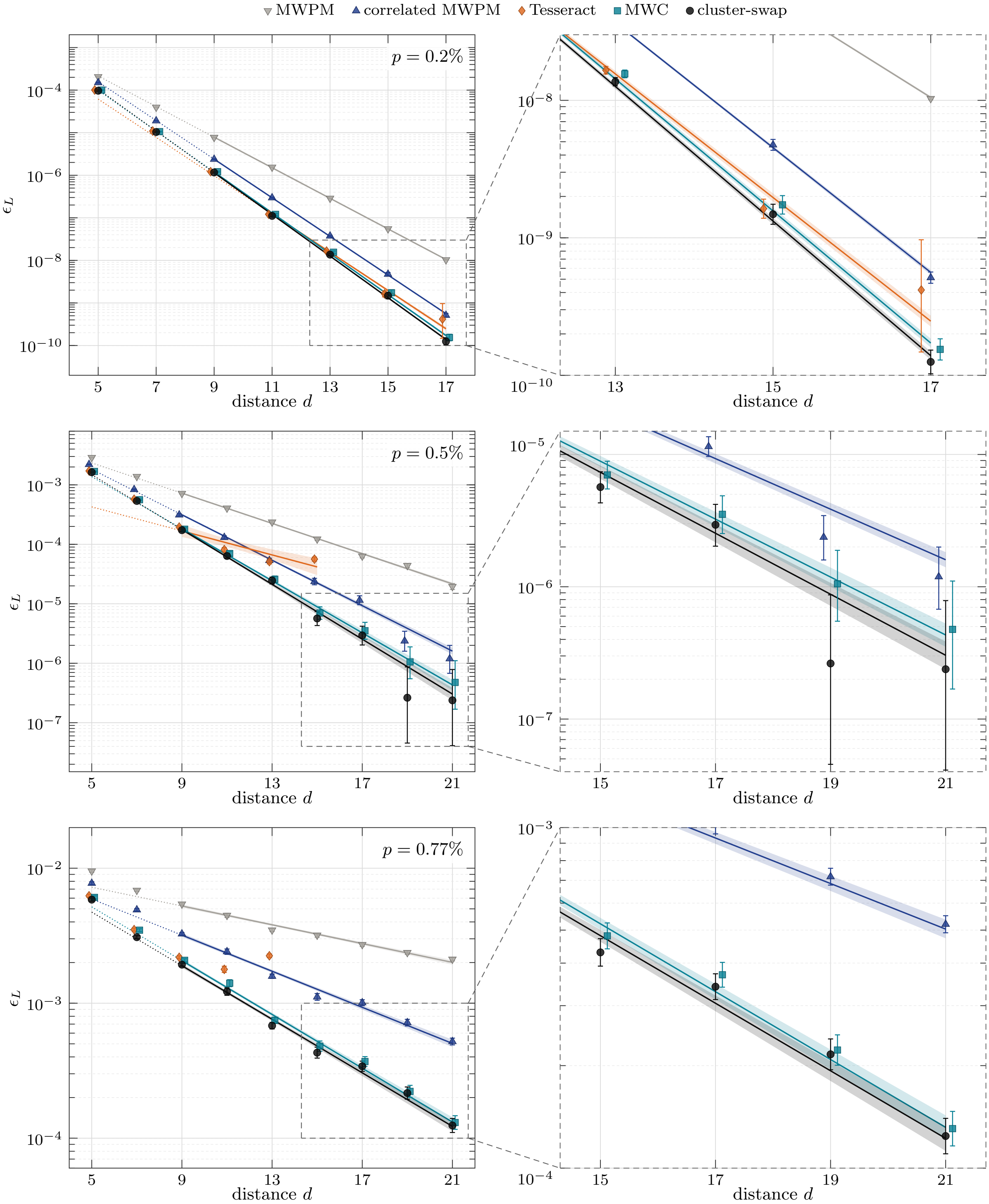
\begin{figure*}[p]
  \centering
  \begin{tikzpicture}
    \pgfplotsset{epsax/.style={scale only axis, height=\epsH, grid=both, xlabel={distance $d$}, xlabel style={yshift=5pt},
        every axis plot/.append style={every mark/.append style={scale=0.8}}},
      epsmain/.style={epsax, ylabel={$\epsilon_L$}, ylabel style={yshift=-3pt}}, epszoom/.style={epsax, width=\epsWz, axis line style={line width=0.4pt, black!60, densely dashed}}}
    \begin{axis}[ymode=log, epsmain, name=mainA, width=\epsWm, xmin=4, xmax=18, xtick={5,7,9,11,13,15,17}, ymin=2e-11, ymax=2e-3,
      ytick={1e-10,1e-9,1e-8,1e-7,1e-6,1e-5,1e-4,1e-3}, yticklabels={$10^{-10}$,,$10^{-8}$,,$10^{-6}$,,$10^{-4}$,}, legend to name=epslegend, legend columns=5]
      \epsfit{p002}{mwpm}{cMW}\epsfit{p002}{cmwpm}{cCM}\epsfit{p002}{tess}{cTESS}\epsfit{p002}{mwc}{cMWC}\epsfit{p002}{cs}{cCS}
      \epspts{p002}{mwpm}{sMWPM}\addlegendentry{MWPM}
      \epspts{p002}{cmwpm}{sCMWPM}\addlegendentry{correlated MWPM}
      \epspts{p002}{tess}{sTESS}\addlegendentry{Tesseract}
      \epspts{p002}{mwc}{sMWC}\addlegendentry{MWC}
      \epspts{p002}{cs}{sCS}\addlegendentry{cluster-swap}
      \epszoombox{12.3}{17.7}{1e-10}{3e-8}{zA}
      \epstitle{$p = 0.2\%$}
    \end{axis}
    \begin{axis}[ymode=log, epszoom, name=zoomA, at={($(mainA.east)+(\epsGap,0)$)}, anchor=west, xmin=12.3, xmax=17.7, xtick={13,15,17}, ymin=1e-10, ymax=3e-8,
      ytick={1e-10,1e-9,1e-8}, yticklabels={\raisebox{-5pt}[\height][\depth]{$10^{-10}$},$10^{-9}$,$10^{-8}$}]  %
      \epsfit{p002}{mwpm}{cMW}\epsfit{p002}{cmwpm}{cCM}\epsfit{p002}{tess}{cTESS}\epsfit{p002}{mwc}{cMWC}\epsfit{p002}{cs}{cCS}
      \epspts{p002}{mwpm}{sMWPM}\epspts{p002}{cmwpm}{sCMWPM}\epspts{p002}{tess}{sTESS}\epspts{p002}{mwc}{sMWC}\epspts{p002}{cs}{sCS}
    \end{axis}
    \draw[black!60, densely dashed, line width=0.45pt] (zANE) -- (zoomA.north west) (zASE) -- (zoomA.south west);
    \renewcommand{\epsdxcmwpm}{-0.12}%
    \ifepsBzoom
      \begin{axis}[ymode=log, epsmain, name=mainB, at={($(mainA.south west)+(0,-\epsRow)$)}, anchor=north west, width=\epsWm,
        xmin=4, xmax=22, xtick={5,9,13,17,21}, ymin=1.5e-8, ymax=8e-3]
        \epsfive{p005}
        \epszoombox{14.3}{21.7}{4e-8}{1.5e-5}{zB}
        \epstitle{$p = 0.5\%$}
      \end{axis}
      \begin{axis}[ymode=log, epszoom, name=zoomB, at={($(mainB.east)+(\epsGap,0)$)}, anchor=west, xmin=14.3, xmax=21.7, xtick={15,17,19,21}, ymin=4e-8, ymax=1.5e-5,
        ytick={1e-7,1e-6,1e-5}, yticklabels={$10^{-7}$,$10^{-6}$,\raisebox{5pt}[\height][\depth]{$10^{-5}$\hspace{4pt}}},  %
        minor ytick={5e-8,6e-8,7e-8,8e-8,9e-8,2e-7,3e-7,4e-7,5e-7,6e-7,7e-7,8e-7,9e-7,2e-6,3e-6,4e-6,5e-6,6e-6,7e-6,8e-6,9e-6}]  %
        \epsfit{p005}{cmwpm}{cCM}\epsfit{p005}{mwc}{cMWC}\epsfit{p005}{cs}{cCS}
        \epspts{p005}{cmwpm}{sCMWPM}\epspts{p005}{mwc}{sMWC}\epspts{p005}{cs}{sCS}
      \end{axis}
      \draw[black!60, densely dashed, line width=0.45pt] (zBNE) -- (zoomB.north west) (zBSE) -- (zoomB.south west);
    \else
      \begin{axis}[ymode=log, epsmain, name=mainB, at={($(mainA.south west)+(0,-\epsRow)$)}, anchor=north west, width=\epsWf,
        xmin=4, xmax=22, xtick={5,7,9,11,13,15,17,19,21}, ymin=1.5e-8, ymax=8e-3]
        \epsfive{p005}
        \epstitle{$p = 0.5\%$}
      \end{axis}
    \fi
    \renewcommand{\epsdxcmwpm}{0}%
    \ifepsCzoom
      \begin{axis}[ymode=log, epsmain, name=mainC, at={($(mainB.south west)+(0,-\epsRow)$)}, anchor=north west, width=\epsWm,
        xmin=4, xmax=22, xtick={5,9,13,17,21}, ymin=6e-5, ymax=2e-2]
        \epsfivenotessfit{p0077}
        \epszoombox{14.3}{21.7}{1e-4}{1e-3}{zC}
        \epstitle{$p = 0.77\%$}
      \end{axis}
      \begin{axis}[ymode=log, epszoom, name=zoomC, at={($(mainC.east)+(\epsGap,0)$)}, anchor=west, xmin=14.3, xmax=21.7, xtick={15,17,19,21}, ymin=1e-4, ymax=1e-3,
        ytick={1e-4,1e-3}, yticklabels={\raisebox{-5pt}[\height][\depth]{$10^{-4}$},$10^{-3}$}]  %
        \epsfit{p0077}{cmwpm}{cCM}\epsfit{p0077}{mwc}{cMWC}\epsfit{p0077}{cs}{cCS}
        \epspts{p0077}{cmwpm}{sCMWPM}\epspts{p0077}{mwc}{sMWC}\epspts{p0077}{cs}{sCS}
      \end{axis}
      \draw[black!60, densely dashed, line width=0.45pt] (zCNE) -- (zoomC.north west) (zCSE) -- (zoomC.south west);
    \else
      \begin{axis}[ymode=log, epsmain, name=mainC, at={($(mainB.south west)+(0,-\epsRow)$)}, anchor=north west, width=\epsWf,
        xmin=4, xmax=22, xtick={5,7,9,11,13,15,17,19,21}, ymin=6e-5, ymax=2e-2]
        \epsfivenotessfit{p0077}
        \epstitle{$p = 0.77\%$}
      \end{axis}
    \fi
    \node[anchor=south, inner sep=0pt] at ($(mainA.north west)!0.5!(mainA.north west -| zoomA.north east)+(0,0.16cm)$) {\pgfplotslegendfromname{epslegend}};
  \end{tikzpicture}
  \caption{Logical error rate per round against distance, every decoder on the same shots; each dashed box is magnified in the panel to its right. Error bars are $68\%$ ranges. Solid lines are the fits \eqref{eq:lambda} to $d \geqslant 9$ (to $d \geqslant 11$ for Tesseract at $p = 0.2\%$) with their $68\%$ bands; dotted lines continue them to smaller distances. Tesseract is not fitted at $p = 0.77\%$, where its error rate rises with the distance.}
  \label{fig:eps}
\end{figure*}

\begin{table}[tbp]
  \centering
  \caption{Error suppression factors $\Lambda$ from fits of \eqref{eq:lambda} to the distances $d \geqslant 9$ ($d \geqslant 11$ for Tesseract at $p = 0.2\%$), with one standard deviation in the last digits; wherever a fit describes the counts poorly, namely wherever its deviance exceeds its number of degrees of freedom, the standard deviation has been enlarged by the square root of their ratio. The fits extend to $d = 17$ at $p = 0.2\%$ and to $d = 21$ at $p = 0.5\%$ and $0.77\%$ (to $d = 15$ for Tesseract at $p = 0.5\%$); Tesseract is not fitted at $p = 0.77\%$, where its error rate rises with the distance. At $p = 0.77\%$ the fits are poorer (deviances between $9$ and $21$ for $5$ degrees of freedom, whence the enlarged uncertainties), since so close to the thresholds the error rate no longer falls as a pure exponential over this range of distances.}
  \label{tab:lambda}
  \small\setlength{\tabcolsep}{4pt}
  \begin{tabular}{@{}lRRR@{}}
    \toprule
    decoder & \color{black} $p = 0.2\%$ & \color{black} $p = 0.5\%$ & \color{black} $p = 0.77\%$ \\
    \midrule
    MWPM & 5.23(4) & 1.80(2) & 1.174(11) \\
    correlated MWPM & 8.08(9) & 2.41(6) & 1.361(18) \\
    Tesseract & 7.9(2) & 1.6(2) & --- \\
    MWC & 9.13(16) & 2.74(11) & 1.58(3) \\
    cluster-swap & 9.53(16) & 2.89(13) & 1.58(3) \\
    \bottomrule
  \end{tabular}
\end{table}

\begin{figure*}[tbp]
  \centering
  \begin{tikzpicture}
    \begin{groupplot}[group style={group size=3 by 1, horizontal sep=1.5cm}, width=0.335\textwidth, height=5.6cm, grid=major, xlabel={distance $d$},
      ylabel={errors relative to cluster-swap}, ylabel style={font=\footnotesize}, ymin=0.95, ymax=1.6, ytick={1,1.2,1.4,1.6}, minor ytick={1.1,1.3,1.5}, yminorgrids, minor tick length=0pt, restrict y to domain=0:1.6, title style={font=\small, yshift=-4pt},
      every axis plot/.append style={every mark/.append style={scale=0.75}}]
      \nextgroupplot[title={$p = 0.2\%$}, xmin=4, xmax=19.3, xtick={5,7,9,11,13,15,17}, legend to name=ratiolegend, legend columns=2]  %
        \addplot[no marks, black!60, line width=0.4pt, dashed, domain=4:19.3, forget plot] {1};
        \draw[cTESS, line width=0.5pt] (axis cs:17.2,1.162) -- (axis cs:17.2,1.6);
        \draw[cTESS, line width=0.5pt] ($(axis cs:17.2,1.162)+(-1.3pt,0)$) -- ($(axis cs:17.2,1.162)+(1.3pt,0)$);
        \draw[-{Stealth[length=5pt, width=4.5pt]}, cTESS, line width=1.1pt] (axis cs:17.2,1.43) -- (axis cs:17.2,1.585);
        \node[cTESS, font=\scriptsize, anchor=west, inner sep=1.5pt] at (axis cs:17.35,1.5) {3.3};
        \addplot[sMWC, only marks, ebar] table[col sep=comma, x=xd, y=ratio, y error plus=ep, y error minus=em] {data/ratio_p002_mwc.csv};
        \addlegendentry{MWC}
        \addplot[sTESS, only marks, ebar] table[col sep=comma, x=xd, y=ratio, y error plus=ep, y error minus=em] {data/ratio_p002_tess.csv};
        \addlegendentry{Tesseract}
      \nextgroupplot[title={$p = 0.5\%$}, xmin=4, xmax=18, xtick={5,7,9,11,13,15,17}]
        \addplot[no marks, black!60, line width=0.4pt, dashed, domain=4:18] {1};
        \addplot[sMWC, only marks, ebar] table[col sep=comma, x=xd, y=ratio, y error plus=ep, y error minus=em] {data/ratio_p005_mwc.csv};
        \addplot[sTESS, only marks, ebar] table[col sep=comma, x=xd, y=ratio, y error plus=ep, y error minus=em] {data/ratio_p005_tess.csv};
        \draw[-{Stealth[length=5pt, width=4.5pt]}, cTESS, line width=1.1pt] (axis cs:13.2,1.43) -- (axis cs:13.2,1.585);
        \node[cTESS, font=\scriptsize, anchor=east, inner sep=1.5pt] at (axis cs:13.0,1.5) {2.1};
        \draw[-{Stealth[length=5pt, width=4.5pt]}, cTESS, line width=1.1pt] (axis cs:15.2,1.43) -- (axis cs:15.2,1.585);
        \node[cTESS, font=\scriptsize, anchor=west, inner sep=1.5pt] at (axis cs:15.4,1.5) {9.9};
      \nextgroupplot[title={$p = 0.77\%$}, xmin=4, xmax=22, xtick={5,9,13,17,21}]
        \addplot[no marks, black!60, line width=0.4pt, dashed, domain=4:22] {1};
        \addplot[sMWC, only marks, ebar] table[col sep=comma, x=xd, y=ratio, y error plus=ep, y error minus=em] {data/ratio_p0077_mwc.csv};
        \addplot[sTESS, only marks, ebar] table[col sep=comma, x=xd, y=ratio, y error plus=ep, y error minus=em] {data/ratio_p0077_tess.csv};
        \draw[-{Stealth[length=5pt, width=4.5pt]}, cTESS, line width=1.1pt] (axis cs:13.2,1.43) -- (axis cs:13.2,1.585);
        \node[cTESS, font=\scriptsize, anchor=west, inner sep=1.5pt] at (axis cs:13.5,1.5) {3.2};
    \end{groupplot}
    \node[anchor=south] at ($(group c2r1.north)+(0,0.75cm)$) {\pgfplotslegendfromname{ratiolegend}};
  \end{tikzpicture}
  \caption{The number of logical errors of minimum-weight clustering and of Tesseract divided by that of the cluster-swap decoder on the same shots. The $68\%$ ranges take the pairing into account: they are set by the shots on which the two decoders disagree. At $p = 0.5\%$, the ratios of Tesseract at $d = 13$ and $15$, and at $p = 0.77\%$ its ratio at $d = 13$, lie above the range of the vertical axis, as the arrows indicate, with the values written beside them. At $p = 0.2\%$, Tesseract is run with a wider beam at $d = 15$ (Appendix~\ref{app:references}), which lowers its ratio there; at $d = 17$ its ratio, from a $2\%$ subsample of the shots, again lies above the range, and the part of its $68\%$ range inside the panel is drawn. The matching decoders lie far off this scale.}
  \label{fig:ratio}
\end{figure*}
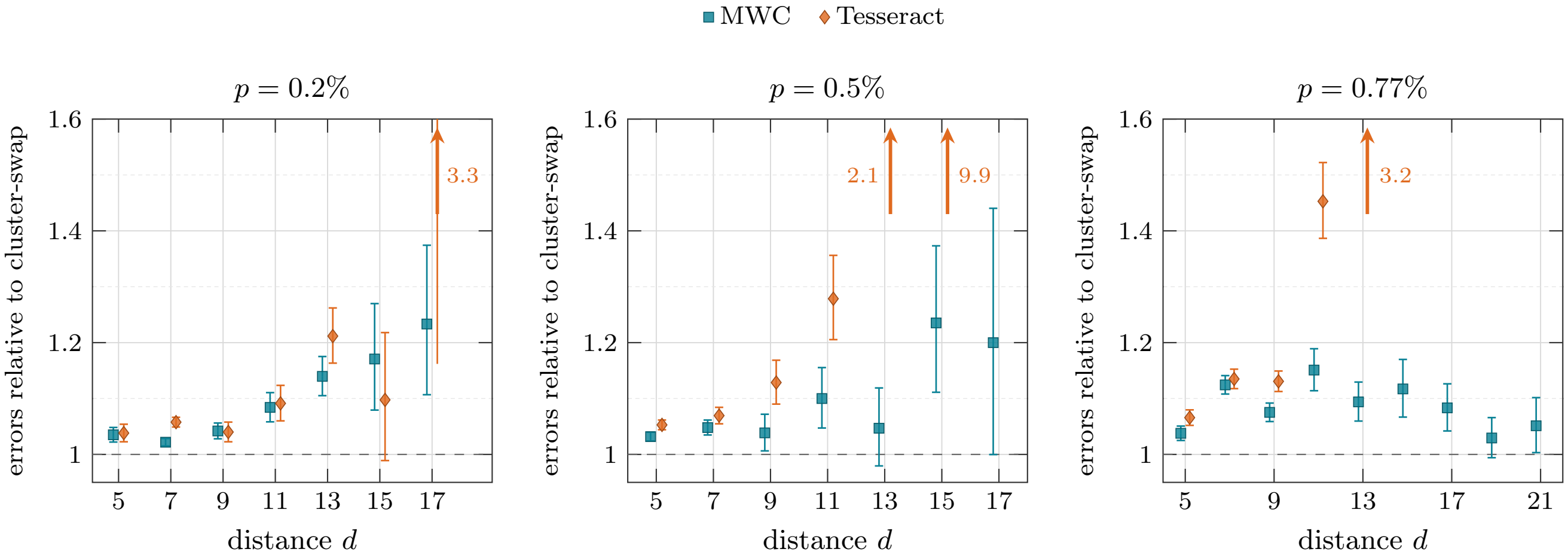

The results are shown in Figure~\ref{fig:eps}, and the suppression factors are collected in Table~\ref{tab:lambda} and drawn in Figure~\ref{fig:lambdap}; the numbers of errors and of shots behind them are listed in Table~\ref{tab:counts} of Appendix~\ref{app:tables}. Since the suppression factor describes the approach to large distances, the two smallest codes appear in the figure but do not enter the fits; the fit of Tesseract at $p = 0.2\%$ begins at $d = 11$. At $p = 0.2\%$ and $0.5\%$, the cluster-swap decoder has the largest suppression factor, followed by minimum-weight clustering. At $p = 0.2\%$, it reaches $\Lambda = 9.5(2)$, against $9.1(2)$ for MWC, $8.08(9)$ for correlated matching, $7.9(2)$ for Tesseract and $5.23(4)$ for plain matching; at $p = 0.5\%$ the order is the same except for Tesseract, whose suppression factor of $1.6(2)$ is the lowest of the five, for the reason given below. At $p = 0.77\%$ the two cluster decoders share the largest suppression factor, $\Lambda = 1.58(3)$, against $1.36(2)$ for correlated matching and $1.17(1)$ for plain matching, while the error rate of Tesseract rises with the distance there, so that we do not fit a suppression factor to it; MWC nonetheless makes between $3\%$ and $15\%$ more errors than the cluster-swap decoder at every distance (Figure~\ref{fig:ratio}).

The logarithmic scale of Figure~\ref{fig:eps} hides the differences among the three decoders which operate on the hypergraph, and Figure~\ref{fig:ratio} therefore shows the numbers of errors of minimum-weight clustering and of Tesseract relative to that of the cluster-swap decoder. Since the decoders are run on the same shots, the uncertainty of such a ratio comes only from the shots on which the two decoders disagree, and it is much smaller than the uncertainties of the two counts taken separately would suggest.

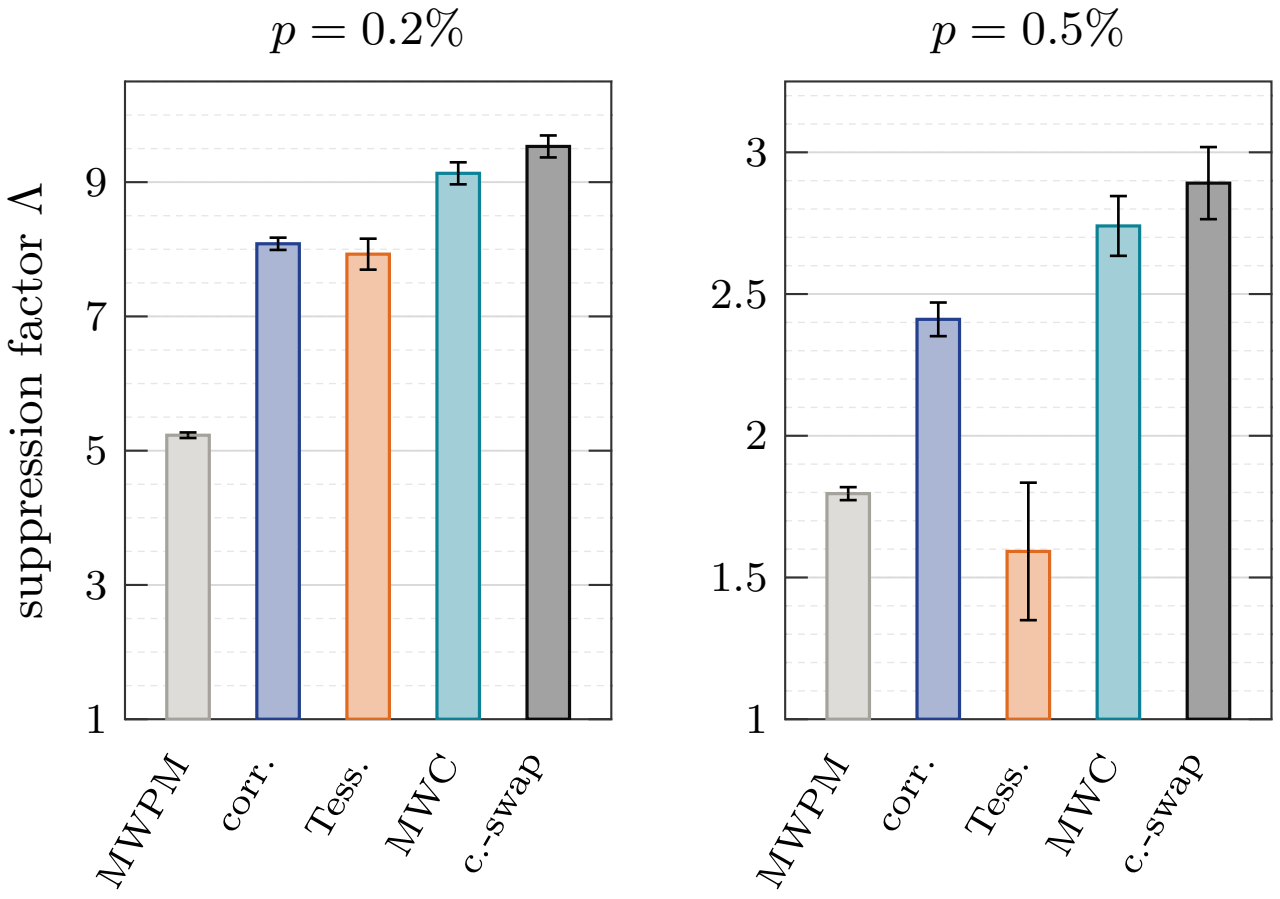
\begin{figure}[tbp]
  \centering
  \begin{tikzpicture}
    \begin{groupplot}[group style={group size=2 by 1, horizontal sep=1.15cm}, width=0.555\columnwidth, height=5.8cm, ymajorgrids, xmin=-0.7, xmax=4.7,
      xtick={0,1,2,3,4}, xticklabels={MWPM, corr., Tess., MWC, c.-swap}, xticklabel style={rotate=60, anchor=east, font=\scriptsize}, xtick style={draw=none},
      title style={font=\small, yshift=-4pt}, ybar, /pgf/bar width=8pt, /pgf/bar shift=0pt,
      error bars/y dir=both, error bars/y explicit, error bars/error bar style={line width=0.5pt, black}, error bars/error mark options={rotate=90, mark size=1.6pt, line width=0.5pt, black}]
      \nextgroupplot[title={$p = 0.2\%$}, ylabel={suppression factor $\Lambda$}, ymin=1, ymax=10.5, ytick={1,3,5,7,9}, minor ytick={1,1.5,...,10.5}, yminorgrids, minor tick length=0pt]
        \addplot[fill=cMW!38, draw=cMW, line width=0.6pt] table[col sep=comma, x=i, y=Lambda, y error=err, restrict expr to domain={\thisrow{i}}{0:0}] {data/lambda_p002.csv};
        \addplot[fill=cCM!38, draw=cCM, line width=0.6pt] table[col sep=comma, x=i, y=Lambda, y error=err, restrict expr to domain={\thisrow{i}}{1:1}] {data/lambda_p002.csv};
        \addplot[fill=cTESS!38, draw=cTESS, line width=0.6pt] table[col sep=comma, x=i, y=Lambda, y error=err, restrict expr to domain={\thisrow{i}}{2:2}] {data/lambda_p002.csv};
        \addplot[fill=cMWC!38, draw=cMWC, line width=0.6pt] table[col sep=comma, x=i, y=Lambda, y error=err, restrict expr to domain={\thisrow{i}}{3:3}] {data/lambda_p002.csv};
        \addplot[fill=cCS!38, draw=cCS, line width=0.6pt] table[col sep=comma, x=i, y=Lambda, y error=err, restrict expr to domain={\thisrow{i}}{4:4}] {data/lambda_p002.csv};
      \nextgroupplot[title={$p = 0.5\%$}, ymin=1, ymax=3.25, ytick={1,1.5,2,2.5,3}, minor ytick={1,1.1,...,3.21}, yminorgrids, minor tick length=0pt]
        \addplot[fill=cMW!38, draw=cMW, line width=0.6pt] table[col sep=comma, x=i, y=Lambda, y error=err, restrict expr to domain={\thisrow{i}}{0:0}] {data/lambda_p005.csv};
        \addplot[fill=cCM!38, draw=cCM, line width=0.6pt] table[col sep=comma, x=i, y=Lambda, y error=err, restrict expr to domain={\thisrow{i}}{1:1}] {data/lambda_p005.csv};
        \addplot[fill=cTESS!38, draw=cTESS, line width=0.6pt] table[col sep=comma, x=i, y=Lambda, y error=err, restrict expr to domain={\thisrow{i}}{2:2}] {data/lambda_p005.csv};
        \addplot[fill=cMWC!38, draw=cMWC, line width=0.6pt] table[col sep=comma, x=i, y=Lambda, y error=err, restrict expr to domain={\thisrow{i}}{3:3}] {data/lambda_p005.csv};
        \addplot[fill=cCS!38, draw=cCS, line width=0.6pt] table[col sep=comma, x=i, y=Lambda, y error=err, restrict expr to domain={\thisrow{i}}{4:4}] {data/lambda_p005.csv};
    \end{groupplot}
  \end{tikzpicture}
  \caption{The error suppression factors of Table~\ref{tab:lambda} at $p = 0.2\%$ and $0.5\%$, with one standard deviation. The vertical axes begin at $\Lambda = 1$, the value at which a decoder ceases to suppress errors, and differ in range between the two panels.}
  \label{fig:lambdap}
\end{figure}

It is worth remarking on Tesseract's place in this ordering. Tesseract searches for the most likely error, and where its search succeeds it realizes the MLE decoder; yet, its suppression factor does not exceed that of minimum-weight clustering at either of the two error rates at which we fit one. There are two reasons. The first is that the search itself fails more and more often as the number of fired detectors grows, so that at the larger distances Tesseract falls short of the true MLE decoder; the evidence is given in Appendix~\ref{app:references}. This failure is what places Tesseract last at $p = 0.5\%$, below even plain matching, and what keeps its error rate from falling with the distance at $p = 0.77\%$: at $p = 0.5\%$ and $d = 13$, for instance, it makes $133$ errors on the $2\times10^{5}$ shots of Table~\ref{tab:counts}, where the exact MLE decoder makes $72$, so that the low suppression factor reflects the degradation of Tesseract as an approximation to the MLE decoder and not a property of the MLE decoder itself. A second reason provides an explanation of how the error suppression factor of MWC could potentially be greater than that of the actual MLE --- each block of the library carries the entropy of the polymers which realize it, whereas a single error carries none; that is, whereas the MLE always decides by a single error configuration, the MWC decides by a single clustering which is already a sum of many individual error configurations.

\subsection{Closing the Gap to the MLD}
\label{sec:gap}

Error rates relative to other decoders allow us to say how much has been gained over them, but they do not determine how much remains. For that one needs the error rate of the optimal decoder on the same shots, and we now describe how we obtain it, since the comparison of this subsection is the main result of the paper.

\paragraph{The two references.} For a given set of shots, we determine the decisions of two references, the MLE decoder and the MLD. First, on every shot we run Tesseract, and on the shots which matter --- those on which the cluster-swap decoder, minimum-weight clustering or Tesseract errs or on which two of them disagree, those which the cluster decoder identifies as near ties, as well as a random sample of the remainder as a control --- we compute the lightest error of each logical class exactly, by integer programming, which either certifies Tesseract's answer or replaces it, giving the MLE. The more difficult to obtain is the MLD. On the same subsets of shots, we compute the sector partition functions $Z_0(S)$ and $Z_1(S)$ themselves by a direct sum over error configurations organized as a sweep over the detectors, in which configurations whose weight exceeds the running minimum by more than a truncation $\Delta$ are discarded. With $\Delta = 25$ nats, which we use throughout, the discarded fraction of the partition function is below $10^{-3}$ at $p = 0.2\%$ and at $d \leqslant 9$ at $p = 0.5\%$, and it reaches $2\times10^{-3}$ at the largest distances of the two higher error rates; we call these sums `near-exact'. The details of both computations are in Appendix~\ref{app:references}.

\begin{figure*}[tbp]
  \centering
  \begin{tikzpicture}
    \begin{groupplot}[group style={group size=3 by 1, horizontal sep=1.7cm}, width=0.33\textwidth, height=6.6cm, xmin=4, xmax=16, xtick={5,7,9,11,13,15}, grid=major,
      xlabel={distance $d$}, ylabel style={font=\footnotesize}, title style={font=\small, yshift=-4pt},
      minor tick length=0pt, yminorgrids, every axis plot/.append style={every mark/.append style={scale=0.75}}]
      \nextgroupplot[title={cluster-swap}, ylabel={fraction of the gap closed}, ymin=0.66, ymax=1.012, ytick={0.7,0.75,0.8,0.85,0.9,0.95,1}, minor ytick={0.66,0.67,...,1.01},
        yticklabel style={/pgf/number format/fixed, /pgf/number format/precision=2}, legend to name=gaplegend, legend columns=3]
        \addplot[no marks, black!60, dashed, line width=0.4pt, domain=4:16, forget plot] {1};
        \addplot[sPa, only marks, ebar] table[col sep=comma, x expr=\thisrow{d}-0.2, y=expected, y error plus=ep, y error minus=em] {data/gap_p002_cs.csv};
        \addlegendentry{$p = 0.2\%$}
        \addplot[sPb, only marks, ebar] table[col sep=comma, x=d, y=expected, y error plus=ep, y error minus=em] {data/gap_p005_cs.csv};
        \addlegendentry{$p = 0.5\%$}
        \addplot[sPc, only marks, ebar] table[col sep=comma, x expr=\thisrow{d}+0.2, y=expected, y error plus=ep, y error minus=em] {data/gap_p0077_cs.csv};
        \addlegendentry{$p = 0.77\%$}
      \nextgroupplot[title={minimum-weight clustering}, ylabel={fraction of the gap closed}, ymin=-2.2, ymax=0.7, ytick={-2,-1.5,-1,-0.5,0,0.5}, minor ytick={-2.2,-2.1,...,0.7},
        yticklabel style={/pgf/number format/fixed, /pgf/number format/precision=1}]
        \addplot[no marks, black!60, dashed, line width=0.4pt, domain=4:16] {0};
        \addplot[sPa, only marks, ebar] table[col sep=comma, x expr=\thisrow{d}-0.2, y=expected, y error plus=ep, y error minus=em] {data/gap_p002_mwc.csv};
        \addplot[sPb, only marks, ebar] table[col sep=comma, x=d, y=expected, y error plus=ep, y error minus=em] {data/gap_p005_mwc.csv};
        \addplot[sPc, only marks, ebar] table[col sep=comma, x expr=\thisrow{d}+0.2, y=expected, y error plus=ep, y error minus=em] {data/gap_p0077_mwc.csv};
      \nextgroupplot[title={size of the gap}, ylabel={excess errors of the MLE decoder (\%)}, ymin=0, ymax=18, ytick={0,5,10,15}, minor ytick={0,1,...,18}]
        \addplot[sPa, ebar] table[col sep=comma, x expr=\thisrow{d}-0.2, y=percent, y error plus=pp, y error minus=pm] {data/gapsize_p002.csv};
        \addplot[sPb, ebar] table[col sep=comma, x=d, y=percent, y error plus=pp, y error minus=pm] {data/gapsize_p005.csv};
        \addplot[sPc, ebar] table[col sep=comma, x expr=\thisrow{d}+0.2, y=percent, y error plus=pp, y error minus=pm] {data/gapsize_p0077.csv};
    \end{groupplot}
    \node[anchor=south] at ($(group c2r1.north)+(0,0.75cm)$) {\pgfplotslegendfromname{gaplegend}};
  \end{tikzpicture}
  \caption{Left: the fraction of the gap between the MLE decoder ($f = 0$) and the MLD ($f = 1$) closed by the cluster-swap decoder, from the expected excess errors \eqref{eq:expected}, with $68\%$ ranges. Middle: the same fraction for minimum-weight clustering alone; note the different vertical scale. Right: the size of the gap itself, namely the expected excess errors $\mathcal{E}_{\mathrm{MLE}}$ of the MLE decoder as a percentage of the errors of the MLD, with the same ranges. Points at the same distance are displaced horizontally for legibility.}
  \label{fig:gap}
\end{figure*}
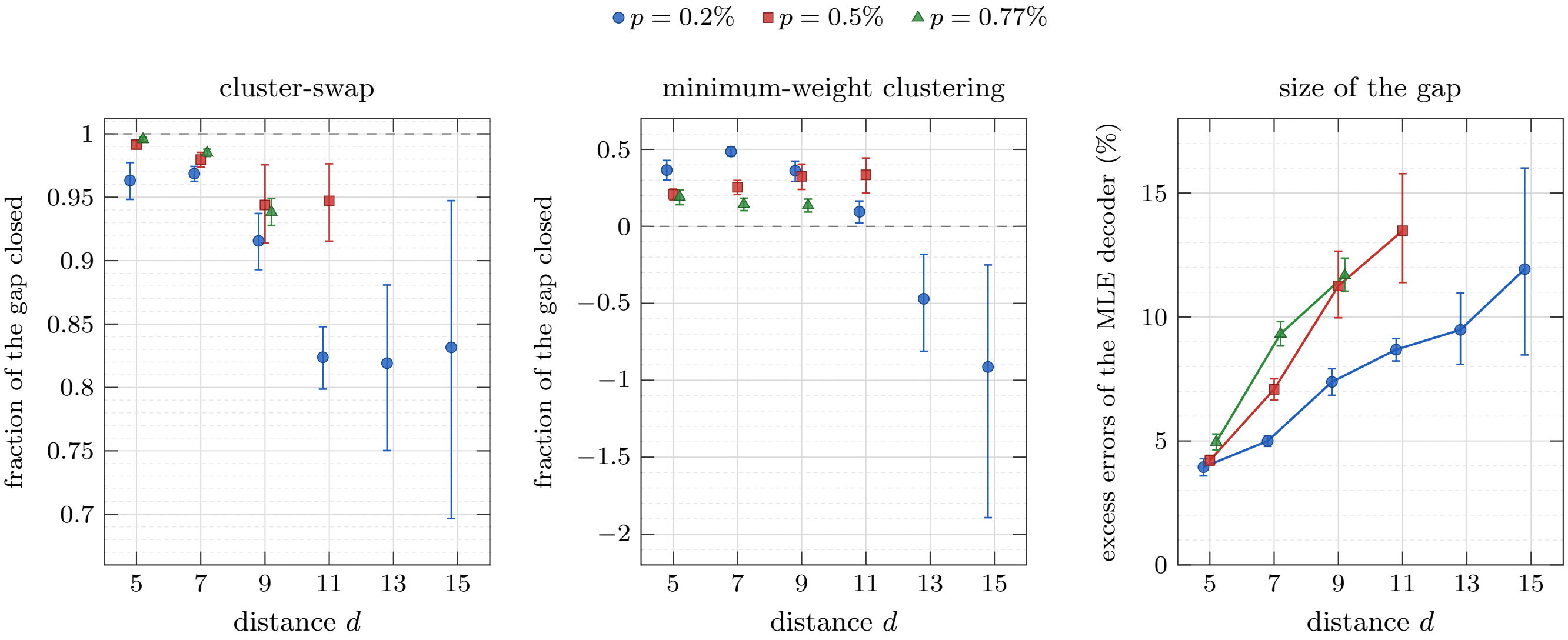

\paragraph{The fraction of the gap closed.} Let $\epsilon_{\mathrm{MLE}}$, $\epsilon_{\mathrm{MLD}}$ and $\epsilon_D$ be the per-round error rates of the two references and of another decoder $D$ on the same shots. We define the fraction of the gap closed by $D$ as
\begin{equation}\label{eq:fraction}
  f_D \equiv \frac{\epsilon_{\mathrm{MLE}} - \epsilon_D}{\epsilon_{\mathrm{MLE}} - \epsilon_{\mathrm{MLD}}},
\end{equation}
so that $f = 0$ for a decoder as accurate as the most likely error and $f = 1$ for an exactly optimal one. If the three rates are obtained by counting errors, then $f_D$ is a ratio of small differences of counts, and it is noisy even when the counts are in the thousands because a decoder which decides a near tie differently from the MLD is still right about half the time. There is, fortunately, a better way to measure the same quantity. On a shot with logit $X$, a decoder which decides against the MLD loses exactly $\tanh\Big(\frac{|X|}{2}\Big)$ in probability of success, and nothing otherwise. The expected number of errors of $D$ in excess of the MLD, which we call $\mathcal{E}_D$, is therefore
\begin{equation}\label{eq:expected}
  \mathcal{E}_D = \sum_{\text{shots where } D \neq \mathrm{MLD}} \tanh\left(\frac{|X|}{2}\right),
\end{equation}
which does not depend on the actual logical outcomes of the shots at all, and the \emph{expected} fraction of the gap closed is obtained from \eqref{eq:fraction} with the counts of $D$ and of the MLE decoder replaced by the count of the MLD plus $\mathcal{E}_D$ and $\mathcal{E}_{\mathrm{MLE}}$, respectively. In the limit of many shots, the counted and expected fractions agree; at finite statistics, however, the expected one is far sharper because it eliminates sampling noise, and hence it is the one we quote as our result, with the counted fraction beside it.

\paragraph{Results.} Figure~\ref{fig:gap} and Table~\ref{tab:gap} of Appendix~\ref{app:tables} contain the results. The gap itself is not large: in expectation, the MLE decoder makes between $4\%$ and $13\%$ more logical errors than the optimal decoder, and the excess grows with the distance and with the error rate, as it should for a discrepancy which is entropic in origin. Of this gap, the cluster-swap decoder closes $96\%$ or more at the two smallest distances and more than $90\%$ at every other point except $d = 11$, $13$ and $15$ at $p = 0.2\%$, where it closes $82\%$, $82\%$ and $83\%$, respectively; the last of these rests on some $40$ errors only, and its $68\%$ range extends from $70\%$ to $95\%$. In absolute terms, the expected number of errors of the cluster-swap decoder exceeds that of the MLD by between $0.02\%$ and $2.0\%$. Minimum-weight clustering, by contrast, closes less than half of it at every point, and at $d = 13$ and $15$ at $p = 0.2\%$ it makes more errors than the MLE decoder itself, so that it is the swap gas which supplies the majority of the entropy. The same conclusion follows from the direct comparison with the MLE decoder on the same shots, without reference to the sector sums: at the two higher error rates, the shots on which the cluster-swap decoder alone is right outnumber those on which the MLE decoder alone is right by between $3$ and $8$ standard deviations at every distance.

Two trends are visible in Figure~\ref{fig:gap}. First, at a fixed error rate the fraction closed by the cluster-swap decoder decreases slowly as the distance grows. A likely, though as-yet-unconfirmed, explanation is that at a fixed cutoff $L$, a library is relatively less complete at a larger distance, where the syndromes are larger and more of the blocks which a shot needs lie above the cutoff. Second, at a fixed distance $d \leqslant 9$, where all three error rates have been measured, the fraction closed by minimum-weight clustering decreases as the error rate grows, whereas the fraction closed by the cluster-swap decoder increases or holds steady. This is what one expects if the entropy of the fluctuations, which only the swap gas captures, becomes more important as the threshold is approached.

\section{Latency and Accuracy Tradeoff; Minimum-Weight Clustering}
\label{sec:latency}

Accuracy is one of the two main requirements for a decoder; the other is that it be fast enough to keep pace with the quantum computer \cite{Terhal2015,Battistel2023,Skoric2023}. We have not yet optimized the cluster decoders for speed: they are written in Python with compiled inner loops, and their integer programs are passed to a general-purpose solver \cite{HuangfuHall2018}. The timings of this section should be read with three points in mind. First, they are latencies for decoding one shot at a time, in a single process on one processor core; we have not batched shots, which is where the neural-network form of the decoder to be presented in the sequel will have its advantage. Second, we quote the time per round, namely the time per shot divided by the number of rounds $d$, since it is the time per round which must be compared with the cycle time of the hardware. Third, every decoder was timed alone and on the same type of processor\footnote{An Intel Xeon Platinum 8480CL or 8480+, two variants of the same generation (Sapphire Rapids) in machines of the same configuration. The inner loops of our decoders are compiled on their first use, and the time so spent is measured and excluded.}, but on machines shared with other work, so that the timings fluctuate with the load by more than their statistical error bars indicate: where the cluster-swap decoder has decoded the same shots twice, once for the timings of this section and once for the error rates of Section~\ref{sec:lambda}, when several processes shared a machine, the second decoding took between $3\%$ less and $26\%$ more time than the first. All timings are for exactly the decoders and settings of Section~\ref{sec:accuracy}, with nothing relaxed in favor of speed; what is gained by relaxing them is examined at the end of the section.

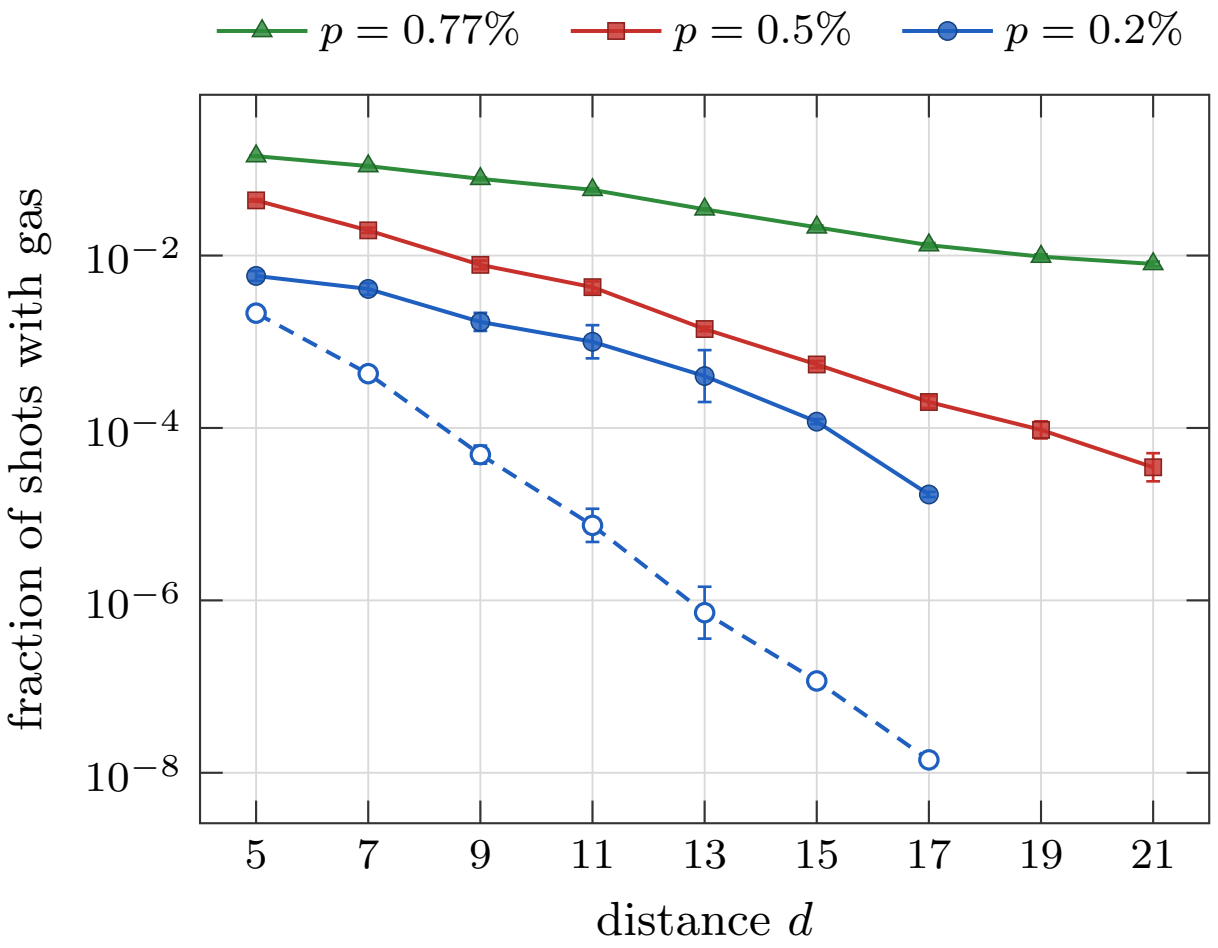
\begin{figure}[tbp]
  \centering
  \begin{tikzpicture}
    \begin{axis}[width=0.955\columnwidth, height=6.4cm, ymode=log, grid=major, xlabel={distance $d$}, ylabel={fraction of shots with gas},
      every axis plot/.append style={every mark/.append style={scale=0.75}},
      xmin=4, xmax=22, xtick={5,7,9,11,13,15,17,19,21}, legend style={at={(0.5,1.03)}, anchor=south}, legend columns=3]
      \addplot[sPc, ebar] table[col sep=comma, x=d, y=frac, y error plus expr=\thisrow{hi}-\thisrow{frac}, y error minus expr=\thisrow{frac}-\thisrow{lo}] {data/gasfrac_p0077.csv};
      \addlegendentry{$p = 0.77\%$}
      \addplot[sPb, ebar] table[col sep=comma, x=d, y=frac, y error plus expr=\thisrow{hi}-\thisrow{frac}, y error minus expr=\thisrow{frac}-\thisrow{lo}] {data/gasfrac_p005.csv};
      \addlegendentry{$p = 0.5\%$}
      \addplot[sPa, ebar] table[col sep=comma, x=d, y=frac, y error plus expr=\thisrow{hi}-\thisrow{frac}, y error minus expr=\thisrow{frac}-\thisrow{lo}] {data/gasfrac_p002b.csv};
      \addlegendentry{$p = 0.2\%$}
      \addplot[sPa, ebar, densely dashed, every mark/.append style={fill=white, fill opacity=1, draw=cPa, line width=0.6pt}, forget plot] table[col sep=comma, x=d, y=frac, y error plus expr=\thisrow{hi}-\thisrow{frac}, y error minus expr=\thisrow{frac}-\thisrow{lo}] {data/gasfrac_p002.csv};
    \end{axis}
  \end{tikzpicture}
  \caption{The fraction of shots on which the cluster-swap decoder evaluates the swap gas, namely those whose gap $G$ between the lightest partitions of the two sectors is at most $3.5$ nats. At $p = 0.2\%$, the filled symbols give the fraction among the shots below the screen and the open symbols the fraction among all shots. Error bars are $68\%$ ranges.}
  \label{fig:gasfraction}
\end{figure}

\begin{figure*}[p]
  \centering
  \begin{tikzpicture}
    \begin{groupplot}[group style={group size=2 by 2, horizontal sep=1.62cm, vertical sep=1.75cm}, scale only axis, width=0.405\textwidth, height=0.312\textheight, ymode=log, grid=both,
      xlabel={distance $d$}, ylabel={mean time per round (ms)}, ylabel style={yshift=-5pt}, xmin=4, xmax=22, xtick={5,7,9,11,13,15,17,19,21}, ymin=4e-4, ymax=2.2e4,
      ytick={1e-3,1e-2,1e-1,1e0,1e1,1e2,1e3,1e4}, title style={font=\small, yshift=-4pt}, every axis plot/.append style={every mark/.append style={scale=0.7}}]
      \nextgroupplot[title={$p = 0.2\%$, shots below the screen}, xmax=18, xtick={5,7,9,11,13,15,17}, ymax=2.2e2, ytick={1e-3,1e-2,1e-1,1e0,1e1,1e2}, legend to name=latlegend, legend columns=5]
        \latregionsy
        \addlegendimage{sMWPM}\addlegendentry{MWPM}
        \addlegendimage{sCMWPM}\addlegendentry{correlated MWPM}
        \addplot[sTESS, ebar] table[col sep=comma, x=d, y=mean, y error=sem] {data/lat_p002b_tess.csv};
        \addlegendentry{Tesseract}
        \addplot[sMWC, ebar] table[col sep=comma, x=d, y=mean, y error=sem] {data/lat_p002b_mwc.csv};
        \addlegendentry{MWC}
        \addplot[sCS, ebar] table[col sep=comma, x=d, y=mean, y error=sem] {data/lat_p002b_cs.csv};
        \addlegendentry{cluster-swap}
      \nextgroupplot[title={$p = 0.2\%$, all shots}, xmax=18, xtick={5,7,9,11,13,15,17}, ymax=2.2e2, ytick={1e-3,1e-2,1e-1,1e0,1e1,1e2}]
        \latregionsy
        \addplot[sMWPM, ebar] table[col sep=comma, x=d, y=mean, y error=sem] {data/lat_p002_mwpm.csv};
        \addplot[sCMWPM, ebar] table[col sep=comma, x=d, y=mean, y error=sem] {data/lat_p002_cmwpm.csv};
        \addplot[sTESS, ebar] table[col sep=comma, x=d, y=mean, y error=sem] {data/lat_p002_tess.csv};
        \addplot[sMWC, ebar] table[col sep=comma, x=d, y=mean, y error=sem] {data/lat_p002_mwc.csv};
        \addplot[sCS, ebar] table[col sep=comma, x=d, y=mean, y error=sem] {data/lat_p002_cs.csv};
      \nextgroupplot[title={$p = 0.5\%$}]
        \latregionsy
        \addplot[sMWPM, ebar] table[col sep=comma, x=d, y=mean, y error=sem] {data/lat_p005_mwpm.csv};
        \addplot[sCMWPM, ebar] table[col sep=comma, x=d, y=mean, y error=sem] {data/lat_p005_cmwpm.csv};
        \addplot[sTESS, ebar] table[col sep=comma, x=d, y=mean, y error=sem] {data/lat_p005_tess.csv};
        \addplot[sMWC, ebar] table[col sep=comma, x=d, y=mean, y error=sem] {data/lat_p005_mwc.csv};
        \addplot[sCS, ebar] table[col sep=comma, x=d, y=mean, y error=sem] {data/lat_p005_cs.csv};
      \nextgroupplot[title={$p = 0.77\%$}]
        \latregionsy
        \addplot[sMWPM, ebar] table[col sep=comma, x=d, y=mean, y error=sem] {data/lat_p0077_mwpm.csv};
        \addplot[sCMWPM, ebar] table[col sep=comma, x=d, y=mean, y error=sem] {data/lat_p0077_cmwpm.csv};
        \addplot[sTESS, ebar] table[col sep=comma, x=d, y=mean, y error=sem] {data/lat_p0077_tess.csv};
        \addplot[sMWC, ebar] table[col sep=comma, x=d, y=mean, y error=sem] {data/lat_p0077_mwc.csv};
        \addplot[sCS, ebar] table[col sep=comma, x=d, y=mean, y error=sem] {data/lat_p0077_cs.csv};
    \end{groupplot}
    \node[anchor=south] at ($(group c1r1.north)!0.5!(group c2r1.north)+(0,0.75cm)$) {\pgfplotslegendfromname{latlegend}};
  \end{tikzpicture}
  \caption{Mean time to decode one round, namely the mean processor time per shot divided by the number of rounds $d$, against distance. Each decoder is run alone, one shot at a time, in a single process on one core, with exactly the settings used for the error rates of Section~\ref{sec:accuracy}; all decoders are timed on the same type of processor. Minimum-weight clustering is timed as a decoder in its own right, which finds the lightest partition and stops. Error bars are one standard error of the mean. Upper left: the shots below the screen at $p = 0.2\%$, without the time of the screen. Upper right: all shots at $p = 0.2\%$, where the three decoders which sit behind the screen are charged with the time of the screen on every shot and with their own time on the fraction of shots below it. At $p = 0.77\%$ and $d \geqslant 13$, the mean of the cluster-swap decoder is taken over all the shots of Section~\ref{sec:lambda}, of which $1{,}000$ at each distance were timed alone and the others during their decoding, each in a single process. The shaded regions mark the times per round which keep pace with the hardware: at most one microsecond for superconducting processors, and at most one millisecond for trapped-ion and neutral-atom processors \cite{Gu2026}.}
  \label{fig:latency}
\end{figure*}
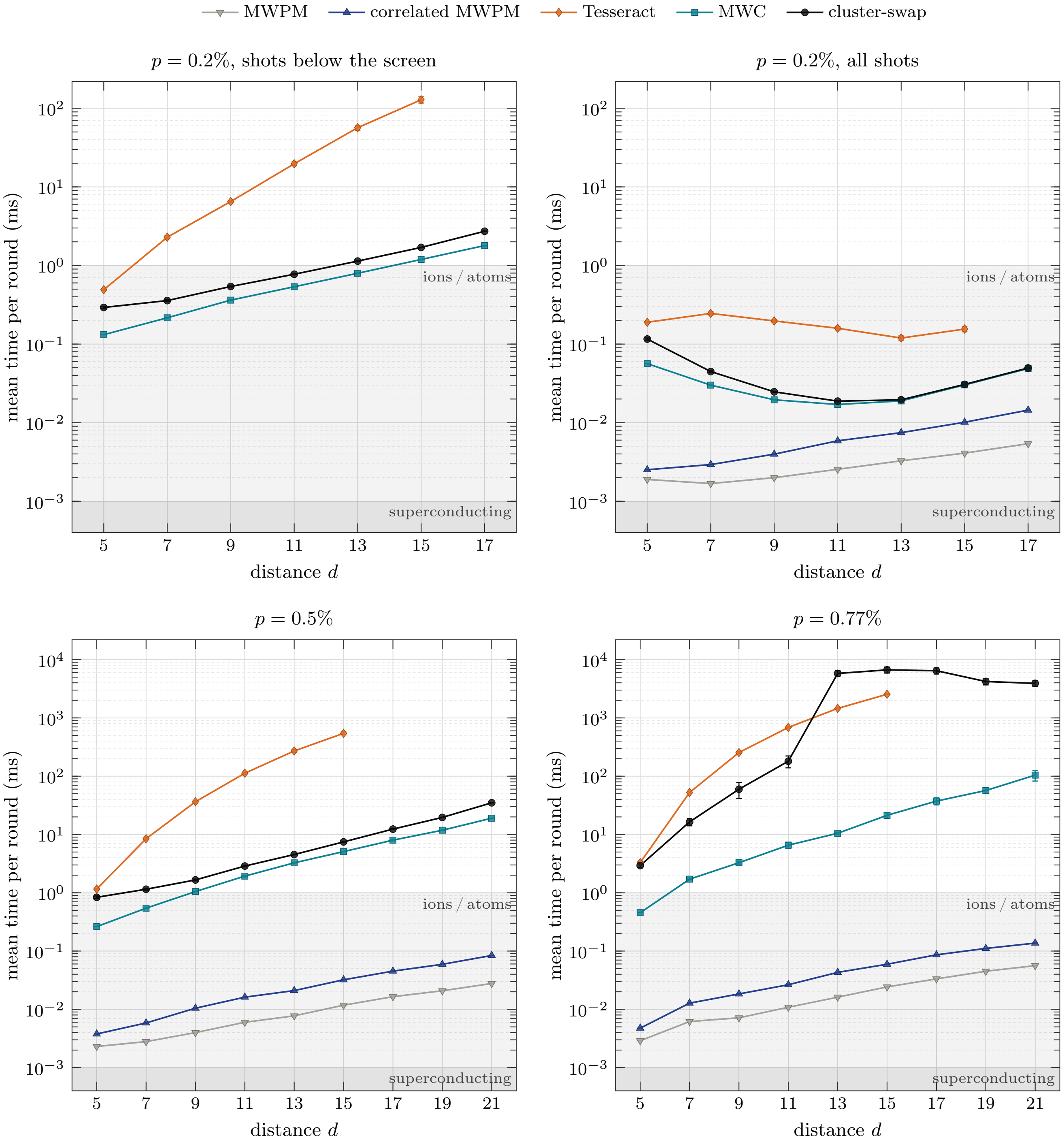

Figure~\ref{fig:latency} shows the mean time per round of the five decoders, and Figure~\ref{fig:tradeoff} places them in the plane of latency and accuracy. The matching decoders take microseconds per round, between $2$ and $84$~$\mu$s at $p = 0.5\%$ for the distances shown. The three decoders which operate on the hypergraph of the detector error model are slower by two to five orders of magnitude, and they differ greatly among themselves. The hierarchy of truncations of Section~\ref{sec:decoders} is also a hierarchy of cost, and we take its levels in turn.

\newcommand{\tradeseries}[1]{%
  \addplot[sMWPM, ebarxy] table[col sep=comma, x=lat, y=eps, x error=lat_sem, y error plus=eps_plus, y error minus=eps_minus] {data/trade_#1_mwpm.csv};
  \addplot[sCMWPM, ebarxy] table[col sep=comma, x=lat, y=eps, x error=lat_sem, y error plus=eps_plus, y error minus=eps_minus] {data/trade_#1_cmwpm.csv};
  \addplot[sTESS, ebarxy] table[col sep=comma, x=lat, y=eps, x error=lat_sem, y error plus=eps_plus, y error minus=eps_minus] {data/trade_#1_tess.csv};
  \addplot[sMWC, ebarxy] table[col sep=comma, x=lat, y=eps, x error=lat_sem, y error plus=eps_plus, y error minus=eps_minus] {data/trade_#1_mwc.csv};
  \addplot[sCS, ebarxy] table[col sep=comma, x=lat, y=eps, x error=lat_sem, y error plus=eps_plus, y error minus=eps_minus] {data/trade_#1_cs.csv};}
\newcommand{\tradelabels}[2]{%
  \addplot[only marks, mark=none, forget plot, nodes near coords, point meta=explicit symbolic, visualization depends on={value \thisrow{dx} \as \ldx}, visualization depends on={value \thisrow{dy} \as \ldy},
    every node near coord/.style={font=\tiny, anchor=center, inner sep=0pt, text=#1, xshift=\ldx, yshift=\ldy}] table[x=lat, y=eps, meta=lab, row sep=\\] {#2};}

\begin{figure*}[p]
  \centering
  \begin{tikzpicture}
    \begin{groupplot}[group style={group size=1 by 3, vertical sep=1.75cm}, width=0.97\textwidth, height=0.272\textheight, xmode=log, ymode=log, grid=both, every axis plot/.append style={every mark/.append style={scale=0.7}},
      xlabel={mean time per round (ms)}, ylabel={$\epsilon_L$}, xmin=4e-4, xmax=2e4, xtick={1e-3,1e-2,1e-1,1e0,1e1,1e2,1e3,1e4},
      xticklabels={$10^{-3}$,$10^{-2}$,$10^{-1}$,$1$,$10^{1}$,$10^{2}$,$10^{3}$,$10^{4}$},
      title style={font=\small, yshift=-4pt}]
      \nextgroupplot[title={$p = 0.2\%$, all shots}, ymin=3e-11, ymax=5e-4, legend to name=tradelegend, legend columns=5]
        \latregionsx
        \addlegendimage{sMWPM}\addlegendentry{MWPM}
        \addlegendimage{sCMWPM}\addlegendentry{correlated MWPM}
        \addlegendimage{sTESS}\addlegendentry{Tesseract}
        \addlegendimage{sMWC}\addlegendentry{MWC}
        \addlegendimage{sCS}\addlegendentry{cluster-swap}
        \tradeseries{p002}
        \tradelabels{cCM!85!black}{lat eps lab dx dy\\
          0.00251868 0.00014999 5 7pt 0pt\\
          0.00397577 2.38116e-06 9 7pt 1pt\\
          0.00746533 3.74154e-08 13 7pt 2pt\\
          0.0144385 5.13269e-10 17 7pt 0pt\\
          }
        \tradelabels{cTESS!80!black}{lat eps lab dx dy\\
          0.189457 0.00010054 5 7pt 0pt\\
          0.19707 1.21112e-06 9 8pt 0pt\\
          0.119401 1.65538e-08 13 9pt 0pt\\
          }
        \tradelabels{black}{lat eps lab dx dy\\
          0.115862 9.68375e-05 5 0pt 6pt\\
          0.0246887 1.16446e-06 9 8pt -1pt\\
          0.0195402 1.36615e-08 13 9pt 1pt\\
          0.049627 1.25188e-10 17 8pt 1pt\\
          }

      \nextgroupplot[title={$p = 0.5\%$}, ymin=2.5e-8, ymax=5e-3]
        \latregionsx
        \tradeseries{p005}
        \tradelabels{cCM!85!black}{lat eps lab dx dy\\
          0.00377711 0.00220384 5 7pt 1pt\\
          0.0104575 0.000312447 9 6pt 3pt\\
          0.0209731 5.34959e-05 13 6pt 2pt\\
          0.0452307 1.14727e-05 17 7pt 1pt\\
          0.0839449 1.1905e-06 21 8pt 0pt\\
          }
        \tradelabels{cTESS!80!black}{lat eps lab dx dy\\
          1.15385 0.00171523 5 6pt 2pt\\
          36.4364 0.000195305 9 4pt 4pt\\
          271.002 5.11853e-05 13 0pt 6pt\\
          }
        \tradelabels{black}{lat eps lab dx dy\\
          0.836311 0.00162857 5 -6pt 0pt\\
          1.66104 0.000173017 9 5pt 3pt\\
          4.52853 2.46227e-05 13 7pt 1pt\\
          12.3641 2.94131e-06 17 7pt 2pt\\
          34.9725 2.38096e-07 21 8pt 0pt\\
          }

      \nextgroupplot[title={$p = 0.77\%$}, ymin=8e-5, ymax=1e-2]
        \latregionsx
        \tradeseries{p0077}
        \tradelabels{cCM!85!black}{lat eps lab dx dy\\
          0.00475423 0.00773995 5 4pt 2pt\\
          0.0183776 0.0032616 9 3pt 4pt\\
          0.0430766 0.00158361 13 7pt 0pt\\
          0.0861951 0.00100799 17 7pt 2pt\\
          0.136877 0.000520177 21 8pt 0pt\\
          }
        \tradelabels{cTESS!80!black}{lat eps lab dx dy\\
          3.28736 0.00624612 5 5pt 4pt\\
          254.444 0.00218791 9 2pt 6pt\\
          1455.53 0.00224492 13 8pt 1pt\\
          }
        \tradelabels{black}{lat eps lab dx dy\\
          2.92816 0.00585136 5 -6pt 0pt\\
          59.7055 0.00193095 9 3pt 6pt\\
          5796.67 0.000681389 13 8pt 5pt\\
          6453.69 0.000341127 17 8pt -4pt\\
          3915.66 0.000124242 21 9pt -3pt\\
          }

    \end{groupplot}
    \node[anchor=south] at ($(group c1r1.north)+(0,0.75cm)$) {\pgfplotslegendfromname{tradelegend}};
  \end{tikzpicture}
  \caption{Accuracy versus latency: the per-round logical error rate of each decoder (Figure~\ref{fig:eps}) against its mean time per round (Figure~\ref{fig:latency}). Each line joins the distances of one decoder, from $d = 5$ at its upper end to the largest distance at its lower end, and the distance is written beside every second point of the cluster-swap decoder, of correlated matching and of Tesseract. Error bars are the $68\%$ range of the error rate and one standard error of the mean time. The shaded regions are those of Figure~\ref{fig:latency}: times per round of at most one microsecond and of at most one millisecond.}
  \label{fig:tradeoff}
\end{figure*}
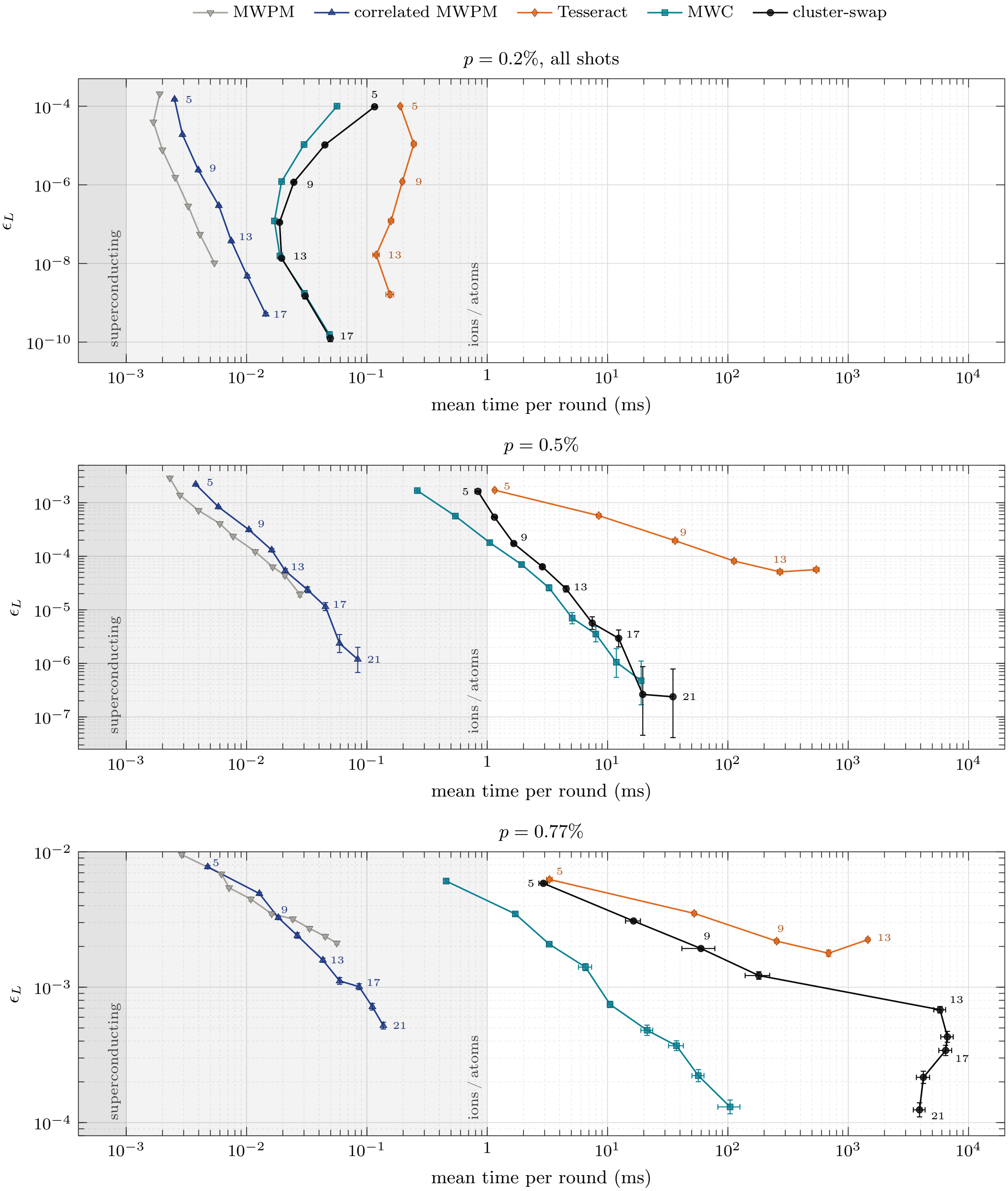

\paragraph{Minimum-weight clustering.} MWC solves one integer program per shot and stops, and it is the cheapest of the three hypergraph decoders at every point we have measured. At $p = 0.5\%$ it takes $0.26$ ms per round at $d = 5$, $1.9$ ms at $d = 11$ and $19$ ms at $d = 21$, growing roughly as $d^{3.4}$, whereas Tesseract takes $4$ times longer at $d = 5$ and $107$ times longer at $d = 15$, its time growing as $d^{5.3}$. Since MWC also makes fewer errors than Tesseract at the two higher error rates (see Table~\ref{tab:counts}), its line in Figure~\ref{fig:tradeoff} lies below and far to the left of Tesseract's. Relative to correlated matching, MWC is slower by about two orders of magnitude and makes between a third and half as many errors at $d \geqslant 11$. It suffices wherever a decoder on the hypergraph is wanted and the last few percent of accuracy are not.

\definecolor{cLfull}{HTML}{0B0B0B}
\definecolor{cLa}{HTML}{8C8C8C}
\definecolor{cLb}{HTML}{D3222A}
\definecolor{cMLD}{HTML}{7A3E9D}
\pgfdeclareplotmark{fstar}{%
  \pgfpathmoveto{\pgfqpointpolar{90}{1.3\pgfplotmarksize}}\pgfpathlineto{\pgfqpointpolar{126}{0.52\pgfplotmarksize}}\pgfpathlineto{\pgfqpointpolar{162}{1.3\pgfplotmarksize}}%
  \pgfpathlineto{\pgfqpointpolar{198}{0.52\pgfplotmarksize}}\pgfpathlineto{\pgfqpointpolar{234}{1.3\pgfplotmarksize}}\pgfpathlineto{\pgfqpointpolar{270}{0.52\pgfplotmarksize}}%
  \pgfpathlineto{\pgfqpointpolar{306}{1.3\pgfplotmarksize}}\pgfpathlineto{\pgfqpointpolar{342}{0.52\pgfplotmarksize}}\pgfpathlineto{\pgfqpointpolar{18}{1.3\pgfplotmarksize}}%
  \pgfpathlineto{\pgfqpointpolar{54}{0.52\pgfplotmarksize}}\pgfpathclose\pgfusepathqfillstroke}
\pgfdeclareplotmark{fbull}{%
  \pgfpathcircle{\pgfpointorigin}{\pgfplotmarksize}\pgfusepathqfillstroke
  \pgfsetfillcolor{.}\pgfpathcircle{\pgfpointorigin}{0.45\pgfplotmarksize}\pgfusepathqfill}
\pgfplotsset{%
  fpt/.style={only marks, line width=0.4pt, every mark/.append style={solid, line width=0.3pt, draw=.!65!black, fill opacity=0.92}, ebarxy,
    /pgfplots/error bars/error bar style={line width=0.4pt, solid}, /pgfplots/error bars/error mark options={rotate=90, mark size=1.2pt, line width=0.4pt, solid}},
  fMWC/.style={mark=*, mark size=2.55pt, every mark/.append style={draw=., fill=white, fill opacity=1, line width=0.65pt}},
  fRa/.style={mark=fbull, mark size=2.55pt, every mark/.append style={draw=., fill=white, fill opacity=1, line width=0.65pt}},
  fRb/.style={mark=otimes*, mark size=2.55pt, every mark/.append style={draw=., fill=white, fill opacity=1, line width=0.65pt}}, fPaper/.style={mark=*, mark size=2.55pt}}

\newcommand{\fone}[4]{%
  \addplot[fpt, color=#3, every mark/.append style={fill=#3}, #4]
    table[col sep=comma, x=lat, y expr=\thisrow{eps}*1e3, x error=lat_sem, y error plus expr=\thisrow{eps_plus}*1e3, y error minus expr=\thisrow{eps_minus}*1e3] {data/f15_#1_#2.csv};}
\newcommand{\flib}[2]{\fone{#1}{mwc}{#2}{fMWC}\fone{#1}{w25r6}{#2}{fRa}\fone{#1}{w25r12}{#2}{fRb}\fone{#1}{paper}{#2}{fPaper}}%
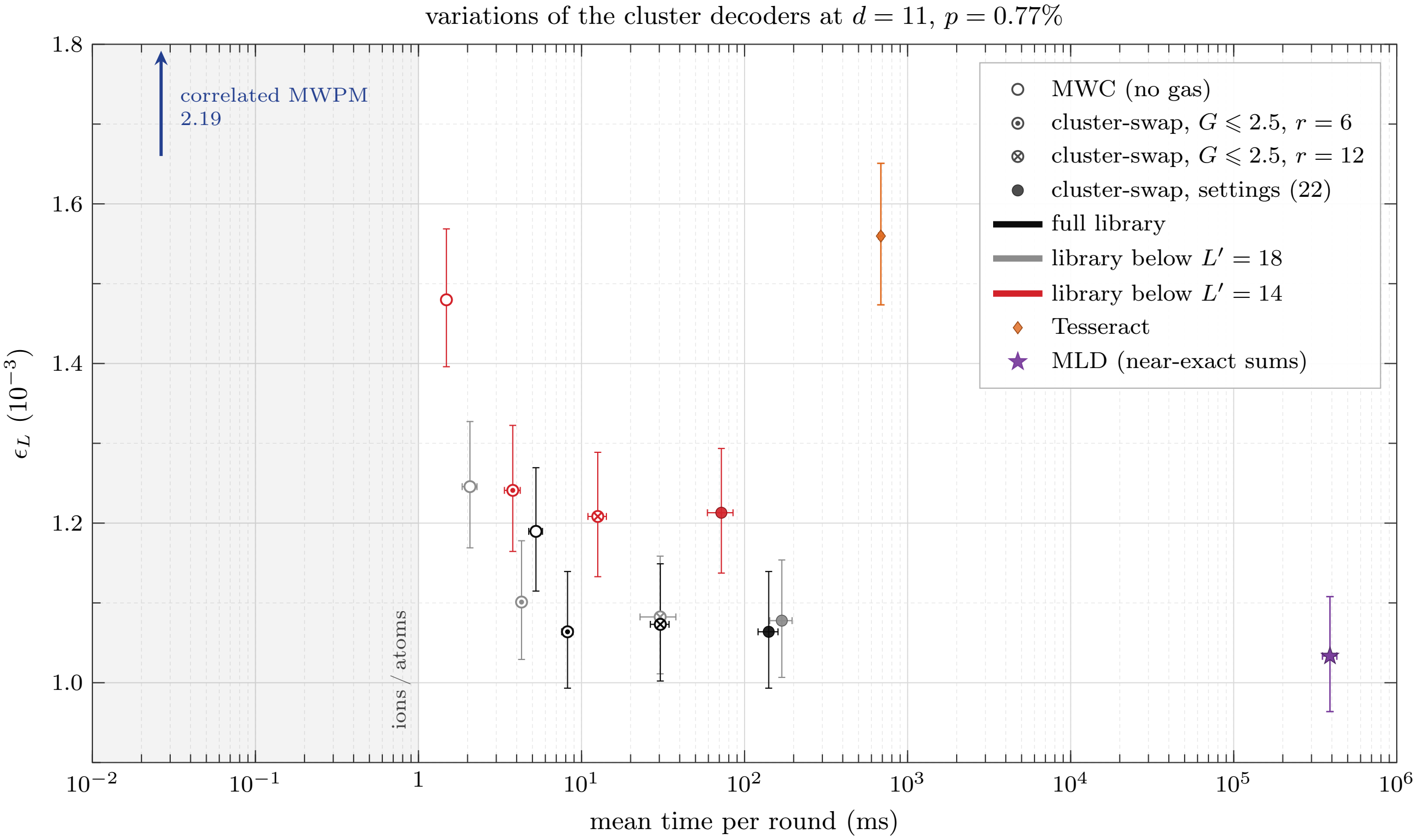
\begin{figure*}[tbp]
  \centering
  \begin{tikzpicture}
    \begin{axis}[scale only axis, width=0.885\textwidth, height=0.37\textheight, xmode=log, grid=both,
      title={variations of the cluster decoders at $d = 11$, $p = 0.77\%$}, title style={font=\small, yshift=-4pt},
      every axis plot/.append style={every mark/.append style={scale=0.75}},
      xlabel={mean time per round (ms)}, ylabel={$\epsilon_L$ ($10^{-3}$)}, xmin=1e-2, xmax=1e6, ymin=0.9, ymax=1.8,
      xtick={1e-2,1e-1,1e0,1e1,1e2,1e3,1e4,1e5,1e6}, xticklabels={$10^{-2}$,$10^{-1}$,$1$,$10^{1}$,$10^{2}$,$10^{3}$,$10^{4}$,$10^{5}$,$10^{6}$},
      ytick={1.0,1.2,1.4,1.6,1.8}, minor ytick={0.9,1.1,1.3,1.5,1.7},
      yticklabel style={/pgf/number format/fixed, /pgf/number format/fixed zerofill, /pgf/number format/precision=1},
      legend style={at={(0.988,0.975)}, anchor=north east, font=\footnotesize, row sep=0.6pt, inner sep=3.5pt, fill=white, fill opacity=0.94, text opacity=1, draw=black!30},
      legend columns=1, legend cell align=left]
      \latregionsx
      \addlegendimage{fpt, color=black!70, every mark/.append style={fill=black!45}, fMWC}\addlegendentry{MWC (no gas)}
      \addlegendimage{fpt, color=black!70, every mark/.append style={fill=black!45}, fRa}\addlegendentry{cluster-swap, $G \leqslant 2.5$, $r = 6$}
      \addlegendimage{fpt, color=black!70, every mark/.append style={fill=black!45}, fRb}\addlegendentry{cluster-swap, $G \leqslant 2.5$, $r = 12$}
      \addlegendimage{fpt, fPaper, color=black!70, every mark/.append style={fill=black!70, fill opacity=1}}\addlegendentry{cluster-swap, settings \eqref{eq:settings}}
      \addlegendimage{no marks, color=cLfull, line width=2.2pt}\addlegendentry{full library}
      \addlegendimage{no marks, color=cLa, line width=2.2pt}\addlegendentry{library below $L' = 18$}
      \addlegendimage{no marks, color=cLb, line width=2.2pt}\addlegendentry{library below $L' = 14$}
      \addlegendimage{sTESS, only marks}\addlegendentry{Tesseract}
      \addlegendimage{only marks, mark=fstar, mark size=3.2pt, color=cMLD, every mark/.append style={fill=cMLD}}\addlegendentry{MLD (near-exact sums)}
      \draw[-{Stealth[length=5pt, width=4.5pt]}, cCM, line width=1.1pt] (axis cs:0.02639,1.66) -- (axis cs:0.02639,1.792);
      \node[cCM, font=\scriptsize, anchor=west, align=left, inner sep=2.5pt] at (axis cs:0.031,1.722) {correlated MWPM\\ $2.19$};
      \addplot[sTESS, only marks, ebarxy] table[col sep=comma, x=lat, y expr=\thisrow{eps}*1e3, x error=lat_sem, y error plus expr=\thisrow{eps_plus}*1e3, y error minus expr=\thisrow{eps_minus}*1e3] {data/f15_tess.csv};
      \addplot[only marks, mark=fstar, mark size=3.2pt, line width=0.5pt, color=cMLD, every mark/.append style={solid, line width=0.3pt, fill=cMLD, draw=cMLD!65!black}, ebarxy]
        table[col sep=comma, x=lat, y expr=\thisrow{eps}*1e3, x error plus=lat_plus, x error minus=lat_minus, y error plus expr=\thisrow{eps_plus}*1e3, y error minus expr=\thisrow{eps_minus}*1e3] {data/f15_mld.csv};
      \flib{L14}{cLb}\flib{L18}{cLa}\flib{full}{cLfull}
    \end{axis}
  \end{tikzpicture}
  \caption{Accuracy versus latency at $d = 11$ and $p = 0.77\%$, with every decoder on the same $19{,}951$ shots (of $20{,}000$, those which the cluster decoders complete within one hour and $75$~GB of memory at every setting shown). Shapes: minimum-weight clustering, and the cluster-swap decoder with the gas on the shots of gap $G \leqslant 2.5$ nats at swap weight $r = 6$ or $12$, or with the settings \eqref{eq:settings}. Colors: the full library of family A, or its components lighter than $L' = 18$ or $14$ nats at this error rate ($2.0\times10^{7}$ and $1.2\times10^{6}$ of $6.7\times10^{8}$, respectively). Correlated matching lies above the range shown, at the value written beside its arrow. The point marked MLD is not the true maximum-likelihood decoder but rather our approximation of it by the near-exact sector sums of Appendix~\ref{app:references}: its error rate is that of the cluster-swap decoder lowered by the expected excess of the latter over those sums, measured on the shots of the corresponding point of Figure~\ref{fig:eps}, and its time is the mean time which the sums take per shot. Error bars are $68\%$ ranges of the error rates and one standard error of the mean times (the $68\%$ range for the MLD); all points share the same shots, so that the differences between their error rates are better determined than the bars suggest. The shaded region is that of Figure~\ref{fig:latency}: at most one millisecond per round.}
  \label{fig:settings}
\end{figure*}

\paragraph{The swap gas.} The cluster-swap decoder adds two things to MWC: the lightest partition of the opposite sector, which it seeks on every shot, and the swap gas and the completion of the library, which run only on a minority of the shots: the gas on those with a small gap, and the completion on those which meet one of its triggers (a gap $G \leqslant 2.5$, a decision unlike that of correlated matching, or a correlated matching of the opposite sector less than $1.5$ nats heavier than $P'$; see Appendix~\ref{app:libraries}). The completion searches for blocks which the library lacks and repeats clustering and the gas only when it finds one. Such shots are few, and fewer still at larger distances (see Figure~\ref{fig:gasfraction}). Away from threshold, the cluster-swap decoder therefore costs little more than MWC, between $1.4$ and $1.8$ times as much at $p = 0.5\%$ for $d \geqslant 9$. Closer to threshold, the gas dominates the mean, though not the median. At $d = 11$ and $p = 0.77\%$, for instance, the gas runs on $6\%$ of the shots; the median shot of the cluster-swap decoder takes $5.8$ ms per round, which is $1.4$ times the median of MWC, but its mean is $180$ ms per round, some thirty times its median, whereas the mean of Tesseract at the same point is $1.6$ times its median. The distribution of the time per shot is thus heavy-tailed, far more so than that of Tesseract. This tail is the principal obstacle to using the decoder as it stands in real time. It is also the reason why, at $p = 0.77\%$ and $d \geqslant 13$, the mean time in Figure~\ref{fig:latency} is taken over all the shots decoded for Section~\ref{sec:lambda} rather than over a thousand shots timed separately: there, the slowest shots take hours, with the slowest $1\%$ of the shots accounting for more than $90\%$ of the total time, and a thousand shots do not determine the mean.

\paragraph{The screen.} At $p = 0.2\%$, the overwhelming majority of shots never reach the cluster decoder, and the time per shot is that of the two matchings which form the screen plus that of the cluster decoder on the fraction of shots below it. This fraction falls faster with the distance than the time per such shot grows, so that the mean time per round over all shots at first \emph{decreases} with the distance (upper right panel of Figure~\ref{fig:latency}): for the cluster-swap decoder, from $0.12$ ms at $d = 5$ to $0.02$ ms at $d = 13$, where it is $2.6$ times that of correlated matching alone. At this error rate, the mean cost of the cluster-swap decoder is thus within a small factor of that of matching, while it makes $2.7$ times fewer logical errors than correlated matching at $d = 11$ and $4.1$ times fewer at $d = 17$. The mean again hides a long tail, to which the remarks above apply.

\paragraph{The settings of the gas and the size of the library.} All of the timings above are for the settings \eqref{eq:settings} and the full libraries, which give the best accuracy; both can be relaxed. Away from threshold there is little to be gained from the gas: at $p = 0.2\%$ and $0.5\%$ it runs on so few shots that narrowing its window or lowering its swap weight changes the time per round only slightly, and likewise for the number of errors. At $p = 0.77\%$, where the gas dominates the cost, the time depends strongly on the swap weight but the accuracy hardly at all. Figure~\ref{fig:settings} shows this behavior at $d = 11$, with every decoder on the same shots: with a swap weight of $r = 6$ in a window of $2.5$ nats, the cluster-swap decoder makes exactly as many errors as with the settings \eqref{eq:settings}, at a latency of $8.2$~ms per round against $140$~ms.

The same figure shows what the size of the library buys. Truncating the library to its components below $L' = 18$ nats, a few percent of the whole, leaves the accuracy of the cluster-swap decoder nearly unchanged, while minimum-weight clustering and the cluster-swap decoder with the lightest gas become about twice as fast. A further truncation to $L' = 14$, about two thousandths of the whole, costs every decoder accuracy, though the cluster-swap decoder markedly less than MWC. Even then, none of the cluster decoders makes more errors than Tesseract, all make far fewer than correlated matching and all take a fraction of the time of Tesseract. The near-exact sums which approximate the MLD, by contrast, would lower the error rate by only a few percent, and they take more than three orders of magnitude longer than the cluster-swap decoder. At the lower error rates, the library can be reduced further still: at $p = 0.5\%$ and $0.2\%$, a library one hundredth of the size or smaller raises the number of errors of the cluster-swap decoder by less than a tenth, whereas that of MWC grows much faster. The size of the libraries, which is one of the two principal limitations of the decoder as it stands, is therefore to a large extent a choice.

\FloatBarrier
\section{Conclusions and Outlook}
\label{sec:conclusions}

We have shown that the partition functions which govern optimal decoding admit an exact cluster expansion, in which the syndrome enters only through the set of blocks over which one sums and all dependence on the noise resides in a library of syndrome-independent couplings. Truncating this expansion in a physically-controlled manner yields decoders which generalize matching to detector error models with arbitrary hyperedges and which incorporate the entropy of the error configurations.

The central result of this paper is how close the best of these decoders comes to the optimal one. On the surface code under circuit-level noise, the cluster-swap decoder closes between $82\%$ and $99.6\%$ of the gap between the MLE decoder and the exact MLD at every point at which we have been able to make the comparison, namely at distances $d = 5$ through $15$ and at physical error rates from $p = 0.2\%$ up to $p = 0.77\%$, which is four-fifths of its threshold. The MLE decoder is what one ordinarily means by a near-optimal decoder for circuit-level noise, and it is itself within $13\%$ of the optimal error rate at these points. What the cluster-swap decoder leaves behind is less than a fifth of that remainder, and at most points less than a tenth of it, and it does so without a single trained parameter.

The same decoder has a threshold of $0.962(3)\%$, against $0.795(1)\%$ for MWPM and $0.899(1)\%$ for correlated matching, and its error suppression factors exceed those of matching, correlated matching and Tesseract at all three error rates of Section~\ref{sec:lambda}. Minimum-weight clustering alone, which is the saddle point of the expansion, is already more accurate than Tesseract at the two higher error rates, at a small fraction of its cost.

Nothing in the construction is specific to the surface code. The expansion of Section~\ref{sec:polymer} holds for any detector error model, with any number of logical observables, and both truncations are defined in terms of weights alone, without reference to a lattice or to a matching structure. The cluster decoders are in this sense decoders for all stabilizer codes, and what distinguishes one code from another is only how quickly the couplings decay and how large a library a given accuracy requires. We have begun to apply them to the bivariate-bicycle codes \cite{Bravyi2024}, where there is no matching to fall back upon and where the comparison is instead with belief propagation and its refinements \cite{PanteleevKalachev2021,Roffe2020,WolanskiBarber2024,Hillmann2025,Muller2025}, to the color code \cite{BombinMartinDelgado2006} and to circuits with transversal CNOT gates \cite{Bluvstein2024,Cain2024,Zhou2024}, where a single block of the expansion may contain detectors of several code blocks and joint decoding is automatic. Noise beyond the Pauli model, and in particular qubit loss and heralded erasure \cite{Wu2022Erasure}, alters the detector error model from shot to shot and so calls for couplings which change with it; this is a natural task for the trained form of the decoder briefly introduced in Section~\ref{sec:rg}.

The two primary limitations of the cluster-swap decoder are equally clear. It is slow, by the standards of real-time decoding, with a heavy-tailed time per shot. Also, its libraries are large: the number of components grows exponentially with the cutoff and polynomially with the size of the code; each new code, distance or noise model requires a precomputation which for the largest libraries used here took hours on many cores and whose tables occupy tens to hundreds of gigabytes, and part of the accuracy lost at the largest distances in Section~\ref{sec:gap} is likely due to libraries which are not yet accurate enough. At $d = 11$, however, a library one hundredth of the size raises the error rate of the cluster-swap decoder by less than a tenth (Section~\ref{sec:latency}). Both limitations have the same origin, namely that the couplings are stored rather than computed, and we expect both to yield to the same remedy; in the next paper of this series we shall distill the cluster-swap decoder into a neural network, with the decoder of the present paper serving as its teacher \cite{Hinton2015}. Neural-network decoders already reach the speeds which real-time decoding requires \cite{Senior2025,Gu2026}, and distillation is the means by which we intend to bring the accuracy of the cluster-swap decoder to that r\'{e}gime. The role of this paper in that program is to establish the target: a decoder built from the statistical mechanics of the problem, with no trained parameters, which is nearly optimal on the surface code.

\setcounter{secnumdepth}{0}
\section{Acknowledgments}
\setcounter{secnumdepth}{3}
I would like to thank the Jafferis lab at Harvard University for access to the FASRC cluster, on which much of this work was performed. The Python modules for this work (which implemented the decoders, the construction of the libraries, the simulations and the analysis) was written with Claude Code (Anthropic), an AI coding assistant, under my direction. I verified the code and the analyses, and I am responsible for all results.

\FloatBarrier
\appendix

\section{Libraries and Cluster-Swap Settings}
\label{app:libraries}

\subsection{Construction of the Libraries}

\paragraph{Enumeration.} A library is built from the detector error model alone. Starting from each mechanism in turn, we enumerate the polymers which contain it in order of increasing weight, extending a polymer by one adjacent mechanism at a time and discarding any whose weight exceeds the cutoff. Each polymer $\gamma$ contributes to the component $(\partial\gamma, \ell(\gamma))$; the lightest polymers of a component give its saddle-point value \eqref{eq:saddle}, and every polymer is retained for the polymer sums. The memory experiment is invariant under translations in time away from its first and last rounds and under the reflections of the rotated code, and the enumeration is carried out for one representative of each class of blocks under these symmetries, the library being stored in this reduced form and expanded on lookup. For the surface code the number of components grows by a factor of roughly $2$ per nat of cutoff.

\paragraph{Polymer sums.} For each component of the library, the coupling is the Mayer series \eqref{eq:mayer} summed over clusters of one, two and three polymers of total weight at most $W$. A component whose terms cancel, to within $10^{-12}$ of their scale, is set to zero; a component to which no cluster below $W$ other than the lightest polymers contributes retains its saddle-point value. Blocks of one and two detectors require separate treatment, because every syndrome must admit at least one partition and the library must therefore contain every such block, however heavy. Those which a polymer within the window $W$ reaches receive polymer sums like any other block. For the remainder, namely pairs of distant detectors and single detectors far from a boundary, we use a sum over chains: the sum over non-backtracking walks between the two detectors, or between the detector and the boundary, on the graph of the mechanisms which flip one or two detectors, in which the mechanisms which flip three or four enter as composite edges closed by shorter walks. This walk sum is an approximation, since it counts walks which revisit a detector and ignores the exclusion between a chain and the rest of the gas. At $d = 3$ and $p = 0.77\%$, where it can be compared with the exact couplings of all $600$ components of one and two detectors, it agrees with them to within $0.1\%$ at the median for the components lighter than $8$ nats. For the components heavier than $12$ nats, which are the relevant ones here, its median lies within $2\%$ of the exact coupling and its typical deviation is between $9\%$ and $17\%$, with a factor of six in the worst case; it also cannot reproduce the sign of the $16$ components which are negative. A deviation of this typical size shifts the weight of a component which already exceeds $W$ by less than $0.2$ nats.

\paragraph{The libraries used.} Two families of libraries appear in this paper, as listed in Table~\ref{tab:libraries}. The first is built for use across a range of error rates: its blocks are selected at a reference error rate of $p = 1.1\%$ with cutoff $L = 22$ nats, its polymer sums extend to $W = 26$ nats and the couplings are stored at eight values of $p$ between $0.2\%$ and $1.1\%$ for $d \leqslant 15$ and at fifteen for $d \geqslant 17$, where the error rates of the threshold analysis are stored directly; elsewhere they are interpolated in $\ln p$. It is used for the threshold and for all results at $p = 0.5\%$ and $0.77\%$. The second family is built at $p = 0.2\%$ only, where every mechanism is heavier, with $L = W = 30$ nats, and is used for the error rates of Section~\ref{sec:lambda} and for the comparison with the MLD of Section~\ref{sec:gap} at that error rate. At $p = 0.2\%$ and $d \leqslant 11$, the two families make the same number of errors on the same shots to within $0.5\%$.

\begin{table}[tbp]
  \centering
  \caption{The libraries used in this paper. $L$ is the cutoff on the weight of a component and $W$ the cutoff on the total weight of a cluster in the polymer sums, both in nats at the reference error rate $p_{\mathrm{ref}}$.}
  \label{tab:libraries}
  \small\setlength{\tabcolsep}{4.5pt}
  \begin{tabular}{@{}lRRRl@{}}
    \toprule
    family & \color{black} $p_{\mathrm{ref}}$ & \color{black} $L$ & \color{black} $W$ & used for \\
    \midrule
    A & 1.1\% & 22 & 26 & threshold; $p = 0.5\%$, $0.77\%$ \\
    B & 0.2\% & 30 & 30 & $p = 0.2\%$, $d = 5$--$17$ \\
    \bottomrule
  \end{tabular}
\end{table}

\begin{figure}[tbp]
  \centering
  \begin{tikzpicture}
    \begin{axis}[width=\columnwidth, height=5.0cm, xmode=log, ymode=log, grid=both, grid style={black!10},
      title={size of the libraries of family B}, title style={font=\small, yshift=-4pt}, every axis plot/.append style={every mark/.append style={scale=0.75}},
      xlabel={distance $d$}, ylabel={components in the library}, xmin=4.5, xmax=19, xtick={5,7,9,11,13,15,17},
      xticklabels={5,7,9,11,13,15,17}, ymin=2e7, ymax=2e10, legend pos=south east]
      \addplot[sCS] table[col sep=comma, x=d, y=blocks] {data/libsize.csv};
      \addlegendentry{family B}
      \addplot[no marks, black!60, dashed, line width=0.5pt] table[col sep=comma, x=d, y=blocks] {data/libsize_cube.csv};
      \addlegendentry{$\propto d^3$}
    \end{axis}
  \end{tikzpicture}
  \caption{The number of components in the libraries of family B ($L = 30$ nats at $p = 0.2\%$) against distance, with a line proportional to $d^3$ through the first point.}
  \label{fig:libsize}
\end{figure}
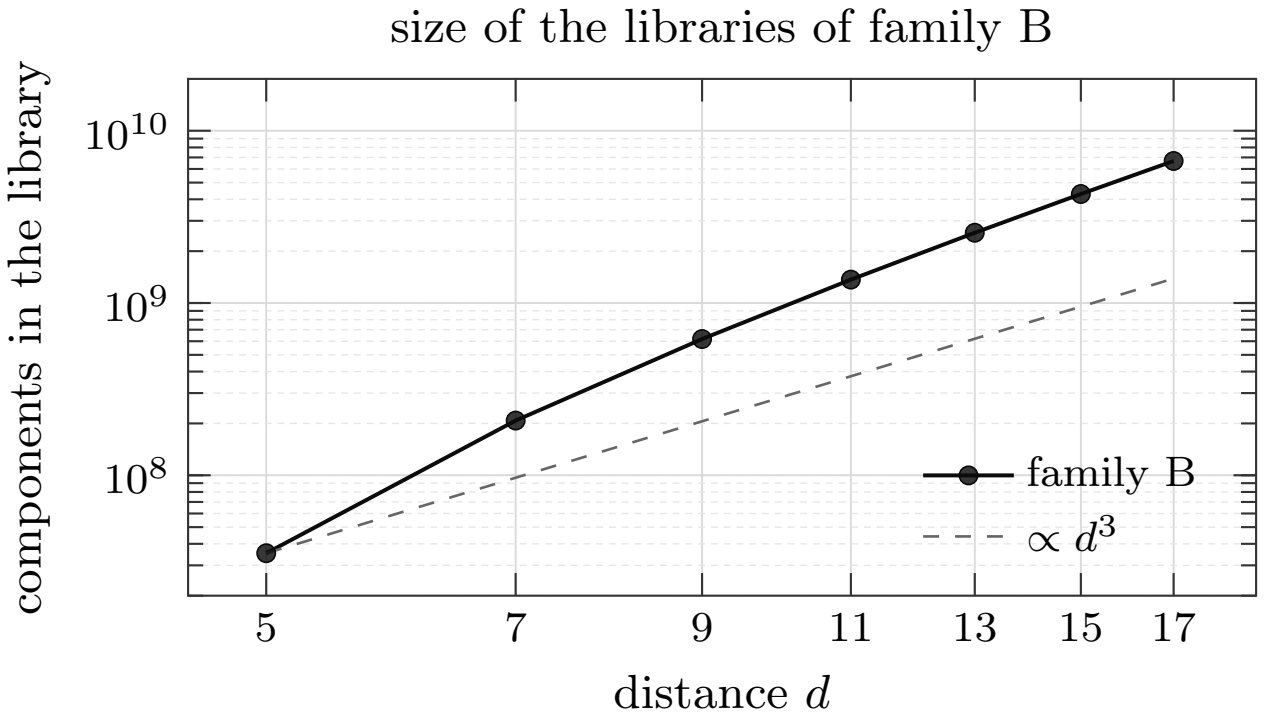

\paragraph{Size and cost.} Table~\ref{tab:libsize} lists the sizes of the libraries of family B and the time taken to build them. These tables are stored in expanded form, one entry for each block. The number of components grows faster than the cube of the distance (see Figure~\ref{fig:libsize}): between successive distances it grows as $d^{5.3}$ from $d = 5$ to $7$ and as $d^{3.5}$ from $d = 15$ to $17$. For local objects in a spacetime volume $d^3$, the exponent should approach $3$ once the boundaries, near which there are fewer blocks, cease to matter; at $d = 17$ it has not yet done so.

The libraries of family A, listed in Table~\ref{tab:libsizeA}, are stored in the symmetry-reduced form, with one entry for each class of blocks which carries its couplings at every stored error rate. In either form the tables must reside in memory during decoding, and this, rather than the time per shot, is what presently confines the largest libraries to large machines.

\begin{table}[tbp]
  \centering
  \caption{Libraries of family A ($L = 22$ nats at $p_{\mathrm{ref}} = 1.1\%$): number of components, size on disk in the symmetry-reduced form, and approximate time to build (enumeration and polymer sums), expressed in hours on $64$ cores; the builds ran on $64$ cores for $d \leqslant 13$ and on $80$ to $112$ cores for $d \geqslant 15$. The couplings are stored at eight error rates for $d \leqslant 15$ and at fifteen for $d \geqslant 17$.}
  \label{tab:libsizeA}
  \small
  \begin{tabular}{@{}RRRR@{}}
    \toprule
    \color{black}$d$ & \color{black} components & \color{black} size (GB) & \color{black} build (h) \\
    \midrule
    5 & $1.9\times10^{7}$ & 1.3 & 0.1 \\
    7 & $1.1\times10^{8}$ & 4.9 & 0.5 \\
    9 & $3.1\times10^{8}$ & 10 & 1.4 \\
    11 & $6.7\times10^{8}$ & 17 & 3.2 \\
    13 & $1.3\times10^{9}$ & 28 & 8.8 \\
    15 & $2.1\times10^{9}$ & 41 & 20 \\
    17 & $3.2\times10^{9}$ & 87 & 22 \\
    19 & $4.8\times10^{9}$ & 119 & 51 \\
    21 & $6.7\times10^{9}$ & 160 & 41 \\
    \bottomrule
  \end{tabular}
\end{table}

\begin{table}[tbp]
  \centering
  \caption{Libraries of family B (saddle-point form, $L = 30$ nats at $p = 0.2\%$): number of components, size on disk and time to enumerate on $8$ cores. Converting the couplings to polymer sums took between $15$ minutes ($d = 7$) and $2$ hours ($d = 13$) on $16$ cores.}
  \label{tab:libsize}
  \small
  \begin{tabular}{@{}RRRR@{}}
    \toprule
    \color{black}$d$ & \color{black} components & \color{black} size (GB) & \color{black} build (h) \\
    \midrule
    5 & $3.5\times10^{7}$ & 1.2 & 0.1 \\
    7 & $2.1\times10^{8}$ & 7.1 & 0.4 \\
    9 & $6.2\times10^{8}$ & 21 & 0.7 \\
    11 & $1.4\times10^{9}$ & 47 & 1.1 \\
    13 & $2.6\times10^{9}$ & 88 & 3.0 \\
    15 & $4.3\times10^{9}$ & 147 & 3.5 \\
    17 & $6.7\times10^{9}$ & 228 & 5.7 \\
    \bottomrule
  \end{tabular}
\end{table}

\subsection{Stages and Settings of the Cluster-Swap Decoder}

The decoder processes a shot in the stages listed below, with the settings of Table~\ref{tab:settings}. The swap weight is $r = 14$ nats for $G \leqslant 2.5$ and $r = 10$ for $2.5 < G \leqslant 3.5$, as in \eqref{eq:settings}.

\begin{enumerate}
  \item \emph{Screen} ($p = 0.2\%$ only). Plain matching is run in both sectors; if the gap $G_{\mathrm{m}}$ between the two matchings exceeds the threshold and correlated matching agrees with plain matching, then their common decision is final.

  \item \emph{Clustering.} The integer program \eqref{eq:mwc} is solved for $P^*$, together with the dual variables of its linear relaxation; the lightest partition $P'$ of the opposite sector is sought within a window above $w(P^*)$. If none exists within the window, then the decision is that of $P^*$.
  
  \item \emph{Swap gas.} The library blocks present in the shot whose reduced cost is below a bound are collected, the swaps which introduce at most $K$ of them with total reduced cost at most $r$ are enumerated, together with those leading to $P'$, and the gas is summed exactly by elimination, with the number of states of the sweep and the number of swaps limited. If a limit is reached, then the gas is repeated with the smaller swap weights $r = 6$ and then $r = 8$, and if that also fails then the decision is that of $P^*$.
  
  \item \emph{Completion of the library.} This stage runs on a shot when $G \leqslant 2.5$, when the decision so far differs from that of correlated matching, or when the lightest correlated matching of the opposite sector weighs less than $1.5$ nats more than $P'$, which signals that the library may lack a block which that matching uses. Blocks absent from the library are then sought in the regions where $P^*$ and $P'$ differ and among the connected components of the matching solutions; the lightest polymer of each is found exactly by branch and bound. If any such block is found, then the blocks are added at their saddle-point values and stages 2 and 3 are repeated with them; if none is found, then the decision reached so far stands. At $p = 0.77\%$ a disagreement with correlated matching is not used as a trigger.
\end{enumerate}

\begin{table}[tbp]
  \centering
  \caption{Settings of the cluster-swap decoder. Weights are measured in nats. The last three entries are limits, which only a small minority of the shots reach: the time allowed to the integer program of the clustering, the number of states which the sweep of the gas may hold at once (raised in steps up to $2^{26}$ or $2^{29}$, depending on the sample) and the number of swaps enumerated on a shot.}
  \label{tab:settings}
  \small\setlength{\tabcolsep}{5pt}
  \begin{tabular}{@{}lR@{}}
    \toprule
    setting & \color{black} value \\
    \midrule
    screen threshold on $G_{\mathrm{m}}$, $d \leqslant 13$ & 15 \\
    screen threshold on $G_{\mathrm{m}}$, $d = 15$, $17$ & 18, 21 \\
    window for $P'$ & 3.5 \\
    reduced-cost bound & 6 \\
    blocks per swap, $K$ & 8 \\
    swap weight $r$ & 14 or 10 \\
    completion trigger, $G \leqslant$ & 2.5 \\
    \midrule
    limit on the clustering time (s) & 60 \\
    limit on the states in the sweep & $2^{26}$ or $2^{29}$ \\
    limit on the swaps per shot & $2\times10^{8}$ \\
    \bottomrule
  \end{tabular}
\end{table}

\section{Proofs for \texorpdfstring{Section~\ref{sec:expansion}}{Section 2}}
\label{app:proofs}

\paragraph{Existence and uniqueness of the couplings.} Let there be $k$ logical observables. The sector partition functions $Z_{\sigma}(S)$ of \eqref{eq:Zsigma}, with $\sigma \in \mathds{Z}_2^k$, are assembled into the element
\begin{equation}
  \mathbf{Z}(S) \equiv \sum_{\sigma \in \mathds{Z}_2^k}Z_{\sigma}(S)\mathbf{g}^{\sigma}
\end{equation}
of the group algebra of $\mathds{Z}_2^k$, where $\mathbf{g}^{\sigma} \equiv \mathbf{g}_1^{\sigma_1}\dotsm\mathbf{g}_k^{\sigma_k}$ for commuting generators $\mathbf{g}_j$ with $\mathbf{g}_j^2 = 1$, so that $\mathbf{g}^{\sigma}\mathbf{g}^{\sigma'} = \mathbf{g}^{\sigma + \sigma'}$; for $k = 1$ this is the object of Section~\ref{sec:polymer}. The product of two such elements is the convolution of their components over $\mathds{Z}_2^k$. For each $a \in \mathds{Z}_2^k$, define the twisted partition function
\begin{equation}\label{eq:twisted}
  \begin{aligned}
    \widehat{Z}_a(S) & \equiv \sum_{\sigma \in \mathds{Z}_2^k}(-1)^{a\cdot\sigma}Z_{\sigma}(S) \\
    & = \sum_{E: \ \partial E = S}(-1)^{a\cdot\ell(E)}e^{-w(E)}.
  \end{aligned}
\end{equation}
The $2^k$ numbers $\widehat{Z}_a(S)$ are the Fourier transform of the $2^k$ components $Z_{\sigma}(S)$ over the group $\mathds{Z}_2^k$, and by the convolution theorem, i.e.~the statement that the Fourier transform of a convolution is the product of the Fourier transforms \cite{Terras1999}, the product of the group algebra becomes the ordinary product of numbers for each $a$ separately. The expansion \eqref{eq:expansion} is therefore equivalent to the $2^k$ scalar statements $\widehat{Z}_a(S) = \widehat{Z}_a(\varnothing)\sum_{P \in \Pi(S)}\prod_{B \in P}\hat{c}_a(B)$, where the $\hat{c}_a(B)$ are the Fourier transform of the components of $\mathbf{c}(B)$. Each of these statements is the ordinary relation between moments and cumulants and defines the $\hat{c}_a(B)$ uniquely by strong induction on the size of $B$, provided that $\widehat{Z}_a(\varnothing) \neq 0$.

\begin{proposition}
  For any detector error model with all $p_e < \frac{1}{2}$, $\widehat{Z}_a(\varnothing) > 0$ for every $a \in \mathds{Z}_2^k$.
\end{proposition}
\begin{proof}
  The constraint $\partial E = \varnothing$ can be imposed by an average over signs since, for any set of mechanisms $E$,
  \begin{equation}
    \frac{1}{2^{|\mathcal{D}|}}\sum_{u \in \mathds{Z}_2^{|\mathcal{D}|}}(-1)^{u\cdot\partial E} =
    \begin{cases}
      1 & \text{if } \partial E = \varnothing \\
      0 & \text{otherwise},
    \end{cases}
  \end{equation}
  where $u\cdot\partial E$ is the number of detectors $i \in \partial E$ with $u_i = 1$. We insert this into \eqref{eq:twisted} at $S = \varnothing$ and multiply by $\prod_{e \in \mathcal{E}}(1 - p_e)$, so that each mechanism contributes a factor of $p_e$ if it belongs to $E$ and of $1 - p_e$ if it does not. Since $u\cdot\partial E + a\cdot\ell(E)$ is the sum over $e \in E$ of \mbox{$u\cdot\partial e + a\cdot\ell(e)$} modulo two, the sum over $E$ then factorizes over the mechanisms, namely
  \begin{equation}
    \begin{aligned}
      & \widehat{Z}_a(\varnothing)\prod_{e \in \mathcal{E}}(1 - p_e) \\
      & \quad = \frac{1}{2^{|\mathcal{D}|}}\sum_u\sum_{E \subset \mathcal{E}} \ \prod_{e \in E}(-1)^{\theta_e}p_e\prod_{e \notin E}(1 - p_e) \\
      & \quad = \frac{1}{2^{|\mathcal{D}|}}\sum_u\prod_{e \in \mathcal{E}}\left[1 - p_e + (-1)^{\theta_e}p_e\right] \\
      & \quad = \frac{1}{2^{|\mathcal{D}|}}\sum_u\prod_{e \in \mathcal{E}}\left(1 - 2p_e\theta_e\right),
    \end{aligned}
  \end{equation}
  where $\theta_e \in \{0,1\}$ is the parity of \mbox{$u\cdot\partial e + a\cdot\ell(e)$}. Every factor is either $1$ or $1 - 2p_e > 0$, so every term of the sum over $u$ is positive.
\end{proof}
\noindent For $k = 1$ there are two twisted partition functions, $\widehat{Z}_0 = Z_0 + Z_1$ and $\widehat{Z}_1 = Z_0 - Z_1$, which are the $Z_{\pm}$ of \eqref{eq:pm}, and the proposition states that both are positive on the empty syndrome; in particular, $Z_0(\varnothing) > Z_1(\varnothing)$, which is what was used in \eqref{eq:decision}. For general $k$, the MLD requires the inverse transform of the $2^k$ sums, and the decoders of Section~\ref{sec:decoders} can be applied to each $a$ separately.

\paragraph{The Mayer series.} Equation \eqref{eq:mayer} is the standard cluster expansion of the logarithm of the polymer partition function \eqref{eq:Xi} \cite{KoteckyPreiss1986,FernandezProcacci2007,FriedliVelenik2017}, applied with the activities $\bm{\zeta}(\gamma)h^{\partial\gamma}$ and read off at the coefficient of $h^B$; the nilpotency of the sources removes the clusters in which two polymers share a boundary detector. As a formal identity, it requires no condition. For the truncations of Section~\ref{sec:decoders} to be meaningful, the series must also converge, and convergence for sufficiently small $p$ follows from the criterion of \cite{KoteckyPreiss1986}, since the number of polymers of a given size containing a given mechanism grows at most exponentially while their activities decay exponentially in $w$. We have not attempted to determine the radius of convergence, and instead note only that at distance $d = 3$ the truncated series reproduces the exact couplings at $p = 0.77\%$ (see Section~\ref{sec:rg}).

\paragraph{The swap gas.} Fix $P^*$ and let $P$ be another partition of $S$. Form the bipartite graph whose vertices are the blocks of $P^*\setminus P$ and of $P\setminus P^*$, two blocks being joined when they intersect. Each connected component $s$ has blocks $s^-$ on one side and $s^+$ on the other, and the two sides have the same union, since $P$ and $P^*$ both partition $S$ and agree outside the symmetric difference. Conversely, a family of such components with disjoint $s^-$ determines $P$ uniquely as $P^*$ with each $s^-$ replaced by $s^+$. Dividing each term of the sum over $P$ by the term of $P^*$ gives \eqref{eq:swapgas}. Finally, since $P$ partitions $S$ and $\sum_{i \in S}\pi_i = w_{\mathrm{LP}}$, the definition of the reduced costs gives $w(P) = w_{\mathrm{LP}} + \sum_{(B,\sigma) \in P}r_{\sigma}(B)$ for every partition, with every term of the sum nonnegative. When the linear relaxation is solved by $P^*$ itself, so that $w(P^*) = w_{\mathrm{LP}}$, the reduced costs of the components of $P^*$ must therefore vanish (a property known in linear programming as complementary slackness \cite{Schrijver1998}), and the excess weight of a swap, $w(s^+) - w(s^-)$, equals the sum of the reduced costs of the components in $s^+$.

\section{Reference Decoders}
\label{app:references}

\begin{table*}[t]
  \centering
  \caption{The gap between the MLE decoder and the MLD, and the fraction of it closed by the cluster-swap decoder. The columns MLD through MWC are numbers of logical errors on the stated number of shots, including at $p = 0.2\%$ the errors above the screen, which are the same shots for all decoders (MLD: from the near-exact sector sums; MLE: exact on all shots which matter). The library is that of Table~\ref{tab:libraries}. The last two columns are the expected and the counted fractions \eqref{eq:fraction} for the cluster-swap decoder, with their $68\%$ ranges under redrawing of the entire set of shots.}
  \label{tab:gap}
  \small\setlength{\tabcolsep}{4.5pt}\renewcommand{\arraystretch}{1.30}%
  \begin{tabular}{@{}RRRTRRRRQQ@{}}
    \toprule
    \color{black} $p$ & \color{black} $d$ & \color{black} library & \multicolumn{1}{c}{shots} & \color{black} MLD & \color{black} MLE & \color{black} cluster-swap & \color{black} MWC & \color{black} expected fraction & \color{black} counted fraction \\
    \midrule
    0.2\% & 5 & B & 2.0x10^{6} & 968 & 1{,}005 & 968 & 1{,}002 & $0.963^{+0.014}_{-0.015}$ & $1.00^{+0.13}_{-0.11}$ \\
    0.2\% & 7 & B & 4.8x10^{7} & 3{,}474 & 3{,}683 & 3{,}482 & 3{,}558 & $0.969(6)$ & $0.96(4)$ \\
    0.2\% & 9 & B & 1.0x10^{8} & 1{,}041 & 1{,}090 & 1{,}048 & 1{,}092 & $0.916^{+0.022}_{-0.023}$ & $0.86^{+0.13}_{-0.14}$ \\
    0.2\% & 11 & B & 1.34x10^{9} & 1{,}672 & 1{,}815 & 1{,}668 & 1{,}786 & $0.824^{+0.024}_{-0.025}$ & $1.03(8)$ \\
    0.2\% & 13 & B & 1.25x10^{9} & 214 & 232 & 222 & 253 & $0.819^{+0.062}_{-0.069}$ & $0.56^{+0.24}_{-0.38}$ \\
    0.2\% & 15 & B & 1.84x10^{9} & 39 & 42 & 41 & 48 & $0.83^{+0.12}_{-0.13}$ & $0.33^{+1.00}_{-0.67}$ \\
    \midrule
    0.5\% & 5 & A & 4.0x10^{5} & 3{,}227 & 3{,}407 & 3{,}236 & 3{,}339 & $0.992(3)$ & $0.95(3)$ \\
    0.5\% & 7 & A & 4.0x10^{5} & 1{,}495 & 1{,}601 & 1{,}498 & 1{,}569 & $0.980(6)$ & $0.97(5)$ \\
    0.5\% & 9 & A & 2.0x10^{5} & 308 & 352 & 310 & 322 & $0.944^{+0.032}_{-0.030}$ & $0.95(9)$ \\
    0.5\% & 11 & A & 2.0x10^{5} & 141 & 164 & 140 & 154 & $0.947^{+0.029}_{-0.032}$ & $1.04^{+0.14}_{-0.11}$ \\
    \midrule
    0.77\% & 5 & A & 5.0x10^{4} & 1{,}432 & 1{,}523 & 1{,}429 & 1{,}483 & $0.996(2)$ & $1.03^{+0.04}_{-0.03}$ \\
    0.77\% & 7 & A & 7.13x10^{4} & 1{,}509 & 1{,}714 & 1{,}511 & 1{,}698 & $0.985(3)$ & $0.99(3)$ \\
    0.77\% & 9 & A & 8.0x10^{4} & 1{,}343 & 1{,}525 & 1{,}362 & 1{,}468 & $0.938^{+0.011}_{-0.010}$ & $0.90(5)$ \\
    \bottomrule
  \end{tabular}

\end{table*}

\begin{table*}[t]
  \centering
  \caption{The per-round logical error rate $\epsilon_L$ of the cluster-swap decoder, with the central $68\%$ range of its error count in the last digits, and its comparison with each of the other decoders on the same shots. An entry $a : b$ gives the number $a$ of shots on which only the cluster-swap decoder is right and the number $b$ on which only the other decoder is right; on every other shot the two agree, so that the other decoder makes $a - b$ more errors than the cluster-swap decoder. At $p = 0.2\%$, the shots above the screen are included in the numbers of shots and of errors, and the comparisons are made on the shots below it. The cluster decoders use library B of Table~\ref{tab:libraries} at $p = 0.2\%$ and library A at the two higher rates. Tesseract was not run beyond $d = 15$, or beyond $d = 13$ at $p = 0.77\%$; such entries are marked by a dash.}
  \label{tab:counts}
  \small\setlength{\tabcolsep}{4.2pt}\renewcommand{\arraystretch}{1.35}
  \begin{tabular}{@{}RRTRTKKKK@{}}
    \toprule
    \color{black}$p$ & \color{black}$d$ & \multicolumn{1}{c}{shots} & \color{black} errors & \multicolumn{1}{c}{$\epsilon_L$} & \multicolumn{1}{c}{MWC} & \multicolumn{1}{c}{Tesseract} & \multicolumn{1}{c}{correlated MWPM} & \multicolumn{1}{c}{MWPM} \\
    \midrule
    0.2\% & 5 & 2.00x10^{6} & 968 & 9.7(3)x10^{-5} & 94:60 & 130:93 & 753:222 & 1{,}349:255 \\
    0.2\% & 7 & 4.80x10^{7} & 3{,}482 & 1.04(2)x10^{-5} & 307:231 & 533:332 & 3{,}692:784 & 10{,}850:1{,}045 \\
    0.2\% & 9 & 1.00x10^{8} & 1{,}048 & 1.16(4)x10^{-6} & 127:83 & 185:143 & 1{,}363:270 & 6{,}256:354 \\
    0.2\% & 11 & 3.40x10^{8} & 416 & 1.11^{+0.06}_{-0.05}x10^{-7} & 72:37 & 99:61 & 793:103 & 5{,}485:128 \\
    0.2\% & 13 & 1.25x10^{9} & 222 & 1.37^{+0.10}_{-0.09}x10^{-8} & 42:11 & 73:26 & 444:60 & 4{,}524:67 \\
    0.2\% & 15 & 1.84x10^{9} & 41 & 1.5^{+0.3}_{-0.2}x10^{-9} & 10:3 & 12:8 & 103:13 & 1{,}493:15 \\
    0.2\% & 17 & 1.41x10^{10} & 30 & 1.3^{+0.3}_{-0.2}x10^{-10} & 10:3 & \multicolumn{1}{c}{---} & 99:7 & 2{,}450:11 \\
    \midrule
    0.5\% & 5 & 4.00x10^{5} & 3{,}236 & 1.63(3)x10^{-3} & 365:262 & 460:289 & 1{,}794:661 & 3{,}282:819 \\
    0.5\% & 7 & 4.00x10^{5} & 1{,}498 & 5.4(1)x10^{-4} & 227:155 & 280:176 & 1{,}183:356 & 2{,}805:465 \\
    0.5\% & 9 & 2.00x10^{5} & 311 & 1.7(1)x10^{-4} & 56:44 & 86:46 & 326:76 & 1{,}067:97 \\
    0.5\% & 11 & 2.00x10^{5} & 140 & 6.4^{+0.6}_{-0.5}x10^{-5} & 33:19 & 63:24 & 188:41 & 803:52 \\
    0.5\% & 13 & 2.00x10^{5} & 64 & 2.5(3)x10^{-5} & 11:8 & 84:15 & 94:19 & 572:22 \\
    0.5\% & 15 & 2.00x10^{5} & 17 & 5.7^{+1.7}_{-1.4}x10^{-6} & 4:0 & 158:6 & 57:3 & 356:6 \\
    0.5\% & 17 & 2.00x10^{5} & 10 & 2.9^{+1.3}_{-0.9}x10^{-6} & 3:1 & \multicolumn{1}{c}{---} & 30:1 & 207:2 \\
    0.5\% & 19 & 2.00x10^{5} & 1 & 2.6^{+6.1}_{-2.2}x10^{-7} & 3:0 & \multicolumn{1}{c}{---} & 8:0 & 166:0 \\
    0.5\% & 21 & 2.00x10^{5} & 1 & 2.4^{+5.5}_{-2.0}x10^{-7} & 1:0 & \multicolumn{1}{c}{---} & 4:0 & 82:1 \\
    \midrule
    0.77\% & 5 & 5.00x10^{4} & 1{,}429 & 5.9(2)x10^{-3} & 190:136 & 231:137 & 712:265 & 1{,}203:338 \\
    0.77\% & 7 & 7.13x10^{4} & 1{,}511 & 3.08(8)x10^{-3} & 370:182 & 407:203 & 1{,}250:378 & 2{,}243:469 \\
    0.77\% & 9 & 8.00x10^{4} & 1{,}369 & 1.93(5)x10^{-3} & 290:187 & 368:189 & 1{,}287:368 & 2{,}826:455 \\
    0.77\% & 11 & 2.00x10^{4} & 265 & 1.22(8)x10^{-3} & 63:23 & 171:51 & 327:75 & 784:108 \\
    0.77\% & 13 & 4.00x10^{4} & 351 & 6.8(4)x10^{-4} & 85:52 & 909:125 & 558:102 & 1{,}527:143 \\
    0.77\% & 15 & 2.00x10^{4} & 128 & 4.3(4)x10^{-4} & 27:12 & \multicolumn{1}{c}{---} & 240:40 & 844:58 \\
    0.77\% & 17 & 2.50x10^{4} & 144 & 3.4(3)x10^{-4} & 23:11 & \multicolumn{1}{c}{---} & 327:50 & 1{,}030:69 \\
    0.77\% & 19 & 2.50x10^{4} & 102 & 2.2(2)x10^{-4} & 8:5 & \multicolumn{1}{c}{---} & 270:36 & 1{,}030:53 \\
    0.77\% & 21 & 3.00x10^{4} & 78 & 1.2^{+0.2}_{-0.1}x10^{-4} & 9:5 & \multicolumn{1}{c}{---} & 274:28 & 1{,}236:36 \\
    \bottomrule
  \end{tabular}
\end{table*}

\paragraph{Matching.} Minimum-weight perfect matching is PyMatching's sparse-blossom decoder \cite{HiggottGidney2025} on the detector error model with errors decomposed into graph-like components; correlated matching is its two-pass correlated mode \cite{Fowler2013}, on the same model. What is correlated are the components of a decomposed mechanism: a mechanism which flips detectors of both the $X$- and the $Z$-ancilla sublattices, as a $Y$-error on a data qubit does, is decomposed into one graph-like component on each sublattice, which plain matching treats as independent. An edge used by the matching on one sublattice makes the edges of the other sublattice which arise from the same mechanisms more probable, and the correlated mode, having matched once, lowers the weights of those edges accordingly and matches again.

\paragraph{Tesseract.} We run Tesseract \cite{Beni2025} on the undecomposed detector error model in its ``long-beam'' configuration: a beam of $20$ with beam climbing, $21$ detector orderings, no revisiting of detectors and a priority queue limited to $10^{6}$ entries. At $d = 15$ and $17$ and $p = 0.2\%$ the beam is raised to $40$, and that wider search decides on every shot where the first search takes more than $20$ s of processor time or disagrees with plain matching, correlated matching or the cluster decoder.

The search is not guaranteed to return the most likely error, and at the larger distances and error rates it does not always do so. Where we have determined the most likely error exactly (see below), its logical class differs from that of Tesseract's answer on no shot at $d \leqslant 7$, but on $82$ of $80{,}000$ shots at $d = 9$ and $p = 0.77\%$, with $1{,}530$ errors against Tesseract's $1{,}548$, and on $172$ of $19{,}993$ at $d = 11$, with $305$ errors against $385$. At $p = 0.5\%$ the two differ on $21$ of $200{,}000$ shots at $d = 11$, with $164$ errors against $179$, and on $79$ at $d = 13$, with $72$ errors against $133$. At $p = 0.2\%$ they differ on $41$ of the $1{,}172$ shots on which the most likely error was sought at $d = 13$, with $232$ errors against $269$, and on $9$ of the $538$ at $d = 15$, with $42$ errors against $45$. Where we have not determined the most likely error, the failure of the search shows against matching: at $d = 13$ and $p = 0.77\%$ Tesseract makes $1{,}161$ errors on $40{,}000$ shots, against $823$ for correlated matching, and at $d = 15$ and $p = 0.5\%$ it makes $169$ errors on $200{,}000$ shots, against $71$. Tesseract's error rates at $d \geqslant 9$ should therefore be read as upper bounds on those of the most-likely-error decoder.

\paragraph{The most likely error.} The lightest error of each logical class is found exactly by an integer program over the mechanisms, with one parity constraint per detector and one for the class, solved with HiGHS \cite{HuangfuHall2018}. The class opposite to that of Tesseract's answer is solved first, restricted to errors no heavier than that answer; if no such error exists, then the most likely error has the class of Tesseract's answer, and otherwise both classes are solved. A result is accepted when the solver proves the optimum of each class, or when it proves the optimum of one class and either its lower bound on the other class already exceeds that optimum or it has found a lighter error in the other class. When the lightest errors of the two classes have equal weight, which happens on a handful of shots at the smaller distances, the class of Tesseract's answer is kept. The time limit is between $5$ and $30$ minutes per class, depending on the distance, and a shot left unproven is solved again with a limit of six hours per class. After this second pass, the most likely error is proven on every shot on which we have sought it.

\paragraph{Near-exact sector sums.} The sector partition functions are computed by processing the mechanisms in an order which closes the detectors one at a time; the state after each step is the set of parities of the detectors still open, together with the logical class, and carries the summed weight of all configurations which lead to it. States are pruned when an optimistic bound on their completed weight falls more than $\Delta$ nats behind the best in their class. The number of states kept at any step is also limited, to between $4\times10^{6}$ and $10^{8}$, and a sum is accepted only if this limit is never reached; otherwise it is repeated with a larger one. The procedure is exact as $\Delta \rightarrow \infty$, and at distance $d = 3$ it reproduces the exact sums. At $d = 5$ the sums can still be carried out with no pruning at all for a given syndrome, which we have done for $40$ of $600$ shots at each of the three error rates, specifically the $20$ shots with the smallest $|X|$ and $20$ others drawn at random. With $\Delta = 25$ nats the decision is the same on every one of them, and the logit \eqref{eq:logit} differs from its exact value by at most $6\times10^{-4}$ nats on the former and by at most $0.44$ nats on the latter, the largest differences arising on shots with $|X| > 13$, where nothing depends on them.

\paragraph{The three strata.} The shots are divided into three strata --- those on which any decoder errs or two decoders disagree, those which the cluster decoder marks as near ties ($|X_{\mathrm{gas}}| \leqslant 2.5$), and the rest, of which a uniformly-random sample of a few hundred to a few thousand is taken --- and the counts of the third stratum are scaled from its sample. No decoder errs on a shot of the third stratum, by its definition, so that such a shot can contribute to \eqref{eq:expected} only if the MLD errs on it while every decoder is right. These shots are the images, under an exchange of the logical class which actually occurred, of shots of the first stratum on which every decoder errs while the MLD is right and no near tie is marked, and each of the latter stands for $e^{-|X|}$ of the former, since given the syndrome the two classes occur with odds of $e^{|X|}$ to one. This gives the contribution of the third stratum without recourse to its sample: there are two such shots in all of our samples, and including them would change no fraction of Table~\ref{tab:gap} by more than $0.002$. The same reasoning covers the most likely error, which outside the first two strata and the sample is represented by Tesseract's answer: a shot of the third stratum on which the MLE decoder errs would be the image of a shot of the first on which it is right while every decoder errs and no near tie is marked, and there is no such shot in any of our samples. The ranges quoted in Section~\ref{sec:gap} are obtained by redrawing the entire set of shots, strata and sample included, $4{,}000$ times.

\FloatBarrier
\section{Tables of Results}
\label{app:tables}

This appendix lists the numbers behind the figures of Section~\ref{sec:accuracy}: the errors of the five decoders on the same shots in Table~\ref{tab:counts} (Figures~\ref{fig:eps} and \ref{fig:ratio}), and the error rates of the cluster-swap decoder, MWC and the two references on the same shots in Table~\ref{tab:gap} (Figure~\ref{fig:gap}).

\FloatBarrier
\bibliography{references}

\end{document}